\documentclass[12pt, onecolumn]{IEEEtran}
\IEEEoverridecommandlockouts
\usepackage[utf8]{inputenc} 
\usepackage[T1]{fontenc}
\usepackage{url}
\usepackage{ifthen}
\usepackage{cite}
\usepackage{amssymb}
\usepackage{graphicx}
\usepackage{epstopdf}
\usepackage{epsfig}
\usepackage{multirow}
\usepackage{amsthm}
\usepackage{comment}
\usepackage{enumitem}
\usepackage{amsmath}
\usepackage{color}
\usepackage{bbm}
\usepackage{algorithm}
\usepackage{algpseudocode}
\usepackage{csquotes}
\usepackage{subfiles}
\usepackage{caption, multirow, makecell}
\usepackage{array}
\usepackage{subcaption}
\usepackage{afterpage}
\usepackage{dblfloatfix}
\usepackage{hyperref}
\usepackage{booktabs}
\usepackage{longtable}
\usepackage{blkarray}
\usepackage{adjustbox}
\newtheorem{thm}{Theorem}
\newtheorem{lem}{Lemma}
\newtheorem{prop}{Proposition}
\newtheorem{cor}{Corollary}
\newtheorem{example}{Example}

\newtheorem{defn}{Definition}

\newtheorem{cons}{Construction}

\newtheorem{rem}{Remark}

\allowdisplaybreaks[1]

\def\BibTeX{{\rm B\kern-.05em{\sc i\kern-.025em b}\kern-.08em
    T\kern-.1667em\lower.7ex\hbox{E}\kern-.125emX}}

\begin{document}

\title{Function-Correcting Codes for Binary Asymmetric Channels}
\author{\IEEEauthorblockN{Hareesh K. and B. Sundar Rajan} \\
	\IEEEauthorblockA{\textit{Department of Electrical Communication Engineering,} \\
		\textit{Indian Institute of Science,}
		Bengaluru, India \\
		\{hareeshk, bsrajan\}@iisc.ac.in}
}

\maketitle

\begin{abstract}
	Function-correcting codes (FCCs) protect specified function evaluations of messages against errors while
	reducing the redundancy required for reliable communication. In this paper, we study function correction over binary asymmetric channels, where \(1\to 0\) and \(0\to 1\) errors occur in at most \(t_1\) and \(t_0\) positions, respectively, and introduce asymmetric function-correcting codes (AFCCs) based on the asymmetric distance. For systematic encoding, we establish an exact correspondence between AFCCs and irregular-asymmetric distance codes defined by a generally nonsymmetric distance requirement matrix (DRM), showing that the optimal AFCC redundancy equals the minimum length of a DRM-satisfying code. Based on this characterization, we derive general and simplified redundancy bounds, including a Plotkin-type lower bound, a refined Plotkin-type lower bound accounting for parity-vector weights, and a Gilbert--Varshamov-type upper bound, plus a further upper bound based on constant-weight codes. For the Hamming weight function, we derive additional lower bounds on the optimal redundancy and present an AFCC construction. For the Hamming weight distribution function with interval length \(\tau\), we give an explicit construction with redundancy \(t_1+t_0\), which is optimal for message length \(k\) whenever \(k\ge \tau\ge t_1+t_0+1\). We also develop a general construction and function-decoding algorithm for locally bounded functions, yielding further upper bounds for both weight functions. Finally, exploiting the algebraic structure of linear functions, we derive a specialized Plotkin-type lower bound and an upper bound.
\end{abstract}

\begin{IEEEkeywords}
	Function-correcting codes, binary asymmetric channels, asymmetric distance, distance requirement matrix, optimal redundancy, Plotkin-type bounds.
\end{IEEEkeywords}

\section{Introduction}
Conventional communication systems employ error-correcting codes (ECCs) to ensure reliable recovery of messages transmitted over noisy channels. In many applications, however, the objective of communication is not necessarily to recover the entire message but rather to determine the value of a specific function of the underlying information. Motivated by this observation, Lenz \textit{et al.} \cite{Lenz} introduced the notion of \textit{function-correcting codes} (FCCs), which ensure the reliable recovery of prescribed function values in the presence of channel errors. Since messages yielding the same function value need not be distinguished, FCCs can require significantly less redundancy than conventional ECCs that protect the entire message. While the FCC framework has been extensively investigated under various distance measures and channel models, the problem of function correction over binary asymmetric channels has not been addressed. In a binary asymmetric channel, the two error types, $0\to 1$ and $1\to 0$, occur with different probabilities, unlike the binary symmetric channel where they are equal. In the extreme case, one of the two transitions never occurs, giving the Z-channel, in which errors are unidirectional (e.g., only $1\to 0$). The Hamming distance does not fully capture the asymmetric nature of these channels. Consequently, a distance framework that explicitly accounts for the two types of errors is required to characterize the error-correcting capability of codes over such channels. The \textit{asymmetric distance} (Definition \ref{dAdefn}), which captures the two types of directional errors, provides a natural framework for this purpose. Motivated by this, we introduce \textit{asymmetric function-correcting codes} (AFCCs) and investigate the minimum redundancy required for reliable recovery of prescribed function values over binary asymmetric channels.

  \subsection{Motivation}
  
\begin{figure}[htbp]
  	\centering
  	\includegraphics[width=0.85\linewidth]{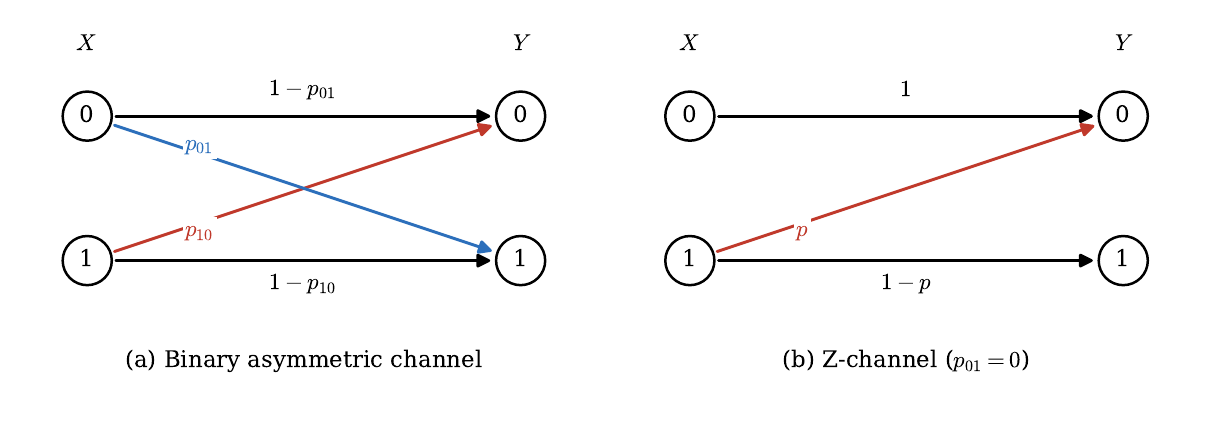}
  	\caption{Binary asymmetric channel models. (a) In the general binary
  		asymmetric channel, the crossover probabilities $p_{01}$ ($0\to1$) and
  		$p_{10}$ ($1\to0$) differ in general. (b) The Z-channel is the special case
  		$p_{01}=0$, where only $1\to0$ errors occur (written here with $p_{10}=p$).}
  	\label{fig:bac}
  \end{figure}

  Binary asymmetric channels arise in practical communication and data-storage systems in which the two types of symbol transitions occur with significantly different probabilities. For instance, nonvolatile memories such as NAND flash are susceptible to data-retention errors caused by charge leakage from the floating gate, resulting in asymmetric error patterns \cite{CaiDATE}. Similarly, optical communication systems employing photon-counting techniques can be modeled by a Z-channel, in which a transmitted \(0\) is always received correctly, whereas a transmitted \(1\) may be received as \(0\) due to the possibility of no photons being emitted during a laser pulse \cite{McElieceWelch}. The general binary asymmetric channel and the Z-channel are depicted in Fig.~\ref{fig:bac}. Such error mechanisms are not adequately characterized by treating the two types of errors identically. The asymmetric distance (Definition~\ref{dAdefn}), which accounts for the two directional error counts, provides a natural measure for characterizing the separation between binary vectors in these settings. In particular, a code with minimum asymmetric distance (Definition~\ref{mindAdefn}) at least \(t_1+t_0+1\) can correct up to \(t_1\) errors of type \(1\to 0\) and \(t_0\) errors of type \(0\to 1\) \cite{SCNR}. Thus, the asymmetric distance provides an appropriate framework for studying error protection in communication and storage systems with directional error mechanisms.
  
 In these applications, the data being transmitted or stored may be processed to obtain specific attributes, statistics, or other function values of interest. The function-correction framework introduced in \cite{Lenz} is particularly relevant in this context, as it focuses on ensuring the reliable recovery of such function values. When such function evaluations are required in systems subject to asymmetric errors, the FCC framework must be extended to account for the directional error characteristics of the underlying channel. This extension, however, introduces structural features that are absent in the conventional symmetric setting. In particular, under systematic encoding, the asymmetric-distance constraint between two encoded messages with different function values translates into an \textit{either-or} condition (Lemma~\ref{lem:OR}) involving the two directed distances between their corresponding parity vectors. Moreover, reversing the order of a message pair interchanges the two directed-distance requirements, resulting in a distance requirement matrix (DRM) whose entries are associated with ordered pairs and which is generally nonsymmetric. These features necessitate a framework for function correction over binary asymmetric channels, which we term the \textit{asymmetric function-correcting code} (AFCC) framework.

  \subsection{Related Works}
  \label{subsec:related-works}
  
  Since the introduction of FCCs
  in~\cite{Lenz}, several works have improved the bounds on the optimal redundancy and
  proposed explicit constructions. A lower bound based on the
  function-dependent graph, together with a simplified bound for linear
  functions, was obtained in~\cite{PR}. An upper bound for binary FCCs
  within a logarithmic factor of the lower bound of~\cite{Lenz} was
  established in~\cite{LS}, and improved lower and upper bounds for the
  Hamming weight function were given in~\cite{ZXZG}.
  FCCs for locally
  bounded functions, i.e., functions taking only a limited number of distinct
  values within any Hamming ball, were studied in~\cite{CSFH}.
  The framework has also been generalized in several directions.
  \emph{Function-correcting partition codes}, defined directly on partitions
  of the message space rather than on a target function, were introduced
  in~\cite{CSFH2}, and \emph{FCCs with data protection}, which protect both the
  message and its function value, were proposed in~\cite{CSFH3} and
  investigated for the Hamming code membership function in~\cite{SAARB,AAS}.
  
  Beyond the Hamming metric, FCCs have been studied over
  symbol-pair read channels~\cite{XLC},
  $b$-symbol read channels~\cite{AAY,SR}, channels matched
  to the homogeneous distance~\cite{LL}, Lee-distance
  channels~\cite{GA,HRS}, insertion-deletion channels~\cite{AA},
  the sum-rank metric~\cite{SKBS}, and the
  Rosenbloom--Tsfasman (RT) metric for parallel
  channels~\cite{LiuRT}.
  These extensions show that function correction is meaningful well beyond the
  Hamming setting. Error correction over binary asymmetric channels has been
  extensively studied. Rao and Chawla~\cite{RC}
  introduced the notion of asymmetric distance, which provides
  a metric-based characterization of asymmetric error correction.
  Subsequently, Constantin and Rao~\cite{SCNR}
  developed group-theoretic constructions of asymmetric codes
  and characterized their error-correcting capabilities. These works, however, address recovery of the entire transmitted
  codeword rather than of a prescribed function of the information vector. To
  the best of our knowledge, function correction over binary asymmetric
  channels has not been studied within the FCC framework.
  The present work addresses this gap by introducing
  asymmetric function-correcting codes (AFCCs) and developing
  a corresponding framework based on the asymmetric distance. 
   
 \subsection{Organization}
 The rest of the paper is organized as follows. Section~\ref{preliminaries} reviews asymmetric distance and the error-correcting
 capability of asymmetric distance codes, discusses the advantages of asymmetric ECCs
 over classical ECCs, and summarizes the contributions of this paper. Section~\ref{AFCCs and Irregular-Asymmetric Distance Codes} introduces the
 AFCC framework and shows that, under systematic encoding, the optimal
 redundancy equals the minimum length of an irregular-asymmetric distance
 code defined by a generally nonsymmetric distance requirement matrix. It
 also shows that every symmetric function-correcting code for $t_1+t_0$
 errors is an AFCC, so the symmetric redundancy upper-bounds the asymmetric
 one. Section~\ref{Redundancy Bounds for AFCCs} derives bounds on the optimal
 redundancy. It first gives simplified lower and upper bounds based on subsets
 of messages and on the function values, and then bounds the minimum length of
 irregular-asymmetric distance codes through a Plotkin-type lower bound, a
 refined Plotkin-type lower bound that accounts for the Hamming weights of the
 parity vectors, a Gilbert--Varshamov-type upper bound, and an upper bound, via constant-weight codes. 
 Section~\ref{Constructions} treats the Hamming weight function and the
 Hamming weight distribution function. For the former, it gives a construction
 based on parity vectors indexed by the weight modulo $t_1+t_0+1$, with
 explicit vectors for $t_1+t_0\le5$, together with simplified Plotkin-type
 lower bounds and their refined counterparts, including the bound
 $2(t_1+t_0)$; for the latter, an explicit construction that is optimal for
 $k\ge\tau\ge t_1+t_0+1$. It then
 presents a general construction and function-decoding algorithm for locally
 bounded functions, which yields further upper bounds for both weight
 functions.
 Section~\ref{PB for Linear Functions} gives a Plotkin-type lower bound and a
 message-length-independent upper bound for linear functions.
 Section~\ref{conclusion} concludes the paper and lists open problems. The proofs of the closed forms of the refined bound for $M=2,3$ are given in Appendix~\ref{app:S_M23}.\\
   
   \noindent \textit{Notations:}
   $\mathbb{N}$ and $\mathbb{N}_0$ denote the sets of positive and non-negative
   integers, respectively, and $\mathbb{F}_2$ denotes the binary field. For a
   positive integer $M$, $[M]\triangleq\{1,2,\ldots,M\}$, and $[M]^+\triangleq\max\{M,0\}$. For real numbers $a$ and $b$,
   $\max\{a,b\}$ and $\min\{a,b\}$ denote their maximum and minimum, respectively.
   The symbols $\lceil\cdot\rceil$ and $\lfloor\cdot\rfloor$ denote the ceiling
   and floor functions, $\binom{n}{m}$ is the binomial coefficient, $|\mathcal{S}|$
   is the cardinality of a set $\mathcal{S}$, and $\lor, \, \land$ denote the logical OR and logical AND, respectively. For
   $\mathbf{x},\mathbf{y}\in\mathbb{F}_2^n$, $d_H(\mathbf{x},\mathbf{y})$ denotes the
   Hamming distance, $\operatorname{w}_H(\mathbf{x})$ the Hamming weight,
   $d_{10}(\mathbf{x},\mathbf{y})\triangleq|\{i: x_i=1,\,y_i=0\}|$ and
   $d_{01}(\mathbf{x},\mathbf{y})\triangleq|\{i: x_i=0,\,y_i=1\}|$ the directed
   distances, and $d_A(\mathbf{x},\mathbf{y})\triangleq\max\{d_{10}(\mathbf{x},\mathbf{y}),
   d_{01}(\mathbf{x},\mathbf{y})\}$ the asymmetric distance. A $1\!\to\!0$ transition is called a
   $1$-error and a $0\!\to\!1$ transition a $0$-error; $t_1$ and $t_0$ denote the
   maximum numbers of $1$-errors and $0$-errors, respectively, and
   $t\triangleq t_1+t_0$, $T\triangleq t_1+t_0+1$. For a function $f$ on
   $\mathbb{F}_2^k$, $\operatorname{Im}(f)$ denotes its image and
   $E\triangleq|\operatorname{Im}(f)|$ its expressiveness. The set
   $(\mathbb{N}_0\times\mathbb{N}_0)^{M\times M}$ denotes the set of all $M\times M$
   matrices whose entries are ordered pairs of non-negative integers. For
   $\mathbf{D}$ in this set, $[\mathbf{D}]_{ij}=\big([\mathbf{D}]_{ij}^{(1)},
   [\mathbf{D}]_{ij}^{(2)}\big)$ denotes its $(i,j)$th entry, with first and second
   components $[\mathbf{D}]_{ij}^{(1)}$ and $[\mathbf{D}]_{ij}^{(2)}$.
   
\section{Preliminaries and Summary of Contributions} \label{preliminaries}
In this section, we review the basic concepts and properties of asymmetric distance codes. In particular, we recall the definition of the asymmetric distance and its relationship with the Hamming distance, and discuss the error-correcting capability of asymmetric distance codes. We then highlight the advantages of asymmetric ECCs over classical ECCs through an illustrative example. Finally, we summarize the main contributions of this paper.
\subsection{Asymmetric Distance Codes}
\begin{defn}[Asymmetric Distance \cite {RC}] \label{dAdefn}
	Let $\mathbf x = (x_1, x_2, \dots, x_n)$ and $\mathbf y = (y_1, y_2, \dots, y_n)$ be two binary $n$-tuples. The asymmetric distance between $\mathbf x$ and $\mathbf y$, denoted by $d_A(\mathbf x, \mathbf y)$, is defined as $$d_A(\mathbf x, \mathbf y) = \max\big(d_{10}(\mathbf x, \mathbf y), d_{01}(\mathbf x, \mathbf y)\big),$$
	where
		$d_{10}(\mathbf x, \mathbf y) = |\{i \mid x_i = 1 \text{ and } y_i = 0\}|, 
		\text{ and } 
		d_{01}(\mathbf x, \mathbf y) = |\{i \mid x_i = 0 \text{ and } y_i = 1\}|.$
\end{defn}
The quantities $d_{10}(\mathbf{x},\mathbf{y})$ and
$d_{01}(\mathbf{x},\mathbf{y})$ denote the number of $1\!\to\!0$ and
$0\!\to\!1$ transitions from $\mathbf x$ to $\mathbf y$, respectively. Consequently, the Hamming distance $d_H(\mathbf x, \mathbf y)$ between two binary $n$-tuples $\mathbf x$ and $\mathbf y$ can be expressed as  $d_H(\mathbf x, \mathbf y)=d_{10}(\mathbf x, \mathbf y)+d_{01}(\mathbf x, \mathbf y)$. The following lemma relates the asymmetric distance $d_A(\mathbf x, \mathbf y)$ and the Hamming distance $d_H(\mathbf x, \mathbf y)$ between two binary tuples $\mathbf x$ and $\mathbf y$. 
\begin{lem}[\!\!\cite {SCNR}]\label{lem:dadh}
	For any $\mathbf{x},\mathbf{y}\in \mathbb{F}_2^n$, the asymmetric distance and the Hamming distance satisfy
$$\frac{d_H(\mathbf{x},\mathbf{y})}{2}
	\le d_A(\mathbf{x},\mathbf{y})
	\le d_H(\mathbf{x},\mathbf{y}).$$
\end{lem} 

Furthermore, the asymmetric distance $d_A$ satisfies the axioms of a metric \cite {SCNR}. The minimum asymmetric distance of a code is defined as the smallest asymmetric distance between any pair of distinct codewords, as follows.
\begin{defn}[\!\!\cite {SCNR}] \label{mindAdefn}
	 For a binary code $\mathcal{C}\subseteq\mathbb{F}_2^n$ with $|\mathcal{C}|\geq 2$, its minimum asymmetric
	distance is defined as $d_A(\mathcal{C})
	=
	\min_{\substack{\mathbf{x},\mathbf{y}\in\mathcal{C}\\
			\mathbf{x}\neq\mathbf{y}}}
	d_A(\mathbf{x},\mathbf{y}).$
\end{defn}
 The following theorem characterizes the error-correcting capabilities of an asymmetric distance code. 
\begin{thm}[\!\!\cite {SCNR}] \label{Thm:Disjoint_suff}
	A binary code with minimum asymmetric distance $d$ can correct up to $t_1$ $1$-errors and
	up to $t_0$ $0$-errors whenever $d\ge t+1$, where $t=t_1+t_0$ and $t_1,t_0\ge0$ are integers.
\end{thm}  
In view of the above error-correction capability, we have an 
asymmetric bounded-distance decoder that uniquely identifies a 
codeword whenever the received word satisfies the prescribed error limits.
\begin{defn}[Asymmetric Bounded-Distance Decoder]
	Let $\mathcal{C}\subseteq \mathbb{F}_2^n$ be a binary code with minimum asymmetric distance $d_A(\mathcal{C}).$
	For fixed nonnegative integers \(t_1\) and \(t_0\) satisfying $d_A(\mathcal{C})\ge t_1+t_0+1,$ an asymmetric bounded-distance decoder decodes a received word \(\mathbf{z}\) to the unique codeword \(\mathbf{x}\in\mathcal{C}\) satisfying $d_{10}(\mathbf{x},\mathbf{z})\le t_1
	\,\text{ and }\,
	d_{01}(\mathbf{x},\mathbf{z})\le t_0,$
	if such a codeword exists; otherwise, it declares a decoding failure.
\end{defn}
For each codeword $\mathbf{x}\in\mathcal{C}$, we define its
\emph{asymmetric error set} as
\begin{equation*}
	S_{(t_1,t_0)}(\mathbf{x})
	=
	\left\{
	\mathbf{z}\in\mathbb{F}_2^n:
	d_{10}(\mathbf{x},\mathbf{z})\leq t_1,\;
	d_{01}(\mathbf{x},\mathbf{z})\leq t_0
	\right\}.
\end{equation*}
This set comprises all received words resulting from at most \(t_1\) \(1\)-errors and \(t_0\) \(0\)-errors in the transmission of \(\mathbf{x}\). The following lemma gives an exact characterization of when two asymmetric error sets are disjoint.
\begin{lem}\label{lem:disjoint}
	Let $\mathbf x,\mathbf y\in\mathbb F_2^n$ and $t=t_1+t_0$. Then
	$S_{(t_1,t_0)}(\mathbf x)\cap S_{(t_1,t_0)}(\mathbf y)=\varnothing$
	if and only if $d_A(\mathbf x,\mathbf y)\ge t+1$.
\end{lem}
\begin{IEEEproof}
	($\Leftarrow$) Suppose $\mathbf z\in S_{(t_1,t_0)}(\mathbf x)\cap S_{(t_1,t_0)}(\mathbf y)$. By the
	triangle inequality for directed distances,
	$d_{10}(\mathbf x,\mathbf y)\le d_{10}(\mathbf x,\mathbf z)+d_{10}(\mathbf z,\mathbf y)
	=d_{10}(\mathbf x,\mathbf z)+d_{01}(\mathbf y,\mathbf z)\le t_1+t_0$, and similarly
	$d_{01}(\mathbf x,\mathbf y)\le d_{01}(\mathbf x,\mathbf z)+d_{10}(\mathbf y,\mathbf z)\le t_0+t_1$.
	Hence $d_A(\mathbf x,\mathbf y)\le t$.
	
	($\Rightarrow$) Suppose $d_A(\mathbf x,\mathbf y)\le t$. Let $A=\{i:x_i=1,y_i=0\}$ and $B=\{i:x_i=0,y_i=1\}$,
	so $|A|=d_{10}(\mathbf x,\mathbf y)\le t$ and $|B|=d_{01}(\mathbf x,\mathbf y)\le t$.
	Define $\mathbf z$ by $z_i=x_i=y_i$ outside $A\cup B$. Split $A=A_0\cup A_1$ with
	$|A_0|=\min\{|A|,t_1\}$ and $|A_1|=|A|-|A_0|\le t_0$, and likewise $B=B_0\cup B_1$.
	Set $z_i=0$ on $A_0\cup B_0$ and $z_i=1$ on $A_1\cup B_1$. Then
	$d_{10}(\mathbf x,\mathbf z)=|A_0|\le t_1$, $d_{01}(\mathbf x,\mathbf z)=|B_1|\le t_0$,
	$d_{10}(\mathbf y,\mathbf z)=|B_0|\le t_1$ and $d_{01}(\mathbf y,\mathbf z)=|A_1|\le t_0$,
	so $\mathbf z\in S_{(t_1,t_0)}(\mathbf x)\cap S_{(t_1,t_0)}(\mathbf y)$.
\end{IEEEproof}
The sufficiency of $d_A\ge t_1+t_0+1$ for error correction, stated in Theorem~\ref{Thm:Disjoint_suff}, is due to
Constantin and Rao~\cite{SCNR}.
Hence, for a code $\mathcal C$ with $d_A(\mathcal C)\ge t_1+t_0+1$, the asymmetric error sets of distinct
codewords are pairwise disjoint, and every received word belonging to an asymmetric error set is uniquely
decoded to the corresponding codeword. 
\subsection{Asymmetric ECCs verses Classical ECCs}
\label{subsec:advantages}

A classical binary ECC correcting $t$ errors of arbitrary direction requires a minimum
Hamming distance $d_H(\mathcal{C})\ge 2t+1$. In contrast, by
Theorem~\ref{Thm:Disjoint_suff}, a minimum asymmetric distance
$d_A(\mathcal{C})\ge t+1$, where $t=t_1+t_0$, suffices to correct at most $t_1$ errors
of type $1\to0$ and at most $t_0$ errors of type $0\to1$. The asymmetric ECCs
therefore offers two key advantages over classical ECCs:

\begin{enumerate}
	\item \emph{Smaller minimum distance.}
	By Lemma~\ref{lem:dadh}, \(d_A(\mathbf{x},\mathbf{y})\ge \frac{d_H(\mathbf{x},\mathbf{y})}{2}\) for all binary vectors \(\mathbf{x}\) and \(\mathbf{y}\). Hence, the classical requirement \(d_H(\mathcal C)\ge 2t+1\) is sufficient to ensure \(d_A(\mathcal C)\ge t+1\), but the converse does not necessarily hold. Consequently, an asymmetric ECC can correct the prescribed errors under a weaker distance requirement.
	
	\item \emph{Higher information rate.}
	The weaker distance requirement allows asymmetric ECCs to accommodate more codewords
	for a given block length, potentially achieving a higher information rate
	$R=\frac{1}{n}\log_2|\mathcal{C}|$. For instance, the group-theoretic constructions
	in~\cite{SCNR} that correct a single $1$-error have more codewords than the Hamming
	code for most block lengths (Table~I in~\cite{SCNR}).
\end{enumerate}

The following example, adapted from Examples~$5$ and~$8$ of
\cite{SCNR}, illustrates both advantages for the
correction of a single $1\to0$ error.

\begin{example}\label{ex:advantage}
	Let $\mathbf v=(v_1,v_2,v_3,v_4)\in\mathbb F_2^4$,
	where $v_i\in\{0,1\},$  and define $L(\mathbf v)=\sum_{i=1}^{4}i v_i\pmod 5.$
	For each $a\in\mathbb Z_5$, define $V_a=\{\mathbf v\in\mathbb F_2^4:
	L(\mathbf v)=a\}.$
	Consider the code $\mathcal C=V_0$, given by $\mathcal C=\{0000,1001,0110,1111\}.$
	By Lemma~$7$ of \cite {SCNR}, any two distinct
	codewords in $V_0$ have asymmetric distance at least $2$.
	Consequently, $\mathcal C$ corrects any single $1\to0$
	error. The corresponding asymmetric error sets, defined
	by $S_{(1,0)}(\mathbf x)=
	\{\mathbf z:d_{10}(\mathbf x,\mathbf z)\le1,\,
	d_{01}(\mathbf x,\mathbf z)=0\},$
	are given by
	\begin{align*}
		S_{(1,0)}(0000)&=\{0000\},\\
		S_{(1,0)}(1001)&=\{1001,0001,1000\},\\
		S_{(1,0)}(0110)&=\{0110,0010,0100\},\\
		S_{(1,0)}(1111)&=\{1111,0111,1011,1101,1110\}.
	\end{align*}
	These sets are pairwise disjoint, confirming the
	single $1\to0$ error-correcting capability of $\mathcal C$.
	
	\emph{Advantage~1:} The code has minimum Hamming distance \(d_H(\mathcal C)=2\), which is insufficient to correct an arbitrary single Hamming error, as this requires \(d_H(\mathcal C)\ge3\). In contrast, its minimum asymmetric distance is \(d_A(\mathcal C)=2\), which guarantees correction of any single \(1\to0\) error.
	
	\emph{Advantage~2:} For block length $n=4$, a classical
	binary single-error-correcting code can have at most two
	codewords. In contrast,
	$|\mathcal C|=4$, yielding an information rate $R=\frac{1}{4}\log_2 4=\frac12,$
	which is twice the maximum classical rate of $\frac14$.
	
\end{example}

\subsection{Contributions}
The main contributions of this paper are summarized as follows:

\begin{itemize}
	\item 
	We introduce an AFCC framework for binary asymmetric channels and show that, under systematic encoding, the asymmetric-distance requirement between codewords with different function values reduces to an either-or (Lemma~\ref{lem:OR}) condition on the directed distances between their parity vectors. This leads to a generally nonsymmetric distance requirement matrix (DRM), indexed by ordered pairs, and the notion of irregular-asymmetric distance codes ($\mathbf{D}$-codes). We also show that every symmetric FCC for $t_1+t_0$ errors is an AFCC, so the symmetric redundancy upper-bounds the asymmetric one.
	
	\item 
	For the proposed framework, we derive a Plotkin-type lower bound and a refined Plotkin-type lower bound, which accounts for the coupling of $d_{10}$ and $d_{01}$ through the Hamming weights of the parity vectors, together with a Gilbert--Varshamov-type upper bound on the minimum length of a $\mathbf D$-code, and hence on the optimal redundancy. Additionally, we establish an upper bound on the minimum length of a $\mathbf D$-code via constant-weight binary codes.
	
	\item 
	For the Hamming weight function, we specialize the Plotkin-type bound and its refinement and derive explicit lower bounds using selected subsets of messages. In particular, the refined bound gives a lower bound of $2(t_1+t_0)$ on the optimal redundancy for $k\ge2$, which improves on the basic bound for large $t_1+t_0$. We also present a construction based on parity vectors indexed by the weight modulo $t_1+t_0+1$, with explicit vectors for $t_1+t_0\le5$. In the case of the Hamming weight distribution function with interval length $\tau$, we provide a construction with redundancy $t_1+t_0$, which is optimal when $k\ge\tau\ge t_1+t_0+1$.
	
	\item 
	Beyond these specific functions, we develop a general construction for AFCCs corresponding to locally $(t_1+t_0,\lambda)$-bounded functions, along with a corresponding function-decoding algorithm. By establishing the local boundedness of both weight functions, we further obtain upper bounds on their optimal redundancy.
	
	\item
	In addition, for linear functions of rank $\ell$, we derive a Plotkin-type lower bound in terms of the message length $k$, the error parameters $t_1+t_0$, the rank $\ell$, and the total Hamming weight $s$ of the kernel. The bound is sharpened by computing the sum of asymmetric distances exactly over all pairs, rather than bounding it by Hamming distances. We also give an upper bound that is independent of the message length \(k\).
\end{itemize}
Table~\ref{tab:summary} lists, for each class of functions considered, the lower and upper bounds on the optimal redundancy $r_f(k,t_1,t_0)$ of $(t_1,t_0)$-AFCCs obtained in this paper, with $t=t_1+t_0$ and $T=t+1$. The upper bounds are constructive.
\begin{table*}[htbp]
	\centering
	\caption{Summary of bounds on the optimal redundancy $r_f(k,t_1,t_0)$ of $(t_1,t_0)$-AFCCs.}
	\label{tab:summary}
	\footnotesize
	\renewcommand{\arraystretch}{1.65}
	\begin{tabular}{>{\raggedright\arraybackslash}p{3.2cm}|%
			>{\raggedright\arraybackslash}p{6.2cm}|%
			>{\raggedright\arraybackslash}p{7.2cm}}
		\hline
		Function & Lower bound on $r_f$ & Upper bound on $r_f$\\
		\hline
		General $f$
		& $N(\mathbf D_f(\mathbf u_1,\dots,\mathbf u_M))$ (Cor.~\ref{cor1}),\newline
		$t$ if $|\operatorname{Im}(f)|\ge2$ (Cor.~\ref{cor1}),\newline
		Plotkin-type (Theorem~\ref{lempb}),\newline
		refined Plotkin-type (Thm.~\ref{thm:refined_plotkin}).
		& $N(\mathbf D_f(f_1,\dots,f_E))$ (Thm.~\ref{thm2}),\newline
		GV-type (Lemma~\ref{lemma:GV}),\newline
		$n_{\mathrm{cw}}(E,2d^*) \;\leq\; Ed^*$ (Thm.~\ref{genub}),\newline
		$r^{\mathrm{FCC}}_f(k,t)$ (Prop.~\ref{prop:sym}).\\
		\hline
		Hamming weight $\operatorname{w}_H$
		& Plotkin-type, maximized over $M$ (Cor.~\ref{cor:simplotkin}),\newline
		refined Plotkin-type: $2t$ for $k\ge2$ (Cor.~\ref{cor:hw23}); larger for some $k$ (Table~\ref{tab:refPB}).
		& weight-$\bmod \,T$ construction, $t\le5$ (Constr.~\ref{conshw}),\newline
		$n_\lambda t$, $\lambda=\min\{k+1,2t+1\}$ (Cor.~\ref{cor:hw-redundancy}).\\
		\hline
		Weight distribution $\Delta_\tau$
		& $t$ (Cor.~\ref{cor1}).
		& $t$ for $\tau\ge T$ (Constr.~\ref{constr:hwdf}), optimal for $k\ge\tau\ge t+1$,\newline
		$t+1$ if $\lambda=2$ (Cor.~\ref{cor:hwd-redundancy}),\newline
		$n_\lambda t$ if $\lambda\ge3$ (Cor.~\ref{cor:hwd-redundancy}).\\
		\hline
		Locally binary
		& $t$ (Cor.~\ref{cor:locally-binary}).
		& $t+1$ (Lemma~\ref{lem:lbinf}).\\
		\hline
		Locally $(t,\lambda)$-bounded, $\lambda\ge3$
		& --
		& $n_\lambda t$ (Lemma~\ref{lem:lbcons}).\\
		\hline
		Linear, rank $\ell$
		& $\max\{B_1,B_2\}$ (Theorem~\ref{PB:linear}).
		& $n_{\mathrm{cw}}(2^\ell, 2t) \le 2^\ell t$ (\ref{eq:lin-ub}).\\
		\hline
	\end{tabular}
\end{table*}

\section{Asymmetric Function-Correcting Codes and Irregular-Asymmetric Distance Codes} \label{AFCCs and Irregular-Asymmetric Distance Codes}
In this section, we introduce asymmetric function-correcting codes (AFCCs)
for binary asymmetric channels. Under systematic encoding, we show that the
asymmetric-distance requirement between codewords with different function
values reduces to an either-or condition (Lemma~\ref{lem:OR}) on the directed distances between their parity vectors. This condition leads to a distance requirement matrix
(DRM) that is, in general, nonsymmetric, and to the notion of
irregular-asymmetric distance codes (D-codes). We then establish that the
optimal redundancy of an AFCC equals the minimum length of a D-code
satisfying the corresponding DRM, and conclude by comparing AFCCs with
symmetric function-correcting codes.
\subsection{Asymmetric Function-Correcting Codes}
Let $\mathbf{u}\in\mathbb F_2^k$ be a message and let
$f:\mathbb F_2^k\to \operatorname{Im}(f)\triangleq\{f(\mathbf u):\mathbf u\in\mathbb F_2^k\}$
be a target function with expressiveness $E=|\operatorname{Im}(f)|\le 2^k$.
The message is encoded systematically as $\mathrm{Enc}:\mathbb F_2^k\to\mathbb F_2^{k+r},\,
\mathrm{Enc}(\mathbf u)=\big(\mathbf u,\mathbf p_\mathbf u\big),$
where $\mathbf p_\mathbf u \in\mathbb F_2^r$ is the redundancy vector. The codeword is sent over a binary asymmetric channel that introduces at most $t_1$ $1$-errors and at most $t_0$
$0$-errors, i.e., the received vector $\mathbf y\in\mathbb F_2^{k+r}$ lies in
\[
S_{(t_1,t_0)}(\mathbf{x})=\{\mathbf y:\ d_{10}(\mathbf x,\mathbf y)\le t_1,\ d_{01}(\mathbf x,\mathbf y)\le t_0\},
\qquad \mathbf x=\mathrm{Enc}(\mathbf u).
\] 
Recall that \(T=t_1+t_0+1\) is the minimum asymmetric distance required for correcting at most \(t_1\) \(1\)-errors and \(t_0\) \(0\)-errors.
The formal definition of a $(t_1, t_0)$ AFCC is given below. 
\begin{defn} \label{AFCC}
	An encoding function
	\(\mathrm{Enc}:\mathbb F_2^k\to \mathbb F_2^{k+r}\), $\mathrm{Enc}(\mathbf{u})
	=
	\big(\mathbf{u},\mathbf{p}_\mathbf{u}\big)$ defines a $(t_1, t_0)$ asymmetric function-correcting code (AFCC) for the function \(f:\mathbb F_2^k\to \operatorname{Im}(f)\) if for all
	\(\mathbf u,\mathbf v\in\mathbb F_2^k\) satisfying
	\(f(\mathbf u)\neq f(\mathbf v)\), it holds that  $d_A\big(\mathrm{Enc}(\mathbf u),
	\mathrm{Enc}(\mathbf v)\big)
	\ge T.$
\end{defn} We highlight two special cases of Definition~\ref{AFCC}.
\begin{rem}
	The case \(t_0=0\) corresponds to the Z-channel, in which only \(1\)-errors occur. Here \(T=t_1+1\), and the AFCC condition reduces to \(d_A(\mathrm{Enc}(\mathbf u),\mathrm{Enc}(\mathbf v))\ge t_1+1\) whenever \(f(\mathbf u)\ne f(\mathbf v)\). Symmetrically, \(t_1=0\) corresponds to the reverse Z-channel, in which only \(0\)-errors occur, with \(T=t_0+1\). All results in this paper therefore specialize to these channels by substituting the corresponding value of \(T\). Note that \(t_1=t_0=e\) permits up to \(e\) errors of each type, so it does not model a binary symmetric channel with at most \(e\) errors in total.
\end{rem}

\begin{figure}[htbp]
	\centering
	\includegraphics[width=0.52\columnwidth]{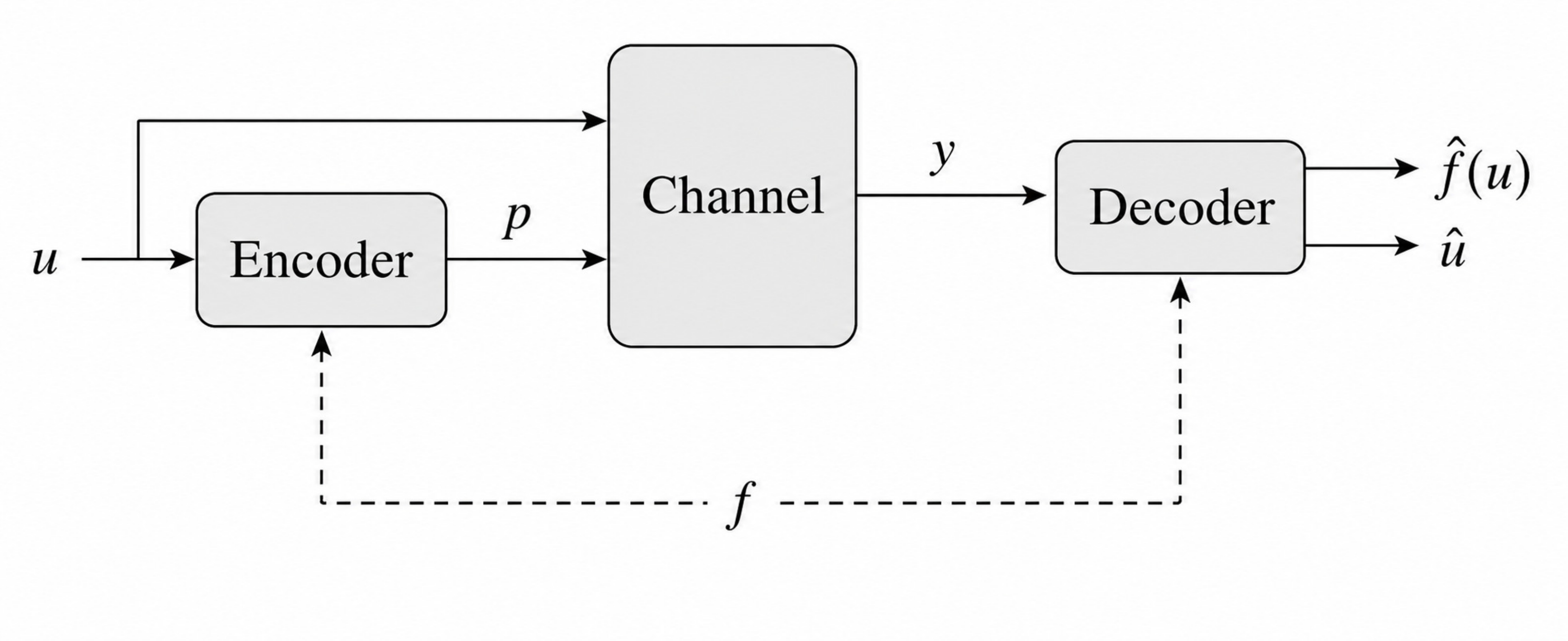}
	\caption{System model of an AFCC.}
	\label{fig:afcc_model}
\end{figure}

By Definition~\ref{AFCC}, for any received vector $\mathbf y\in S_{(t_1,t_0)}(\mathrm{Enc}(\mathbf u)) $, i.e., obtained from $\mathrm{Enc}(\mathbf u)$ through at most $t_1$  $1$-errors and at most $t_0$ $0$-errors, the receiver can uniquely recover $f(\mathbf u)$, provided that both the function $f$ and the encoding function $\mathrm{Enc}$ are known.
Given an information vector $\mathbf u\in\mathbb F_2^k$, the encoder computes the parity vector $\mathbf p_\mathbf u\in\mathbb F_2^r$ according to the prescribed construction and outputs the systematic codeword $\mathrm{Enc}(\mathbf u)=\big(\mathbf u,\mathbf p_\mathbf u\big)\in\mathbb F_2^{k+r}$. The parity vector is constructed such that for any pair $(\mathbf u,\mathbf v)$ with $f(\mathbf u)\neq f(\mathbf v)$, the corresponding codewords satisfy $d_A\big(\mathrm{Enc}(\mathbf u),\mathrm{Enc}(\mathbf v)\big)\ge T$. The resulting system model is shown in Fig.~\ref{fig:afcc_model}.

Let $\mathbf y$ be the received vector over the binary asymmetric channel. The decoder performs asymmetric bounded-distance decoding, i.e., it searches for a message $\hat{\mathbf u}\in\mathbb F_2^k$ satisfying
$d_{10}\big(\mathrm{Enc}(\hat{\mathbf u}),\mathbf y\big)\le t_1
\,\text{and}\,
d_{01}\big(\mathrm{Enc}(\hat{\mathbf u}),\mathbf y\big)\le t_0,$
and outputs the estimated function value $f(\hat{\mathbf u})$; if no such $\hat{\mathbf u}$ exists, it declares a decoding failure.
Since the code satisfies $d_A\big(\mathrm{Enc}(\mathbf u),\mathrm{Enc}(\mathbf v)\big)\ge T$ whenever $f(\mathbf u)\neq f(\mathbf v)$, the sets $\mathcal S_{(t_1,t_0)}(\mathrm{Enc}(\mathbf u))$ and $\mathcal S_{(t_1,t_0)}(\mathrm{Enc}(\mathbf v))$ are disjoint for such pairs. Hence, for any error pattern with at most $t_1$ $1$-errors and at most $t_0$ $0$-errors, the asymmetric bounded-distance decoder uniquely determines the correct function value. The distance condition in Definition~\ref{AFCC} is not merely sufficient for recovering $f$; the next remark
shows that it is also necessary. 
\begin{rem}
	The condition in Definition~\ref{AFCC} is also necessary. If
	$d_A(\mathrm{Enc}(\mathbf u),\mathrm{Enc}(\mathbf v))\le t_1+t_0$ for some $\mathbf u,\mathbf v$ with
	$f(\mathbf u)\ne f(\mathbf v)$, then by Lemma~\ref{lem:disjoint} some received word $\mathbf z$ lies in both
	$S_{(t_1,t_0)}(\mathrm{Enc}(\mathbf u))$ and $S_{(t_1,t_0)}(\mathrm{Enc}(\mathbf v))$, so no decoder can
	determine $f$ on $\mathbf z$. This holds for every encoder, not only systematic ones.
\end{rem}

Next, we define the optimal redundancy of an AFCC for the function \(f\).
\begin{defn}
	The optimal redundancy $r_f(k, t_1, t_0)$ of a $(t_1, t_0)$ AFCC for $f$ is the smallest nonnegative integer $r$ for which there exists a $(t_1, t_0)$ AFCC for $f$ with encoding function $\mathrm{Enc}:\mathbb{F}_2^k\to \mathbb{F}_2^{k+r}$.
\end{defn} The following lemma characterizes the AFCC condition for systematic encoding through an equivalent condition on their parity vectors.

\begin{lem}\label{lem:OR}
Consider a systematic encoding of the form
\(\mathrm{Enc}(\mathbf{u})=(\mathbf{u},\mathbf{p}_{\mathbf{u}})\).
For any \(\mathbf{u}_i,\mathbf{u}_j\in\mathbb F_2^k\), the following
equivalence holds
\[
\begin{aligned}
	d_A\big(\mathrm{Enc}(\mathbf{u}_i),\mathrm{Enc}(\mathbf{u}_j)\big)
	\ge T
	\iff\;&
	d_{10}(\mathbf{p}_{\mathbf{u}_i},\mathbf{p}_{\mathbf{u}_j})
	\ge [T-d_{10}(\mathbf{u}_i,\mathbf{u}_j)]^+ \\
	&\lor \\
	&d_{01}(\mathbf{p}_{\mathbf{u}_i},\mathbf{p}_{\mathbf{u}_j})
	\ge [T-d_{01}(\mathbf{u}_i,\mathbf{u}_j)]^+.
\end{aligned}
\]
\end{lem}
\begin{IEEEproof}
	By the definition of the asymmetric distance and the additivity of the directed asymmetric distances, we have 
	\[
		d_A\big(\mathrm{Enc}(\mathbf{u}_i),
		\mathrm{Enc}(\mathbf{u}_j)\big)\\
		=\max\Big\{
		d_{10}(\mathbf{u}_i,\mathbf{u}_j)
		+d_{10}(\mathbf{p}_{\mathbf{u}_i},\mathbf{p}_{\mathbf{u}_j}),
		d_{01}(\mathbf{u}_i,\mathbf{u}_j)
		+d_{01}(\mathbf{p}_{\mathbf{u}_i},\mathbf{p}_{\mathbf{u}_j})
		\Big\}.
	\]
	Consequently, the condition
	\(d_A(\mathrm{Enc}(\mathbf{u}_i),\mathrm{Enc}(\mathbf{u}_j))
	\ge T\) holds if and only if at least one of the two
	terms in the maximum is at least \(T\).
	Rearranging the resulting inequalities and using the
	nonnegativity of the directed asymmetric distances gives
	\[
		d_{10}(\mathbf{p}_{\mathbf{u}_i},\mathbf{p}_{\mathbf{u}_j})
		\ge [T-d_{10}(\mathbf{u}_i,\mathbf{u}_j)]^+ \,
		\lor \,
		d_{01}(\mathbf{p}_{\mathbf{u}_i},\mathbf{p}_{\mathbf{u}_j})
		\ge [T-d_{01}(\mathbf{u}_i,\mathbf{u}_j)]^+.
	\]
\end{IEEEproof}

\subsection{Distance Requirement Matrix and D-Codes}
Motivated by Lemma~\ref{lem:OR}, we introduce the distance requirement matrix (DRM) in the asymmetric setting, which captures the directional parity-distance requirements that an AFCC for $f$ must satisfy.

\begin{defn}\label{def:DRM}
	Let \(\mathbf{u}_1,\mathbf{u}_2,\ldots,\mathbf{u}_M
	\in\mathbb F_2^k\). The distance requirement matrix of a function
	\(f:\mathbb F_2^k\to\operatorname{Im}(f)\), denoted by
	\(\mathbf{D}_f(t_1,t_0,\mathbf{u}_1,\ldots,\mathbf{u}_M)\),
	is an \(M\times M\) matrix with ordered-pair entries given by
	\[
	[\mathbf{D}_f(t_1,t_0,\mathbf{u}_1,\ldots,\mathbf{u}_M)]_{ij}=
	\begin{cases}
		\big(
		[T-d_{10}(\mathbf{u}_i,\mathbf{u}_j)]^+,\,
		[T-d_{01}(\mathbf{u}_i,\mathbf{u}_j)]^+
		\big),&\text{if  }
		f(\mathbf{u}_i)\ne f(\mathbf{u}_j),\\[2pt]
		(0,0),&\text{otherwise},
	\end{cases}
	\]
	where \([x]^+=\max\{x,0\}\).
\end{defn}

For convenience, we denote the first and second components of the ordered-pair $[\mathbf{D}_f(t_1,t_0,\mathbf{u}_1,\ldots,\mathbf{u}_M)]_{ij}$ by \([\mathbf D]_{ij}^{(1)}\) and \([\mathbf D]_{ij}^{(2)}\), respectively. Thus,
\[
[\mathbf D]_{ij}^{(1)}=
\begin{cases}
	[T-d_{10}(\mathbf u_i,\mathbf u_j)]^+,
	&\text{if } f(\mathbf u_i)\ne f(\mathbf u_j),\\
	0,&\text{otherwise},
\end{cases}
\]
\[
[\mathbf D]_{ij}^{(2)}=
\begin{cases}
	[T-d_{01}(\mathbf u_i,\mathbf u_j)]^+,
	&\text{if } f(\mathbf u_i)\ne f(\mathbf u_j),\\
	0,&\text{otherwise}.
\end{cases}
\]

The following remark highlights the asymmetric nature of the DRM and the relationship between its entries corresponding to reversed index pairs.

\begin{rem}
	Unlike the conventional distance requirement matrix, the DRM in the
	asymmetric setting is generally not symmetric. In particular, for
	\(i,j\in\{1,\ldots,M\}\), $[\mathbf D]_{ji}
	=
	\big([\mathbf D]_{ij}^{(2)},[\mathbf D]_{ij}^{(1)}\big),$
	where \([\mathbf D]_{ij}^{(1)}\) and
	\([\mathbf D]_{ij}^{(2)}\) denote the first and second components
	of \([\mathbf D]_{ij}\), respectively. This follows from $d_{10}(\mathbf u_j,\mathbf u_i)=d_{01}(\mathbf u_i,\mathbf u_j)$
	and $d_{01}(\mathbf u_j,\mathbf u_i)=d_{10}(\mathbf u_i,\mathbf u_j).$
	Thus, the two components of the DRM entry are interchanged when
	the indices \(i\) and \(j\) are reversed.
\end{rem}
The following example illustrates the construction of the DRM in the binary asymmetric setting.
\begin{example}\label{ex:asymmetric_DRM}
	Consider the function \(f:\mathbb F_2^2\to\{0,1,2\}\) defined by
	\(f(\mathbf{u})=\operatorname{w}_H(\mathbf{u})\), and let
	\((t_1,t_0)=(1,0)\) or \((0,1)\). For $\mathbf{u}_1=00,\,
	\mathbf{u}_2=01,\,
	\mathbf{u}_3=10,\,
	\mathbf{u}_4=11$ with $f(\mathbf{u}_1)=0$, $f(\mathbf{u}_2)=f(\mathbf{u}_3)=1$, and $f(\mathbf{u}_4)=2,$
	the corresponding distance requirement matrix is
	\[
	\renewcommand{\arraystretch}{1.35}
	\setlength{\arraycolsep}{6pt}
	\mathbf{D}(t_1,t_0,\mathbf{u}_1, \mathbf{u}_2, \mathbf{u}_3, \mathbf{u}_4)=\mathbf{D}=
	\begin{blockarray}{c*{4}{c}}
		& \mathbf{u}_1 & \mathbf{u}_2 & \mathbf{u}_3 & \mathbf{u}_4 \\
		\begin{block}{c[*{4}{c}]}
			\mathbf{u}_1 & (0,0) & (2,1) & (2,1) & (2,0) \\
			\mathbf{u}_2 & (1,2) & (0,0) & (0,0) & (2,1) \\
			\mathbf{u}_3 & (1,2) & (0,0) & (0,0) & (2,1) \\
			\mathbf{u}_4 & (0,2) & (1,2) & (1,2) & (0,0) \\
		\end{block}
	\end{blockarray}.
	\]
\end{example}
To facilitate the construction of AFCCs, we next introduce the notion of an irregular-asymmetric distance code (\(\mathbf{D}\)-code).
\begin{defn}\label{def:irregular_asymmetric_code}
	Let \(\mathbf D\in(\mathbb N_0\times\mathbb N_0)^{M\times M}\) be an \(M\times M\) matrix whose entries are ordered pairs of nonnegative integers. A set
	\(\mathcal{P}=\{\mathbf{p}_1,\mathbf{p}_2,\ldots,\mathbf{p}_M\}
	\subseteq\mathbb{F}_2^r\) is called a
	\(\mathbf{D}\)-code if there exists an ordering of its codewords
	such that, for all \(i,j\in[M]\), $d_{10}(\mathbf{p}_i,\mathbf{p}_j)
	\ge [\mathbf{D}]_{ij}^{(1)}
	\lor
	d_{01}(\mathbf{p}_i,\mathbf{p}_j)
	\ge [\mathbf{D}]_{ij}^{(2)},$
	where \([\mathbf{D}]_{ij}^{(1)}\) and
	\([\mathbf{D}]_{ij}^{(2)}\) denote the first and second
	components of the ordered pair \([\mathbf{D}]_{ij}\),
	respectively.
	Further, we define \(N(\mathbf{D})\) as the smallest integer
	\(r\) such that there exists a \(\mathbf{D}\)-code of length
	\(r\).
\end{defn}

The following example illustrates the existence of a \(\mathbf D\)-code satisfying the asymmetric distance requirements specified by a given DRM.
\begin{example}\label{ex:D-code}
	Consider the DRM
	\(\mathbf{D}(t_1,t_0,\mathbf{u}_1,\mathbf{u}_2,
	\mathbf{u}_3,\mathbf{u}_4)\) given in
	Example~\ref{ex:asymmetric_DRM}, for
	\((t_1,t_0)=(1,0)\) or \((0,1)\). Choose the parity vectors $\mathbf{p}_1=00,\,
	\mathbf{p}_2=01,\,
	\mathbf{p}_3=01,\,
	\text{ and } \mathbf{p}_4=11.$
	The resulting directed-distance matrix is given by
	\[
	\renewcommand{\arraystretch}{1.35}
	\setlength{\arraycolsep}{6pt}
	\begin{blockarray}{c*{4}{c}}
		& \mathbf{p}_1 & \mathbf{p}_2 & \mathbf{p}_3 & \mathbf{p}_4\\
		\begin{block}{c[*{4}{c}]}
			\mathbf{p}_1 & (0,0) & (0,1) & (0,1) & (0,2)\\
			\mathbf{p}_2 & (1,0) & (0,0) & (0,0) & (0,1)\\
			\mathbf{p}_3 & (1,0) & (0,0) & (0,0) & (0,1)\\
			\mathbf{p}_4 & (2,0) & (1,0) & (1,0) & (0,0)\\
		\end{block}
	\end{blockarray},
	\]
	where the \((i,j)\)-th entry is $\big(d_{10}(\mathbf{p}_i,\mathbf{p}_j),
	d_{01}(\mathbf{p}_i,\mathbf{p}_j)\big).$
	It can be readily verified that, for every \(i,j\in\{1,2,3,4\}\),
	the corresponding directed-distance pair satisfies at least one
	of the two distance requirements specified by
	\(\mathbf{D}\). Hence, the chosen parity vectors form a
	\(\mathbf{D}\)-code.
\end{example}

The following theorem establishes the connection between AFCCs and irregular-asymmetric distance codes.
\begin{thm}\label{thm:main}
	For any function $f: \mathbb F_2^k \to \operatorname{Im}(f)$ and $\{\mathbf u_1, \dots, \mathbf u_{2^k}\}=\mathbb F_2^k,$ we have 
	\[ r_f(k, t_1, t_0)=N\big(\mathbf D_f(t_1, t_0, \mathbf u_1, \dots, \mathbf u_{2^k})\big).
	\]
\end{thm}

\begin{IEEEproof}
	Let $\mathbf D=\mathbf D_f(t_1,t_0,\mathbf u_1,\dots,\mathbf u_{2^k})$.
	Throughout the proof, let
	$\mathbf p_i\triangleq\mathbf p_{\mathbf u_i}$ denote the redundancy vector
	associated with $\mathbf u_i$.
	
    We first show that $r_f(k,t_1,t_0)\geq N(\mathbf D)$ is necessary.
    Suppose, to the contrary, that
    $r_f(k,t_1,t_0)<N(\mathbf D)$. Let
    $\operatorname{Enc}(\mathbf u)=(\mathbf u,\mathbf p_{\mathbf u})$
    be an optimal AFCC for $f$, with redundancy
    $r=r_f(k,t_1,t_0)$, and denote the corresponding parity vectors by
    $\mathbf p_1,\ldots,\mathbf p_{2^k}\in\mathbb F_2^r$. Since
    $r<N(\mathbf D)$, these parity vectors cannot form a
    $\mathbf D$-code. Therefore, there exist indices $i\neq j$ such that
    $d_{10}(\mathbf p_i,\mathbf p_j)<[\mathbf D]_{ij}^{(1)}$ and
    $d_{01}(\mathbf p_i,\mathbf p_j)<[\mathbf D]_{ij}^{(2)}$.
    Since $[\mathbf D]_{ij}=(0,0)$ whenever $f(\mathbf u_i)=f(\mathbf u_j)$ and distances are
    nonnegative, this forces $f(\mathbf u_i)\neq f(\mathbf u_j)$.
    Thus neither condition in Lemma~\ref{lem:OR} is satisfied, implying that
    $d_A(\operatorname{Enc}(\mathbf u_i),\operatorname{Enc}(\mathbf u_j))<T$ for a pair
    with $f(\mathbf u_i)\neq f(\mathbf u_j)$,
    which contradicts the AFCC condition in Definition~\ref{AFCC}.
	
	We next show that $r_f(k,t_1,t_0)\leq N(\mathbf D)$ is sufficient. Let
	$r=N(\mathbf D)$, and consider a $\mathbf D$-code
	$\mathbf p_1,\ldots,\mathbf p_{2^k}\in\mathbb F_2^r$, ordered such
	that $\mathbf p_i$ is associated with $\mathbf u_i$. Define the
	systematic encoder
	$\operatorname{Enc}(\mathbf u_i)=(\mathbf u_i,\mathbf p_i)$,
	for $i=1,\ldots,2^k$. Since the parity vectors form a
	$\mathbf D$-code, for every pair of messages $\mathbf u_i,\mathbf u_j$
	with $f(\mathbf u_i)\neq f(\mathbf u_j)$, they satisfy
	\[
	  d_{10}(\mathbf p_i,\mathbf p_j) \geq[T-d_{10}(\mathbf u_i,\mathbf u_j)]^+ \,
	  \lor \,
	  d_{01}(\mathbf p_i,\mathbf p_j) \geq[T-d_{01}(\mathbf u_i,\mathbf u_j)]^+.
	\]
	It follows from Lemma~\ref{lem:OR} that
	$d_A(\operatorname{Enc}(\mathbf u_i),
	\operatorname{Enc}(\mathbf u_j))\geq T$.
	Thus, $\operatorname{Enc}$ is an AFCC for $f$ with redundancy
	$r=N(\mathbf D)$. Consequently,
	$r_f(k,t_1,t_0)\leq N(\mathbf D)$.
	
	Combining the two inequalities, we obtain $r_f(k,t_1,t_0)
	=N\big(\mathbf D_f(t_1,t_0,\mathbf u_1,\dots,\mathbf u_{2^k})\big).$
\end{IEEEproof}

\subsection{Comparison with Symmetric Function-Correcting Codes}
\label{subsec:symmetric}
For $f:\mathbb F_2^k\to\operatorname{Im}(f)$ and $e\in\mathbb N$, let
$r^{\mathrm{FCC}}_f(k,e)$ denote the optimal redundancy of the
function-correcting code of~\cite{Lenz} correcting $e$ substitution errors,
i.e., the smallest $r$ for which a systematic encoder
$\mathrm{Enc}(\mathbf u)=(\mathbf u,\mathbf p_{\mathbf u})$ exists with
$d_H(\mathrm{Enc}(\mathbf u),\mathrm{Enc}(\mathbf v))\ge 2e+1$ whenever
$f(\mathbf u)\ne f(\mathbf v)$.

\begin{prop}\label{prop:sym}
	For every function $f$ and all $t_1,t_0\in\mathbb N_0$ with $t=t_1+t_0$,
	\begin{equation*}
		r_f(k,t_1,t_0)\;\le\; r^{\mathrm{FCC}}_f(k,t).
	\end{equation*}
	Moreover, every function-correcting code for $t$ substitution errors is a
	$(t_1,t_0)$ AFCC for every split of $t$.
\end{prop}
\begin{IEEEproof}
	Let $\mathrm{Enc}$ be a systematic encoder attaining $r^{\mathrm{FCC}}_f(k,t)$.
	For $f(\mathbf u)\ne f(\mathbf v)$, Lemma~\ref{lem:dadh} gives
	\[
	d_A\big(\mathrm{Enc}(\mathbf u),\mathrm{Enc}(\mathbf v)\big)
	\ge \Big\lceil \tfrac12\, d_H\big(\mathrm{Enc}(\mathbf u),\mathrm{Enc}(\mathbf v)\big)\Big\rceil
	\ge \Big\lceil \tfrac{2t+1}{2}\Big\rceil = t+1 = T.
	\]
	Hence $\mathrm{Enc}$ satisfies Definition~\ref{AFCC} with the same redundancy.
\end{IEEEproof}

Proposition~\ref{prop:sym} makes every FCC construction available as an AFCC
construction, so the redundancy of the symmetric FCC at the same $t$ is the
natural baseline against which the bounds of this paper should be read; in
particular, all upper bounds on $r_f(k,t_1,t_0)$ derived below may be
replaced by their minimum with $r^{\mathrm{FCC}}_f(k,t)$. Table~\ref{tab:sym}
compares the two for the Hamming weight function.

\begin{table}[h]
	\centering
	\caption{Optimal redundancy for the Hamming weight function ($k=5$) of
		AFCC versus the symmetric FCC with the same $t=t_1+t_0$. The values of $r^{\mathrm{FCC}}_{\mathrm w}(k,t)$ for $t=1,2$ and $k>2$ are from~\cite{Lenz}; all other entries, including
		$r_{\mathrm w}(k,t_1,t_0)$, are obtained by computer search.}
	\label{tab:sym}
	\renewcommand{\arraystretch}{1.4}
	\begin{tabular}{c|c|c}
		\hline
		$t$ & $r_{\operatorname{w}}(k,t_1,t_0)$ & $r^{\mathrm{FCC}}_{\operatorname{w}}(k,t)$\\
		\hline
		1 & 2 & 3\\
		2 & 4 & 6\\
		3 & 7 & 9\\
		4 & 9 & 13\\
		\hline
	\end{tabular}
\end{table}

\section{Redundancy Bounds for AFCCs}\label{Redundancy Bounds for AFCCs}
Using the equivalence between AFCCs and D-codes established in
Section~\ref{AFCCs and Irregular-Asymmetric Distance Codes}, we derive
lower and upper bounds on the optimal redundancy $r_f(k,t_1,t_0)$.
We first obtain bounds based on D-codes associated with subsets of
messages and function values, yielding a lower bound of
$t_1+t_0$ and a simpler upper bound depending on $f$ only through its
image. 
\subsection{Simplified Redundancy Bounds}
We derive simplified bounds on the optimal redundancy of AFCCs.
To this end, we first consider an arbitrary subset of
$M\leq 2^k$ information vectors
$\{\mathbf u_1,\mathbf u_2,\ldots,\mathbf u_M\}
\subseteq\mathbb{F}_2^k$, and establish a lower bound on the
optimal redundancy required to satisfy the associated
asymmetric distance constraints.
\begin{cor}\label{cor1}
	Let $\{\mathbf{u}_1, \ldots, \mathbf{u}_M\}$ be an arbitrary subset of $\mathbb F_2^k$. Then the optimal redundancy of an AFCC for $f$ satisfies $r_{f}(k, t_1, t_0) \ge N\big (\boldsymbol {D}_{f}(t_1, t_0,\boldsymbol {u}_{1},\ldots,\boldsymbol {u}_{M})\big).$ Furthermore, for any function $f$ with $|Im(f)| \ge 2$, $r_{f}(k, t_1, t_0) \ge t_1+t_0.$
\end{cor}

\begin{IEEEproof}
	The first statement follows immediately from the fact that any valid systematic encoding $\mathrm{Enc}:\mathbb F_2^k\to\mathbb F_2^{k+r},
	\,
	\mathrm{Enc}(\mathbf u)=(\mathbf u,\mathbf p_{\mathbf u}),$
	satisfying the AFCC conditions in Lemma~\ref{lem:OR} must also satisfy the corresponding distance requirements when restricted to any subset of information vectors.
	
	We next establish a universal lower bound on the optimal redundancy. For any function \(f\) satisfying \(|\operatorname{Im}(f)|\geq 2\), there exist two information vectors \(\mathbf u_1,\mathbf u_2\in\mathbb F_2^k\) such that \(f(\mathbf u_1)\neq f(\mathbf u_2)\) and \(d_A(\mathbf u_1,\mathbf u_2)=1\). Since \(d_A(\mathbf u_1,\mathbf u_2)=1\), the pair \((d_{10}(\mathbf u_1,\mathbf u_2),d_{01}(\mathbf u_1,\mathbf u_2))\) can take one of the three values \((1,0)\), \((0,1)\), or \((1,1)\). By Lemma~\ref{lem:OR}, the corresponding parity vectors satisfy
		$d_{10}(\mathbf p_1,\mathbf p_2) \geq t_1+t_0
		\,\lor\,
		d_{01}(\mathbf p_1,\mathbf p_2)\geq T, \quad
		d_{10}(\mathbf p_1,\mathbf p_2)\geq T
		\,\lor\,
		d_{01}(\mathbf p_1,\mathbf p_2)\geq t_1+t_0, \quad
		d_{10}(\mathbf p_1,\mathbf p_2)\geq t_1+t_0
		\,\lor\,
		d_{01}(\mathbf p_1,\mathbf p_2)\geq t_1+t_0.$

	In all three cases, at least one of the directed asymmetric distances between the parity vectors is at least \(t_1+t_0\). Consequently, $r_f(k,t_1,t_0)\geq t_1+t_0.$
\end{IEEEproof}

We next derive a simplified upper bound on the optimal redundancy
$r_f(k,t_1,t_0)$ by assigning a single parity vector to each distinct
function value, thereby reducing the number of parity vectors to be
designed to $E=|\operatorname{Im}(f)|$. To formalize this approach,
we introduce the following definitions.

\begin{defn}
	For distinct $f_i,f_j\in\operatorname{Im}(f)$, the directed
	function distances are defined as
	\begin{align*}
		d_{10}^f(f_i,f_j)
		&\triangleq
		\min_{\substack{\mathbf u,\mathbf v\in\mathbb F_2^k\\
				f(\mathbf u)=f_i,\ f(\mathbf v)=f_j}}
		d_{10}(\mathbf u,\mathbf v),\\
		d_{01}^f(f_i,f_j)
		&\triangleq
		\min_{\substack{\mathbf u,\mathbf v\in\mathbb F_2^k\\
				f(\mathbf u)=f_i,\ f(\mathbf v)=f_j}}
		d_{01}(\mathbf u,\mathbf v).
	\end{align*}
\end{defn}

\begin{defn}
	The asymmetric function distance requirement matrix of a function
	$f$ is denoted by the $E\times E$ matrix
	$\mathbf{D}_f(t_1,t_0,f_1,\ldots,f_E)$, where
	$E=|\operatorname{Im}(f)|$, and whose entries are given by
	\[
	[\mathbf{D}_f(t_1,t_0,f_1,\ldots,f_E)]_{ij}
	=
	\begin{cases}
		\big(
		[T-d_{10}^f(f_i,f_j)]^+,\,
		[T-d_{01}^f(f_i,f_j)]^+
		\big), & i\ne j,\\[2pt]
		(0,0), & i=j.
	\end{cases}
	\]
\end{defn}
For convenience, we denote the first and second components of the ordered-pair $[\mathbf{D}_f(t_1,t_0,f_1,\ldots,f_E)]_{ij}$ by \([\mathbf D_f]_{ij}^{(1)}\) and \([\mathbf D_f]_{ij}^{(2)}\), respectively. Thus,
\[
[\mathbf D_f]_{ij}^{(1)}=
\begin{cases}
	[T-d_{10}^f(f_i,f_j)]^+,
	&\text{if }  i\ne j,\\
	0,&\text{otherwise},
\end{cases}
\]
\[
[\mathbf D_f]_{ij}^{(2)}=
\begin{cases}
	[T-d_{01}^f(f_i,f_j)]^+,
	&\text{if } i\ne j,\\
	0,&\text{otherwise}.
\end{cases}
\]

The following remark highlights the asymmetric nature of the function distance matrix and the relationship between its entries corresponding to reversed index pairs.
\begin{rem}
	The asymmetric function distance requirement matrix is generally
	nonsymmetric. In particular, since
	$d_{10}(\mathbf u,\mathbf v)=d_{01}(\mathbf v,\mathbf u)$,
	the directed function distances satisfy $d_{10}^f(f_i,f_j)=d_{01}^f(f_j,f_i)$
	and 
	$d_{01}^f(f_i,f_j)=d_{10}^f(f_j,f_i).$
	Consequently, the entries corresponding to reversed index pairs
	are related as $[\mathbf D_f]_{ji}
	=
	\big([\mathbf D_f]_{ij}^{(2)},
	[\mathbf D_f]_{ij}^{(1)}\big).$
\end{rem} 

A convenient approach to constructing an AFCC is to assign the same
redundancy vector to all information vectors $\mathbf u$ that evaluate
to the same function value. Although this restriction is not necessary for general AFCC
constructions, it leads to the following existence theorem.
\begin{thm}\label{thm2}
	For any function $f:\mathbb F_2^k\to\operatorname{Im}(f)$,
	the optimal redundancy of an AFCC satisfies
	\[
	r_f(k,t_1,t_0)
	\leq
	N\big(\mathbf D_f(t_1,t_0,f_1,\ldots,f_E)\big),
	\]
	where $E=|\operatorname{Im}(f)|$.
\end{thm}
\begin{IEEEproof}
	We describe a construction of an AFCC in which the parity
	vector depends only on the function value of the information
	vector. Let $\mathcal P=\{\mathbf p_1,\ldots,\mathbf p_E\}
	\subseteq\mathbb F_2^r$
	be a $\mathbf D_f(t_1,t_0,f_1,\ldots,f_E)$-code of length $r=N\big(\mathbf D_f(t_1,t_0,f_1,\ldots,f_E)\big).$
	Without loss of generality, let $f_1,\ldots,f_E$ denote
	the distinct values in $\operatorname{Im}(f)$. We assign
	the parity vector $\mathbf p_i$ to every information vector
	$\mathbf u$ satisfying $f(\mathbf u)=f_i$. Accordingly, the
	encoding map is given by $\operatorname{Enc}(\mathbf u)
	=(\mathbf u,\mathbf p_{f(\mathbf u)}),$
	where $\mathbf p_{f(\mathbf u)}=\mathbf p_i$ whenever
	$f(\mathbf u)=f_i$.
	
	Consider any two information vectors $\mathbf u,\mathbf v$
	such that $f(\mathbf u)=f_i$, $f(\mathbf v)=f_j$, and
	$f_i\neq f_j$. By the definition of the directed function
	distances, we have $d_{10}(\mathbf u,\mathbf v)
	\geq d_{10}^f(f_i,f_j)
	\quad\text{and}\quad
	d_{01}(\mathbf u,\mathbf v)
	\geq d_{01}^f(f_i,f_j).$
	Since $\mathcal P$ is a
	$\mathbf D_f(t_1,t_0,f_1,\ldots,f_E)$-code, its parity
	vectors satisfy
	\[
		d_{10}(\mathbf p_i,\mathbf p_j)
		\geq [T-d_{10}^f(f_i,f_j)]^+\,
		\lor\,
		d_{01}(\mathbf p_i,\mathbf p_j)
		\geq [T-d_{01}^f(f_i,f_j)]^+.
	\]
	Consequently, at least one of the following inequalities
	holds
	\[
		d_{10}(\mathbf p_i,\mathbf p_j)
		\geq [T-d_{10}(\mathbf u, \mathbf v)]^+ \,
		\lor \,
		d_{01}(\mathbf p_i,\mathbf p_j)
		\geq [T-d_{01}(\mathbf u, \mathbf v)]^+.
	\]
	By Lemma~\ref{lem:OR}, the resulting encoding satisfies
	the AFCC condition for every pair of information vectors
	with distinct function values. Hence, the construction
	yields an AFCC with redundancy $r$, establishing the
	claimed upper bound.
\end{IEEEproof} 

The following corollary identifies a sufficient condition under
which the simplified upper bound on the optimal redundancy is
tight, which is a consequence of Corollary~\ref{cor1} and Theorem~\ref{thm2}.
\begin{cor} \label{CorFDM}
	If there exists a set of representative information vectors
	$\mathbf u_1,\ldots,\mathbf u_E$ such that
	$\{f(\mathbf u_1),\ldots, \allowbreak f(\mathbf u_E)\}=\operatorname{Im}(f)$
	and $\mathbf D_f(t_1,t_0,\mathbf u_1,\ldots,\mathbf u_E)
	=
	\mathbf D_f(t_1,t_0,f_1,\ldots,f_E),$
	then
	\[
	r_f(k,t_1,t_0)
	=
	N\big(\mathbf D_f(t_1,t_0,f_1,\ldots,f_E)\big).
	\]
\end{cor}

\begin{IEEEproof}
	By Corollary~\ref{cor1}, we have
	\[
	\begin{aligned}
		r_f(k,t_1,t_0)
		&\geq
		N\big(\mathbf D_f(t_1,t_0,\mathbf u_1,\ldots,\mathbf u_E)\big)\\
		&=
		N\big(\mathbf D_f(t_1,t_0,f_1,\ldots,f_E)\big),
	\end{aligned}
	\]
	where the equality follows from the assumed condition. On the
	other hand, Theorem~\ref{thm2} gives
	\[
	r_f(k,t_1,t_0)
	\leq
	N\big(\mathbf D_f(t_1,t_0,f_1,\ldots,f_E)\big).
	\]
	Combining these inequalities establishes the desired equality.
\end{IEEEproof}
Although the upper bound in Theorem~\ref{thm2} is not
necessarily tight, in many cases it is considerably easier to
determine the asymmetric function distance matrix
$\mathbf D_f(t_1,t_0,f_1,\ldots,f_E)$ than the asymmetric distance
requirement matrix
$\mathbf D_f(t_1,t_0,\mathbf u_1,\ldots,\mathbf u_{2^k})$
and the corresponding value
$N\big(\mathbf D_f(t_1,t_0,f_1,\ldots,f_E)\big)$,
particularly when $E$ is small.
\subsection{Bounds on the Minimum Length of Irregular-Asymmetric Distance Codes}
Determining the minimum length $N(\mathbf{D})$ of an
irregular-asymmetric distance code is generally difficult. We
therefore derive lower bounds on $N(\mathbf{D})$ of Plotkin type,
including a refined bound that exploits the coupling of $d_{10}$ and
$d_{01}$ through the Hamming weights of the parity vectors, and an
upper bound of Gilbert--Varshamov type. We also establish an
additional general upper bound on $N(\mathbf{D})$ through explicit
constructions.

The following theorem establishes a Plotkin-type lower bound on the minimum length of irregular-asymmetric distance codes.
\begin{thm} \label{lempb}
	Let \(\mathbf{D}_f(t_1,t_0,\mathbf{u}_1,\ldots,\mathbf{u}_M)\) denote the DRM associated with a function \(f\), where \(\mathbf{u}_1,\ldots,\mathbf{u}_M\in\mathbb F_2^k\). Let \([\mathbf D]_{ij}^{(1)}\) and \([\mathbf D]_{ij}^{(2)}\) denote the first and second components of its \((i,j)\)-th entry, respectively. Then 
	\begin{equation*}
		N(\mathbf D) \geq \begin{cases}
			\left\lceil \dfrac{4}{M^{2}} \displaystyle \sum_{i,j:i<j} \min \big([\mathbf D]_{ij}^{(1)},[\mathbf D]_{ij}^{(2)}\big)\right\rceil,  \text{ if } M \text{ is even}, \\[5mm] \left\lceil \dfrac{4}{M^{2}-1} \displaystyle \sum_{i,j:i<j}\min \big([\mathbf D]_{ij}^{(1)},[\mathbf D]_{ij}^{(2)}\big)\right\rceil,  \text{ if } M \text{ is odd.}
		\end{cases} 
	\end{equation*}
\end{thm} 	

\begin{IEEEproof}
	Let $\mathbf P \in \mathbb F_2^{M \times r}$ be a matrix whose rows are $M$ parity vectors $\{\mathbf p_1, \mathbf p_2, \dots, \mathbf p_M\} \in \mathbb F_2^r$. For each column \(\kappa\in\{1,\ldots,r\}\), let \(n_\kappa\) denote the number of ones in that column. The number of ordered pairs \((i,j)\) for which the \(\kappa\)-th component of \(\mathbf p_i\) is one and that of \(\mathbf p_j\) is zero is \(n_\kappa(M-n_\kappa)\). Similarly, the number of ordered pairs for which the corresponding components are zero and one, respectively, is also \(n_\kappa(M-n_\kappa)\). Hence,
	\[\displaystyle \sum_{i=1}^{M} \displaystyle \sum_{j=1}^{M} d_{10}(\mathbf p_i, \mathbf p_j)=\displaystyle \sum_{i=1}^{M} \displaystyle \sum_{j=1}^{M} d_{01}(\mathbf p_i, \mathbf p_j)=\displaystyle \sum_{\kappa=1}^{r}n_\kappa (M-n_\kappa). 
	\] 
	
	Since $n_\kappa (M-n_\kappa) \le \left \lfloor \frac{M^2}{4} \right \rfloor$ for any integer $n_\kappa$, we obtain the column-wise upper bound
	\begin{equation} \label{d10ub}
		\sum_{i \ne j} d_{10}(\mathbf p_i, \mathbf p_j) \le r \left \lfloor \frac{M^2}{4} \right \rfloor
	\end{equation}
	 and
	\begin{equation*}
		\sum_{i \ne j} d_{01}(\mathbf p_i, \mathbf p_j) \le r \left \lfloor \frac{M^2}{4} \right \rfloor.
	\end{equation*}
	By the definition of the directed asymmetric distances, $$d_{10}(\mathbf p_i, \mathbf p_j)=d_{01}(\mathbf p_j, \mathbf p_i).$$ Consequently, \begin{equation*}
		\sum_{i \ne j} d_{10}(\mathbf p_i, \mathbf p_j) = \sum_{i < j} \big(d_{10}(\mathbf p_i, \mathbf p_j)+d_{01}(\mathbf p_i, \mathbf p_j)\big).\end{equation*} Combining this identity with (\ref{d10ub}), we obtain 
	\begin{equation}\label{sumd10d01ub} \sum_{i < j} \big(d_{10}(\mathbf p_i, \mathbf p_j)+d_{01}(\mathbf p_i, \mathbf p_j)\big) \le r \left \lfloor \frac{M^2}{4} \right \rfloor.\end{equation}
	
	By Definition~\ref{def:irregular_asymmetric_code}, for every pair \(i<j\), we have $d_{10}(\mathbf p_i, \mathbf p_j) \ge [\mathbf D]_{ij}^{(1)}$ $ \lor $ $d_{01}(\mathbf p_i, \mathbf p_j) \ge [\mathbf D]_{ij}^{(2)}.$ Therefore, \begin{equation*} d_{10}(\mathbf p_i, \mathbf p_j)+d_{01}(\mathbf p_i, \mathbf p_j) \ge \min \big([\mathbf D]_{ij}^{(1)}, [\mathbf D]_{ij}^{(2)}\big).\end{equation*} Summing over all unordered pairs $(i,j)$ with $i<j$,
	we obtain \begin{equation} \label{sumd10d01lb}
		\displaystyle \sum_{i < j}d_{10}(\mathbf p_i, \mathbf p_j)+d_{01}(\mathbf p_i, \mathbf p_j) \ge  \sum_{i < j} \min \big([\mathbf D]_{ij}^{(1)}, [\mathbf D]_{ij}^{(2)}\big)
	\end{equation} 
	
	Combining (\ref{sumd10d01ub}) and (\ref{sumd10d01lb}), we obtain
	\begin{equation*}
		r \ge \dfrac {\displaystyle \sum_{i < j} \min \big([\mathbf D]_{ij}^{(1)}, [\mathbf D]_{ij}^{(2)}\big)} {\left \lfloor \frac{M^2}{4} \right \rfloor}.
	\end{equation*} Specifically, \begin{equation*}
		N(\mathbf D) \geq \begin{cases}
			\left\lceil \dfrac{4}{M^{2}} \displaystyle \sum_{i,j:i<j} \min \big([\mathbf D]_{ij}^{(1)},[\mathbf D]_{ij}^{(2)}\big)\right\rceil,  \text{ if } M \text{ is even}, \\[5mm] \left\lceil \dfrac{4}{M^{2}-1} \displaystyle \sum_{i,j:i<j}\min \big([\mathbf D]_{ij}^{(1)},[\mathbf D]_{ij}^{(2)}\big)\right\rceil,  \text{ if } M \text{ is odd.}
		\end{cases} 
	\end{equation*}
\end{IEEEproof} The Plotkin-type lower bound in Theorem~\ref{lempb} can also be
expressed in terms of the asymmetric distances between the
information vectors for $f(\mathbf u_i)\neq f(\mathbf u_j)$. In particular, since
\[
\begin{aligned}
\min\big\{[\mathbf D]_{ij}^{(1)},[\mathbf D]_{ij}^{(2)}\big\}
&=\min\big\{
[T-d_{10}(\mathbf u_i,\mathbf u_j)]^+,
[T-d_{01}(\mathbf u_i,\mathbf u_j)]^+
\big\}\\
&=[T-\max\{d_{10}(\mathbf u_i,\mathbf u_j),
d_{01}(\mathbf u_i,\mathbf u_j)\}]^+\\
&=[T-d_A(\mathbf u_i,\mathbf u_j)]^+,
\end{aligned}
\]
we obtain the following equivalent
expression for the bound.

\begin{cor}\label{cor:plotkin-asymmetric}
	Let \(\mathbf D=\mathbf D_f(t_1,t_0,\mathbf u_1,\ldots,\mathbf u_M)\).
	Then
	\begin{equation*}
		N(\mathbf D)\geq
		\begin{cases}
			\displaystyle
			\left\lceil \frac{4}{M^2}
			\sum_{\substack{i<j\\f(\mathbf u_i)\neq f(\mathbf u_j)}}
			[T-d_A(\mathbf u_i,\mathbf u_j)]^+
			\right\rceil, & M\text{ is even},\\[1cm]
			\displaystyle
			\left\lceil \frac{4}{M^2-1}
			\sum_{\substack{i<j\\f(\mathbf u_i)\neq f(\mathbf u_j)}}
			[T-d_A(\mathbf u_i,\mathbf u_j)]^+
			\right\rceil, & M\text{ is odd},
		\end{cases}
	\end{equation*}
	where \(T=t_1+t_0+1\).
\end{cor}

The Plotkin-type bound in Theorem~\ref{lempb} relies only on the inequality
$d_H(\mathbf p_i,\mathbf p_j)\ge\min\{[\mathbf D]_{ij}^{(1)},[\mathbf D]_{ij}^{(2)}\}$, and
therefore does not account for the fact that $d_{10}$ and $d_{01}$ are coupled through the Hamming
weights of the parity vectors. Exploiting this coupling, we next derive a refined Plotkin-type
lower bound on $N(\mathbf D)$.

Let $\mathcal{P}=\{\mathbf p_1, \mathbf p_2,\ldots, \mathbf p_M\}$ be a D-code of length $r$, where $\mathbf p_i\in\mathbb{F}_2^r$. Denote the Hamming weight of $\mathbf p_i$ by $\operatorname{w}_i=\operatorname{w}_H(\mathbf p_i),\, i=1,2,\ldots,M.$
For any pair of parity vectors $\mathbf p_i$ and $\mathbf p_j$, we have
\begin{equation*}
	d_{10}(\mathbf p_i, \mathbf p_j)-d_{01}(\mathbf p_i, \mathbf p_j)
	=\operatorname{w}_i-\operatorname{w}_j \triangleq \delta_{ij}.
\end{equation*}
Consequently, the Hamming distance between $\mathbf p_i$ and $\mathbf p_j$ can be expressed as
\begin{align}
	d_H(\mathbf p_i, \mathbf p_j)
	&=2 d_{10}(\mathbf p_i, \mathbf p_j)-\delta_{ij}, \label{eq:ham_1}\\
	&=2 d_{01}(\mathbf p_i, \mathbf p_j)+\delta_{ij}. \label{eq:ham_2}
\end{align}

Now, let the $(i,j)$-th entry of the DRM be $[\mathbf D]_{ij}=([\mathbf D]_{ij}^{(1)},[\mathbf D]_{ij}^{(2)}).$
Since $\mathcal{P}$ is a $\mathbf D$-code, for every pair $i<j$, at least one of the following inequalities holds:
\[
d_{10}(\mathbf p_i, \mathbf p_j)\ge [\mathbf D]_{ij}^{(1)}
\quad\lor\quad
d_{01}(\mathbf p_i, \mathbf p_j)\ge [\mathbf D]_{ij}^{(2)}.
\]
Using \eqref{eq:ham_1} and \eqref{eq:ham_2}, we obtain
\begin{equation} \label{minb}
	d_H(\mathbf p_i, \mathbf p_j)\ge
	\min\left\{
	2[\mathbf D]_{ij}^{(1)}-\delta_{ij},
	2[\mathbf D]_{ij}^{(2)}+\delta_{ij}
	\right\}.
\end{equation}
Furthermore, since \(d_H=d_{10}+d_{01}\geq |d_{10}-d_{01}|\), it follows that
\begin{equation}
	d_H(\mathbf p_i,\mathbf p_j)\geq |\delta_{ij}|.
	\label{deltab}
\end{equation}

Combining this observation with the asymmetric distance requirements imposed by the DRM, we establish the following lower bound on the pairwise Hamming distance.

\begin{lem}
	\label{lem:pairwise}
	For an integer $\delta$, define $c_{ij}(\delta)=
	\max\left\{
	|\delta|,
	\min\left\{
	2[\mathbf D]_{ij}^{(1)}-\delta,
	2[\mathbf D]_{ij}^{(2)}+\delta
	\right\}
	\right\}.$
	Then for any $\mathbf D$-code $\mathcal{P}$ and every pair $i<j$,
	\begin{equation}
		d_H(\mathbf p_i,\mathbf p_j)\geq c_{ij}(\delta_{ij}),
		\label{eq:refined_pairwise_bound}
	\end{equation}
	where $\delta_{ij}=\operatorname{w}_H(\mathbf p_i)-\operatorname{w}_H(\mathbf p_j)$.
\end{lem}

\begin{IEEEproof}
	The result follows directly from (\ref{minb}) and (\ref{deltab}).
\end{IEEEproof}

We next employ the above lemma to derive a lower bound on the optimal redundancy. Summing \eqref{eq:refined_pairwise_bound} over all unordered pairs gives
\begin{equation}
	\sum_{i<j}c_{ij}(\delta_{ij})
	\le
	\sum_{i<j}d_H(\mathbf p_i, \mathbf p_j).
	\label{eq:sum_pairwise_refined}
\end{equation}
To upper-bound the right-hand side, consider the $\kappa $-th coordinate of the $M$ parity vectors, and let $n_\kappa $ denote the number of parity vectors having a $1$ in that coordinate. The number of unordered pairs differing in this coordinate is $n_\kappa (M-n_\kappa )$. Therefore,
\begin{align}
	\sum_{i<j}d_H(\mathbf p_i, \mathbf p_j)
	&=\sum_{\kappa =1}^{r}n_\kappa (M-n_\kappa )\notag \\ 
	&\le r\left\lfloor\frac{M^2}{4}\right\rfloor. 
	\label{eq:plotkin_column_bound}
\end{align}
Combining \eqref{eq:sum_pairwise_refined} and \eqref{eq:plotkin_column_bound}, we obtain
\begin{equation}
	\sum_{i<j}c_{ij}(\delta_{ij})
	\le r\left\lfloor\frac{M^2}{4}\right\rfloor.
	\label{eq:weight_dependent_plotkin}
\end{equation}

Since the Hamming weights of the parity vectors are not known a priori, we minimize the left-hand side over all possible integer weight assignments. Accordingly, we define
\begin{equation} \label{eq:S_star}
	S=\min_{\mathbf w\in\mathbb{Z}^{M}}\ \sum_{i<j}c_{ij}(\operatorname{w}_i-\operatorname{w}_j).
\end{equation}

We are now ready to establish the refined Plotkin-type lower bound in the following theorem.

\begin{thm}
	\label{thm:refined_plotkin}
	Let $\mathbf D$ be an $M\times M$ DRM. Then
	\begin{equation*}
		N(\mathbf D)\ge
		\begin{cases}
			\displaystyle
			\left\lceil\frac{4S}{M^2}\right\rceil,
			& M\text{ even},\\[3mm]
			\displaystyle
			\left\lceil\frac{4S}{M^2-1}\right\rceil,
			& M\text{ odd},
		\end{cases}
		\label{eq:refined_plotkin_theorem}
	\end{equation*} where $S=\min_{\mathbf w\in\mathbb{Z}^{M}}\ \sum_{i<j}c_{ij}(\operatorname{w}_i-\operatorname{w}_j).$ 
\end{thm}

\begin{IEEEproof}
	Let $\mathcal{P}=\{\mathbf p_1,\ldots,\mathbf p_M\}$ be a $\mathbf D$-code of length $r$, and let $\operatorname{w}_i=\operatorname{w}_H(\mathbf p_i)$ denote the Hamming weight of its $i$-th parity vector for $i\in [M]$. By definition, $S\le
	\sum_{i<j}c_{ij}(\delta_{ij}).$
	Furthermore, from \eqref{eq:weight_dependent_plotkin}, we have $\sum_{i<j}c_{ij}(\delta_{ij})
	\le r\left\lfloor\frac{M^2}{4}\right\rfloor.$
	Consequently, $S\le r\left\lfloor\frac{M^2}{4}\right\rfloor.$
	Since the above inequality holds for every $\mathbf D$-code of length $r$, it also holds for the minimum possible redundancy $N(\mathbf D)$. Rearranging and using the fact that $N(\mathbf D)$ is an integer establishes the result.
\end{IEEEproof}
We now compare Theorem~\ref{thm:refined_plotkin} with the Plotkin-type bound of Theorem~\ref{lempb}.
\begin{rem}\label{rem:comparison}
	Since $c_{ij}(\delta)\ge\min\{[\mathbf D]_{ij}^{(1)},[\mathbf D]_{ij}^{(2)}\}$ for every $\delta$, and
	$c_{ij}(0)=2\min\{[\mathbf D]_{ij}^{(1)},[\mathbf D]_{ij}^{(2)}\}$, we have
	$\Sigma_{\min}\le S\le 2\Sigma_{\min}$, where
	$\Sigma_{\min}=\sum_{i<j}\min\{[\mathbf D]_{ij}^{(1)},[\mathbf D]_{ij}^{(2)}\}$ is the numerator in
	Theorem~\ref{lempb}. Hence Theorem~\ref{thm:refined_plotkin} is never weaker than Theorem~\ref{lempb} and
	improves it by at most a factor of $2$. Although $S$ has no closed form in general, it can be computed by finite search for small $M$.
\end{rem} The following example shows that Theorem~\ref{thm:refined_plotkin} can be strictly stronger than Theorem~\ref{lempb}.
\begin{example}\label{ex:refPB2}
	Let $M=3$ and $[\mathbf D]_{ij}=(2,2)$ for all $i<j$, i.e., every pair must satisfy
	$d_{10}\ge2$ or $d_{01}\ge2$. Here $\Sigma_{\min}=3\cdot2=6$, so Theorem~\ref{lempb} gives only
	$N(\mathbf D)\ge\lceil\tfrac48\cdot6\rceil=3$.
	For the refined bound, every pair has
	\[
	c_{ij}(\delta)=\max\{|\delta|,\min\{4-\delta,\,4+\delta\}\}=\max\{|\delta|,\,4-|\delta|\},
	\]
	which equals $2$ only at $|\delta|=2$, equals $3$ at $|\delta|\in\{1,3\}$, and is at least $4$ otherwise.
	Since $\delta_{13}=\delta_{12}+\delta_{23}$, two of the three differences cannot both equal $\pm2$ without the
	third lying in $\{0,\pm4\}$, where $c_{ij}\ge4$. Hence the sum $\sum_{i<j}c_{ij}$ is at least $2+2+4=8$ if two
	terms equal $2$, and at least $2+3+3=8$ otherwise. This value is attained at $\mathbf w=(0,1,2)$, so $S=8$ and
	Theorem~\ref{thm:refined_plotkin} gives
	$N(\mathbf D)\ge\lceil\tfrac48\cdot8\rceil=4$.
	The parity vectors $0000,\,1100,\,1111$ form a $\mathbf D$-code of length $4$: the pairs have
	$d_{01}=2,\,4,\,2$ respectively. Hence $N(\mathbf D)=4$, whereas Theorem~\ref{lempb} only yields $3$.
\end{example}
Next, we establish a GV-type achievability bound on the optimal redundancy of AFCCs using a greedy construction of parity vectors that satisfy the prescribed asymmetric distance requirements. To this end, we first define the volume of an asymmetric sphere, which is used to estimate the number of parity vectors that violate a given asymmetric distance requirement.
\begin{defn}
	For a binary vector $\mathbf p\in\mathbb F_2^r$ of Hamming
	weight $w$, and integers $\rho_1,\rho_0\in\mathbb Z$, define the
	asymmetric sphere volume as
	\begin{equation*}
		V_a(r,w,\rho_1,\rho_0)
		=
		\sum_{i=0}^{\rho_1}
		\sum_{j=0}^{\rho_0}
		\binom{w}{i}\binom{r-w}{j},
	\end{equation*}
	with the convention $V_a(r,w,\rho_1,\rho_0)=0$ if $\rho_1<0$ or $\rho_0<0$.
	Thus $V_a(r,w,\rho_1,\rho_0)$ is the number of vectors $\mathbf q\in\mathbb F_2^r$
	with $d_{10}(\mathbf p,\mathbf q)\le \rho_1$ and $d_{01}(\mathbf p,\mathbf q)\le \rho_0$.
	Further, define the weight-independent asymmetric
	sphere volume as
	\begin{equation*}
		\overline V_a(r,\rho_1,\rho_0)
		=
		\max_{0\leq w\leq r}
		V_a(r,w,\rho_1,\rho_0).
	\end{equation*}
\end{defn}Using the asymmetric sphere volume defined above, we now derive a GV-type achievability bound on the optimal redundancy of AFCCs.

\begin{lem}\label{lemma:GV}
	Let $\mathbf D\in(\mathbb N_0\times\mathbb N_0)^{M\times M}$
	be an asymmetric DRM. For any
	permutation $\pi: [M] \to [M]$ specifying an ordering of the \(M\) codewords, the minimum parity length required satisfies
	\begin{equation*}
		N(\mathbf D) \le \min\biggl\{ r \in \mathbb N_{0}: 2^r >
		\max_{j\in[M]}
		\sum_{i=1}^{j-1}
		\overline V_a\left(
		r,
		[\mathbf D]_{\pi(i)\pi(j)}^{(1)}-1,
		[\mathbf D]_{\pi(i)\pi(j)}^{(2)}-1
		\right)\biggr\}.
	\end{equation*}
	
\end{lem}

\begin{IEEEproof}
	We establish the existence of a $\mathbf D$-code of
	length $r$ using a greedy construction. For simplicity,
	we first consider the natural ordering $\pi(i)=i$.
	The general case follows by relabeling the indices
	according to the permutation $\pi$.
	First, choose $\mathbf p_1\in\mathbb F_2^r$
	arbitrarily. Suppose that $j-1$ parity vectors
	$\mathbf p_1,\ldots,\mathbf p_{j-1}$ have already
	been selected. We now select
	$\mathbf p_j\in\mathbb F_2^r$ such that, for every
	$i\in\{1,\ldots,j-1\}$,
	\begin{equation*}
		d_{10}(\mathbf p_i,\mathbf p_j)\geq [\mathbf D]_{ij}^{(1)}
		\quad\lor\quad
		d_{01}(\mathbf p_i,\mathbf p_j)\geq [\mathbf D]_{ij}^{(2)}.
	\end{equation*}
	
	For a previously selected vector $\mathbf p_i$,
	define its conflict region with respect to the selection
	of $\mathbf p_j$ as the set of all vectors
	$\mathbf p\in\mathbb F_2^r$ satisfying
	\begin{equation*}
			d_{10}(\mathbf p_i,\mathbf p)
			\leq [\mathbf D]_{ij}^{(1)}-1 
			\quad\land\quad
			d_{01}(\mathbf p_i,\mathbf p)
			\leq [\mathbf D]_{ij}^{(2)}-1.
	\end{equation*}
	Let $\operatorname{w}_i=\operatorname{w}_H(\mathbf p_i)$.
	By the definition of the asymmetric sphere volume,
	the cardinality of this conflict region is
	\begin{equation*}
		V_a\left(
		r,\operatorname{w}_i,
		[\mathbf D]_{ij}^{(1)}-1,
		[\mathbf D]_{ij}^{(2)}-1
		\right).
	\end{equation*}
	
	By the union bound, the cardinality of the union of
	the conflict regions generated by the $j-1$ previously
	selected vectors is at most
	\begin{equation*}
			\sum_{i=1}^{j-1}
			V_a\left(
			r,\operatorname{w}_i,
			[\mathbf D]_{ij}^{(1)}-1,
			[\mathbf D]_{ij}^{(2)}-1
			\right)
			\leq
			\sum_{i=1}^{j-1}
			\overline V_a\left(
			r,
			[\mathbf D]_{ij}^{(1)}-1,
			[\mathbf D]_{ij}^{(2)}-1
			\right).
	\end{equation*}
	Therefore, a valid choice of $\mathbf p_j$ is
	guaranteed to exist whenever the number of vectors
	in $\mathbb F_2^r$ strictly exceeds the above upper
	bound, i.e.,
	\begin{equation*}
		2^r>
		\sum_{i=1}^{j-1}
		\overline V_a\left(
		r,
		[\mathbf D]_{ij}^{(1)}-1,
		[\mathbf D]_{ij}^{(2)}-1
		\right)\, \forall j\in[M].
	\end{equation*}
	
    Hence, the greedy construction
	can be continued until all $M$ parity vectors have
	been selected. The resulting vectors satisfy all
	the required pairwise distance conditions in the
	natural ordering. Thus, they form a $\mathbf D$-code
	of length $r$, implying that $N(\mathbf D)\leq r$.
	Taking the minimum over all $r\in\mathbb N_0$
	satisfying the stated condition establishes the
	desired bound.
\end{IEEEproof} The following example illustrates the evaluation of the GV-type bound for the
Hamming weight function with $k=2$ and $(t_1,t_0)=(1,0)$.
\begin{example}\label{ex:GV}
	Consider $f(\mathbf u)=\operatorname{w}_H(\mathbf u)$ with $(t_1,t_0)=(1,0)$,
	so $T=2$, where $\mathbf u\in\mathbb F_2^2$. For the representative vectors
	$\mathbf u_1=00,\,\mathbf u_2=01,\,\mathbf u_3=11$ with function values
	$0,1,2$, the matrix $\mathbf D=\mathbf D_f(1,0,\mathbf u_1,\mathbf u_2,\mathbf u_3)$
	has entries $[\mathbf D]_{12}=(2,1),\,[\mathbf D]_{13}=(2,0),\,[\mathbf D]_{23}=(2,1)$
	for $i<j$, and $[\mathbf D]_{ji}$ is the swap of $[\mathbf D]_{ij}$.
	With the natural ordering, $\overline V_a(r,1,0)=\max_w(1+w)=r+1$, and
	$\overline V_a(r,1,-1)=0$ since $[\mathbf D]_{13}^{(2)}=0$. The GV sums are
	$0$, $r+1$ and $0+(r+1)$ for $j=1,2,3$. For $r=1$ the condition $2>2$ fails,
	while for $r=2$ we have $4>3$. Hence $N(\mathbf D)\le 2$. This bound is met by
	the construction of Example~\ref{ex:D-code}: restricted to
	$\mathbf u_1,\mathbf u_2,\mathbf u_3$, its parity vectors $00,\,01,\,11$ form a
	$\mathbf D$-code of length $2$.
\end{example}

We next derive an additional general upper bound on \(N(\mathbf{D})\) by presenting an explicit construction of a \(\mathbf{D}\)-code.

Let $\mathbf{D}=\mathbf{D}_f(t_1,t_0,\mathbf{u}_1,\ldots,
\mathbf{u}_M)$ denote the DRM associated with a function
$f$, where $\mathbf{u}_1,\ldots,\mathbf{u}_M\in\mathbb{F}_2^k$.
Recall that a set of parity vectors
$\mathcal{P}=\{\mathbf{p}_1,\ldots,\mathbf{p}_M\}
\subseteq\mathbb{F}_2^r$ is a $\mathbf{D}$-code if, for
every $i,j\in[M]$,
\[
d_{10}(\mathbf{p}_i,\mathbf{p}_j)\geq
[\mathbf{D}]_{ij}^{(1)}
\quad\lor\quad
d_{01}(\mathbf{p}_i,\mathbf{p}_j)\geq
[\mathbf{D}]_{ij}^{(2)}.
\]
Let $N(\mathbf{D})$ denote the minimum length of a
$\mathbf{D}$-code. Further, let $E$ denote the number of
distinct function values among
$f(\mathbf{u}_1),\ldots,f(\mathbf{u}_M)$, and define
\[
d^*\triangleq
\max_{1\leq i<j\leq M}
\min\left\{
[\mathbf{D}]_{ij}^{(1)},
[\mathbf{D}]_{ij}^{(2)}
\right\}.
\] Since distinct messages satisfy $d_A(\mathbf u_i,\mathbf u_j)\ge1$, every entry with $f(\mathbf u_i)\ne f(\mathbf u_j)$ has
$\min\{[\mathbf D]_{ij}^{(1)},[\mathbf D]_{ij}^{(2)}\}=[T-d_A(\mathbf u_i,\mathbf u_j)]^+\le t$.
Hence $d^*\le t$, with equality whenever some pair of messages with different function values has $d_A=1$;
in particular, $d^*=t$ when $\{\mathbf u_1,\ldots,\mathbf u_M\}=\mathbb F_2^k$ and $f$ is non-constant.

Recall that, for any two binary vectors
$\mathbf{a},\mathbf{b}\in\mathbb{F}_2^r$ having the same
Hamming weight,
\begin{equation}\label{d10d01dH}
	d_{10}(\mathbf{a},\mathbf{b})
	=d_{01}(\mathbf{a},\mathbf{b})
	=\frac{1}{2}d_H(\mathbf{a},\mathbf{b}).
\end{equation}
Furthermore, by the definition of $d^*$, any pair of parity vectors satisfying
\[
d_{10}(\mathbf{p}_i,\mathbf{p}_j)
=d_{01}(\mathbf{p}_i,\mathbf{p}_j)\geq d^*
\]
also satisfies the corresponding $\mathbf{D}$-code
condition. We now establish the following general upper
bound on the minimum length of a $\mathbf{D}$-code.
\begin{thm} \label{genub}
	For any DRM $\mathbf D_f(t_1,t_0,\mathbf u_1,\ldots,\mathbf u_M)$, the minimum length of a
	$\mathbf{D}$-code satisfies
	\begin{equation*}
	N(\mathbf{D}) \;\leq\; n_{\mathrm{cw}}(E,2d^*) \;\leq\; Ed^*, 
	\end{equation*} where $n_{\mathrm{cw}}(E,2d^*)$ denotes the minimum length of a binary
	constant-weight code containing $E$ codewords with
	minimum Hamming distance at least $2d^*$.
\end{thm}

\begin{IEEEproof}
	We establish the result through two constructions of a \(\mathbf{D}\) code. Let \(\alpha_1,\alpha_2,\ldots,\alpha_E\) denote the distinct function values attained by \(f\) over the message set \(\{\mathbf u_1,\ldots, \mathbf u_M\}\). For each \(j\in[E]\), define the corresponding preimage set as $\mathcal{U}_{\alpha_j}
	=\{\mathbf u_i\in\{\mathbf u_1,\ldots, \mathbf u_M\}:f(\mathbf u_i)=\alpha_j\}.$
	In both constructions, we assign the same parity vector to all messages belonging to a given preimage set. Accordingly, we set $\mathbf p_i=q_j,\,
	\text{if }\mathbf u_i\in\mathcal{U}_{\alpha_j},$
	where \(\mathbf q_1, \mathbf q_2,\ldots,\mathbf q_E\) are binary vectors to be constructed.
	
	For messages belonging to the same preimage set, the corresponding
	DRM entry is $(0,0)$, and hence no distance requirement
	needs to be satisfied. For messages belonging to distinct
	preimage sets, it is sufficient to ensure that $d_{10}(\mathbf q_a, \mathbf q_b)=d_{01}(\mathbf q_a, \mathbf q_b)\geq d^*,
	\, a\neq b.$
	Indeed, by the definition of $d^*$, $d^*\geq
	\min\left\{
	[\mathbf {D}]_{ij}^{(1)},
	[\mathbf {D}]_{ij}^{(2)}
	\right\}, \, 1 \le i < j \le M.$
	Consequently, at least one of the two directional distance requirements specified by the corresponding DRM entry is satisfied, thereby ensuring the \(\mathbf D\)-code condition.
	We now give two constructions.
	
	\begin{cons}[Block construction] \label{cons1ub}
		Consider binary vectors of length $Ed^*$, with
		\[
		\mathbf q_c=(\underbrace{0,\ldots,0}_{(c-1)d^*},
		\underbrace{1,\ldots,1}_{d^*},
		\underbrace{0,\ldots,0}_{(E-c)d^*}),
		\]
		for $c=1,\ldots,E$.
	\end{cons}
	Since the supports of these vectors are pairwise disjoint,
	for every $a\neq b$, $d_{10}(\mathbf q_a, \mathbf q_b)=d_{01}(\mathbf q_a, \mathbf q_b)=d^*.$
	Therefore, the resulting parity vectors form a
	$\mathbf{D}$-code of length $Ed^*$, yielding $N(\mathbf{D})\leq Ed^*.$ Moreover, the vectors $\mathbf q_1,\ldots,\mathbf q_E$ above all have weight $d^*$
	and pairwise Hamming distance $2d^*$, so they form a binary constant-weight code
	with $E$ codewords and minimum distance $2d^*$. Hence
	$n_{\mathrm{cw}}(E,2d^*)\le Ed^*$.
	
	\begin{cons}[Constant-weight code construction] \label{cons2ub}
		Let $\{\mathbf x_1,\ldots, \mathbf x_{E}\}\subseteq\mathbb{F}_2^n$
		be a binary code in which all codewords have the same Hamming weight
		and any two distinct codewords have Hamming distance at least $2d^*$,
		where $n=n_{\mathrm{cw}}(E,2d^*)$. Set $\mathbf q_c=\mathbf x_c$
		for each $c\in[E]$.
	\end{cons}
	
	Since all $\mathbf q_c$ have the same Hamming weight, \eqref{d10d01dH} gives, for
	any distinct $a,b\in[E]$,
	\[
	d_{10}(\mathbf q_a, \mathbf q_b)=d_{01}(\mathbf q_a, \mathbf q_b)
	=\frac{1}{2}d_H(\mathbf q_a, \mathbf q_b)\geq d^*.
	\]
	Hence, this construction also yields a $\mathbf{D}$-code of length $n_{\mathrm{cw}}(E,2d^*)$, giving $N(\mathbf {D})\leq n_{\mathrm{cw}}(E,2d^*).$
	
	Combining the two constructions, we conclude that
	\[
	N(\mathbf{D}) \le n_{\mathrm{cw}}(E,2d^*) \le Ed^*.
	\]
\end{IEEEproof}
\begin{rem}
	Since the block code of Construction~\ref{cons1ub} is itself a constant-weight code with
	$E$ codewords and minimum distance $2d^*$, we have $n_{\mathrm{cw}}(E,2d^*)\le Ed^*$.
	Hence the constant-weight bound is never weaker than the block bound. The latter has the
	advantage of being explicit, whereas $n_{\mathrm{cw}}(E,2d^*)$ is in general not available in
	closed form. Any explicit constant-weight code with $E$ codewords and minimum distance
	$2d^*$ gives a computable upper bound on $n_{\mathrm{cw}}(E,2d^*)$, and hence on $N(\mathbf D)$,
	that can improve on $Ed^*$ when $E$ is large. The two bounds coincide for $E\in\{2,3\}$, where both equal $Ed^*$.
\end{rem}

The following example illustrates the computation of the upper bound in Theorem~\(\ref{genub}\).
\begin{example}
	Consider the function $f:\mathbb{F}_2^4\to\{0,1,2,3,4\}$ defined by
	$f(\mathbf{u})=\operatorname{w}_H(\mathbf{u})$, with $(t_1,t_0)=(1,0)$, so that $t=1$ and $T=2$.
	Taking all messages $\mathbf u\in\mathbb F_2^4$, the preimage sets are
	$\mathcal U_w=\{\mathbf u:\operatorname{w}_H(\mathbf u)=w\}$ for $w=0,1,\ldots,4$.
	Hence the function takes $E=5$ distinct values. Since $f$ is non-constant, $d^*=t=1$.
	
	We first consider the block construction, which assigns to the preimage sets
	$\mathcal U_0,\ldots,\mathcal U_4$ the parity vectors
	$\mathbf q_0=10000,\ \mathbf q_1=01000,\ \mathbf q_2=00100,\ \mathbf q_3=00010,\
	\mathbf q_4=00001.$
	Every message $\mathbf u$ receives $\mathbf p_{\mathbf u}=\mathbf q_{\operatorname{w}_H(\mathbf u)}$.
	This gives a $\mathbf D$-code of length $Ed^*=5$.
	
	Next, for the constant-weight code construction, we need $E=5$ vectors of equal Hamming weight
	and pairwise Hamming distance at least $2d^*=2$. The vectors
	$\mathbf q_0=1100,\ \mathbf q_1=1010,\ \mathbf q_2=1001,\ \mathbf q_3=0110,\ \mathbf q_4=0101$
	all have weight $2$ and any two of them are at distance $2$ or $4$, so
	$d_{10}(\mathbf q_a,\mathbf q_b)=d_{01}(\mathbf q_a,\mathbf q_b)=\tfrac12 d_H(\mathbf q_a,\mathbf q_b)\ge 1=d^*$.
	Length $3$ does not suffice, since there are only $\binom{3}{1}=\binom{3}{2}=3<5$ vectors of constant weight
	at that length. Hence $n_{\mathrm{cw}}(5,2)=4$. Assigning $\mathbf p_{\mathbf u}=\mathbf q_{\operatorname{w}_H(\mathbf u)}$ gives
	a $\mathbf D$-code of length $4$.
	
	Therefore, Theorem~\ref{genub} gives
	$N(\mathbf{D})\leq n_{\mathrm{cw}}(5,2)=4\leq Ed^*=5.$
\end{example} Since $d^*=t$ whenever the DRM is formed over all messages and $f$ is non-constant,
Theorem~\ref{genub} yields the following upper bound on the optimal redundancy of AFCCs
for an arbitrary function, which depends on $f$ only through its expressiveness $E$.
\begin{cor}\label{cor:genub-f}
Let $f:\mathbb F_2^k\to\operatorname{Im}(f)$ be any function with
$E=|\operatorname{Im}(f)|\ge 2$, and let $t=t_1+t_0$. Then
\[
r_f(k,t_1,t_0)\;\le\;n_{\mathrm{cw}}(E,2t)\;\le\;E\,t.
\]
\end{cor}
\begin{IEEEproof}
Take $\{\mathbf u_1,\dots,\mathbf u_{2^k}\}=\mathbb F_2^k$ and
$\mathbf D=\mathbf D_f(t_1,t_0,\mathbf u_1,\dots,\mathbf u_{2^k})$. This DRM
involves $E$ distinct function values and, since $f$ is non-constant,
$d^*=t$. By Theorem~\ref{thm:main}, $r_f(k,t_1,t_0)=N(\mathbf D)$. Substituting $d^*=t$ in
Theorem~\ref{genub} gives $N(\mathbf D)\le n_{\mathrm{cw}}(E,2t)\le Et$.
\end{IEEEproof}

We now compare the GV-type bound with the bound of Theorem~\ref{genub} for the
Hamming weight function. Let $\mathbf D_f=\mathbf D_f(t_1,t_0,f_1,\ldots,f_E)$ be
its asymmetric function DRM, with $E=k+1$ and entries $(T,[T-(j-i)]^+)$ for
$i<j$. Then $d^*=t=t_1+t_0$. Table~\ref{tab:gv_comparison} lists the GV-type bound
(natural ordering), the block bound $Ed^*$, the constant-weight bound
$n_{\mathrm{cw}}(E,2d^*)$, and the value $N(\mathbf D_f)$ obtained by computer search.
Since the vectors $\mathbf u_i=(1^{i-1}0^{k-i+1})$
realize $\mathbf D_f$, we have $N(\mathbf D_f)=r_{\operatorname{w}}(k,t_1,t_0)$ by Corollary~\ref{CorFDM}.

\begin{table}[h]
	\centering
	\caption{GV-type bound versus the bound of Theorem~\ref{genub} for the Hamming weight function.}
	\label{tab:gv_comparison}
	\renewcommand{\arraystretch}{1.2}
	\begin{tabular}{c|c|c|c|c|c}
		\hline
		$t$ & $k$ & GV & $Ed^*$ & $n_{\mathrm{cw}}(E,2d^*)$ & $N(\mathbf D_f)$\\
		\hline
		1 & 2 & 2 & 3 & 3 & 2\\
		1 & 4 & 2 & 5 & 4 & 2\\
		1 & 5 & 2 & 6 & 4 & 2\\
		\hline
		2 & 2 & 6 & 6 & 6 & 4\\
		2 & 4 & 6 & 10 & 7 & 4\\
		2 & 5 & 6 & 12 & 7 & 4\\
		\hline
		3 & 2 & 9 & 9 & 9 & 6\\
		3 & 4 & 10 & 15 & 10 & 6\\
		3 & 5 & 10 & 18 & 10 & 7\\
		\hline
	\end{tabular}
\end{table}

In all the listed cases, the GV-type bound is no larger than
$n_{\mathrm{cw}}(E,2d^*)$, and hence no larger than $Ed^*$. For $t\ge2$, neither
bound is tight in the listed cases.
\section{Construction of AFCCs for Hamming Weight, Hamming Weight Distribution, and Locally Bounded Functions} \label{Constructions}
In this section, we present explicit constructions of AFCCs for the Hamming
weight function, the Hamming weight distribution function, and the class of
locally bounded functions. For the Hamming weight function, we first give a
construction based on parity vectors indexed by the weight modulo $t_1+t_0+1$,
and then specialize the Plotkin-type bound of Theorem~\ref{lempb} to obtain
explicit lower bounds on the optimal redundancy. Next, for the Hamming weight
distribution function with interval length $\tau\ge t_1+t_0+1$, we give a
construction with redundancy $t_1+t_0$, which is optimal for $k\ge\tau$.
Finally, we develop a general construction and a function-decoding procedure for
locally $(t_1+t_0,\lambda)$-bounded functions, and use it to obtain upper bounds
on the optimal redundancy of both weight functions.
\subsection{Hamming Weight Function}
Let \(f(\mathbf{u})=\operatorname{w}_H(\mathbf{u})\), where \(\mathbf{u}\in\mathbb{F}_2^k\). Note that the expressiveness of the Hamming weight function is \(E=|\operatorname{Im}(\operatorname{w}_H)|=k+1\). For $i,j\in\{0,1,\ldots,T-1\}$ with $i\neq j$, define $\delta_{ij}=(j-i)\bmod T,$
where $\delta_{ij}\in\{1,2,\ldots,T-1\}$. We first present an explicit construction of AFCCs for the Hamming weight function. The construction assigns the same
parity vector to all information vectors having the same Hamming weight modulo $T$.
\begin{cons} \label{conshw}
	Let $\mathbf{p}_0,\mathbf{p}_1,\ldots,\mathbf{p}_{T-1}
	\in\mathbb{F}_2^r$ be parity vectors satisfying 
	\begin{equation} \label{eq:HW_base_condition}
		\max\left\{
		d_{10}(\mathbf{p}_i,\mathbf{p}_j),
		\delta_{ij}+d_{01}(\mathbf{p}_i,\mathbf{p}_j)
		\right\} \geq T,
	\end{equation} 
	for every ordered pair $(i,j)$, $i\ne j$. 
	We construct a systematic encoding $\operatorname{Enc}(\mathbf u)=\big(\mathbf u, \mathbf p(\mathbf u)\big)$ by assigning to each
	information vector $\mathbf{u}\in\mathbb{F}_2^k$ the parity
	vector $\mathbf{p}(\mathbf{u})
		=\mathbf{p}_{\operatorname{w}_H(\mathbf{u})\bmod T}.
		\label{eq:HW_parity_assignment}$
\end{cons}

The following lemma establishes that Construction~\ref{conshw} yields a valid \((t_1,t_0)\) AFCC for the Hamming weight function.
\begin{lem}
	The encoding specified in Construction~\ref{conshw} defines a
	$(t_1,t_0)$ AFCC for the Hamming weight function.
\end{lem}
\begin{IEEEproof}
	Consider any two information vectors
	$\mathbf u, \mathbf v\in\mathbb{F}_2^k$ such that
	$\operatorname{w}_H(\mathbf u)\neq \operatorname{w}_H(\mathbf v)$. Without loss of generality,
	let $\operatorname{w}_H(\mathbf u)=a<\operatorname{w}_H(\mathbf v)=b.$ By the definition of the directed asymmetric distances, $d_{01}(\mathbf u, \mathbf v)-d_{10}(\mathbf u, \mathbf v)=b-a.$ In particular, \begin{equation}
		d_{01}(\mathbf u, \mathbf v)=d_{10}(\mathbf u, \mathbf v)+(b-a).
		\label{eq:HW_directed_relation} 
	\end{equation}
	
	Let $i=a\bmod T$ and  $j=b\bmod T.$ Let $\mathbf{p}(\mathbf{u})
	=\mathbf{p}_{\operatorname{w}_H(\mathbf{u})\bmod T}=\mathbf{p}_i,$ and $\mathbf{p}(\mathbf{v})
	=\mathbf{p}_{\operatorname{w}_H(\mathbf{v})\bmod T}=\mathbf{p}_j.$
	We consider two cases.	
	
	\smallskip
	\noindent 
	\textit{Case 1}: $i\neq j$.
   Since $b-a>0$ and $b-a\equiv\delta_{ij}\pmod T$ with $1\le\delta_{ij}\le T-1$, it follows that $b-a\ge\delta_{ij}$.
	By \eqref{eq:HW_directed_relation} and $d_{10}(\mathbf u,\mathbf v)\ge 0$, we have $d_{01}(\mathbf u,\mathbf v)\ge b-a\ge\delta_{ij}$. Hence, by the additivity of the directed asymmetric
	distances, we obtain
	\begin{align}
		d_A(\operatorname{Enc}(\mathbf u),\operatorname{Enc}(\mathbf v))
		&=\max\left\{
		d_{10}(\mathbf u,\mathbf v)+d_{10}(\mathbf p_i,\mathbf p_j),
		d_{01}(\mathbf u,\mathbf v)+d_{01}(\mathbf p_i,\mathbf p_j)
		\right\}\nonumber\\
		&\geq \max\left\{
		d_{10}(\mathbf p_i,\mathbf p_j),
		\delta_{ij}+d_{01}(\mathbf p_i,\mathbf p_j)
		\right\}\nonumber\\
		&\geq T. \nonumber
		\label{eq:HW_case1}
	\end{align}
	
	\smallskip
	\noindent
	\textit{Case 2: $i=j$.}
	Here $b-a\equiv 0 \pmod T$ and $b-a>0$, so $b-a$ is a positive multiple of $T$. Consequently, $b-a\ge T$.
	By \eqref{eq:HW_directed_relation} and $d_{10}(\mathbf u,\mathbf v)\ge 0$, we get $d_{01}(\mathbf u,\mathbf v)\ge b-a\ge T.$
	Moreover, $\mathbf p(\mathbf u)=\mathbf p(\mathbf v)=\mathbf p_i$, so $d_{01}(\mathbf p(\mathbf u),\mathbf p(\mathbf v))=0$. By the additivity of the directed asymmetric distances,
	\[
	d_A\big(\operatorname{Enc}(\mathbf u),\operatorname{Enc}(\mathbf v)\big)
	\ge d_{01}\big(\operatorname{Enc}(\mathbf u),\operatorname{Enc}(\mathbf v)\big)
	= d_{01}(\mathbf u,\mathbf v)+d_{01}\big(\mathbf p(\mathbf u),\mathbf p(\mathbf v)\big)
	= d_{01}(\mathbf u,\mathbf v)\ge T.
	\]
	
	Combining the two cases, we conclude that $d_A(\operatorname{Enc}(\mathbf u),\operatorname{Enc}(\mathbf v))
	\geq t_1+t_0+1$
	for every pair $\mathbf u, \mathbf v\in\mathbb{F}_2^k$ satisfying
	$f(\mathbf u)\neq f(\mathbf v)$. Hence,
	the proposed encoding is a $(t_1,t_0)$ AFCC for the
	Hamming weight function. 
\end{IEEEproof}
The following example gives explicit parity vectors satisfying \eqref{eq:HW_base_condition} in Construction~\ref{conshw} for $t\le 5$.
\begin{example}\label{conshwex}
	Let $\Phi(i,j)\triangleq\max\{d_{10}(\mathbf p_i,\mathbf p_j),\ \delta_{ij}+d_{01}(\mathbf p_i,\mathbf p_j)\}$
	denote the left-hand side of \eqref{eq:HW_base_condition}. We give choices of
	$\mathbf p_0,\dots,\mathbf p_{T-1}$ with $\Phi(i,j)\ge T$ for all ordered pairs $(i,j)$,
	$i\ne j$, for $t=t_1+t_0\in\{1,2,3,4,5\}$. Each choice therefore yields a $(t_1,t_0)$ AFCC
	for the Hamming weight function, for every split $t_1+t_0=t$ and every $k$.
	
	\begin{itemize}
		\item $t=1$ $(T=2$, $r=2):$ $\mathbf p_0=00,\ \mathbf p_1=11$.
		
		\item $t=2$ $(T=3$, $r=5):$ $\mathbf p_0=00000,\ \mathbf p_1=11100,\ \mathbf p_2=10011$.
		
		\item $t=3$ $(T=4$, $r=7):$ $\mathbf p_0=0100111,\ \mathbf p_1=1011111,\
		\mathbf p_2=0010000,\ \mathbf p_3=1101000$.
		
		\item $t=4$ $(T=5$, $r=10):$ $\mathbf p_0=1100010000,\ \mathbf p_1=1111000011,\
		\mathbf p_2=1110111110,\ \mathbf p_3=0010100000,\ \mathbf p_4=0001001111$.
		
		\item $t=5$ $(T=6$, $r=12):$ $\mathbf p_0=111111011101,\ \mathbf p_1=100000000010,\
		\mathbf p_2=010100100111,\ \mathbf p_3=000011011000,\ \mathbf p_4=110111110010,\
		\mathbf p_5=001001101101$.
	\end{itemize}
	
	The entries for $t\le 3$ are listed in Table~\ref{tab:hw_example}, with pairs in lexicographic order.
	For $t=4,5$, the condition was verified by computing $\Phi(i,j)$ for all ordered pairs. In every case $\Phi(i,j)\ge T$, so \eqref{eq:HW_base_condition} holds.

\begin{table}[htbp]
	\centering
	\caption{Verification of \eqref{eq:HW_base_condition} for the parity vectors in Example~\ref{conshwex}.}
	\label{tab:hw_example}
	\renewcommand{\arraystretch}{1.3}
	\begin{tabular}{c|c|ccc|c}
		\hline
		$T$ & $(i,j)$ & $\delta_{ij}$ & $d_{10}(\mathbf p_i,\mathbf p_j)$ & $d_{01}(\mathbf p_i,\mathbf p_j)$ & $\Phi(i,j)$\\
		\hline
		\multirow{2}{*}{2}
		& (0,1) & 1 & 0 & 2 & 3\\
		& (1,0) & 1 & 2 & 0 & 2\\
		\hline
		\multirow{6}{*}{3}
		& (0,1) & 1 & 0 & 3 & 4\\
		& (0,2) & 2 & 0 & 3 & 5\\
		& (1,0) & 2 & 3 & 0 & 3\\
		& (1,2) & 1 & 2 & 2 & 3\\
		& (2,0) & 1 & 3 & 0 & 3\\
		& (2,1) & 2 & 2 & 2 & 4\\
		\hline
		\multirow{12}{*}{4}
		& (0,1) & 1 & 1 & 3 & 4\\
		& (0,2) & 2 & 4 & 1 & 4\\
		& (0,3) & 3 & 3 & 2 & 5\\
		& (1,0) & 3 & 3 & 1 & 4\\
		& (1,2) & 1 & 5 & 0 & 5\\
		& (1,3) & 2 & 4 & 1 & 4\\
		& (2,0) & 2 & 1 & 4 & 6\\
		& (2,1) & 3 & 0 & 5 & 8\\
		& (2,3) & 1 & 1 & 3 & 4\\
		& (3,0) & 1 & 2 & 3 & 4\\
		& (3,1) & 2 & 1 & 4 & 6\\
		& (3,2) & 3 & 3 & 1 & 4\\
		\hline
	\end{tabular}
\end{table}
\end{example}
The following corollary specializes the Plotkin-type bound of Theorem~\ref{lempb} to the Hamming weight function.

\begin{cor}\label{cor:simplotkin}
	Let $f(\mathbf u)=\operatorname{w}_H(\mathbf u)$ and let $2\le M\le k+1$. Choose
	$\mathbf u_i=(1^{\,i-1}0^{\,k-i+1})$ for $i\in[M]$, so that $\operatorname{w}_H(\mathbf u_i)=i-1$.
	Let $\mathbf D=\mathbf D_f(t_1,t_0,\mathbf u_1,\dots,\mathbf u_M)$ and
	\begin{equation*}
		\ell_M\triangleq
		\begin{cases}
			\left\lceil \dfrac{2(M-1)\big(3(t_1+t_0)-M+2\big)}{3M}\right\rceil, & \text{ if } M \text{ is even},\\[5mm]
			\left\lceil \dfrac{2M\big(3(t_1+t_0)-M+2\big)}{3(M+1)}\right\rceil, &\text{ if } M \text{ is odd}.
		\end{cases}
	\end{equation*}
	Then $r_{\operatorname{w}}(k,t_1,t_0)\ge \ell_M$, and consequently
	\begin{equation*}
		r_{\operatorname{w}}(k,t_1,t_0)\;\ge\;\max_{2\le M\le k+1}\ \ell_M .
	\end{equation*}
	\end{cor}

\begin{IEEEproof}
	Since \(M\le k+1\), the chosen vectors
	\(\mathbf u_i=(1^{\,i-1}0^{\,k-i+1})\)  \(\forall i\in[M]\), are well-defined and have distinct Hamming weights. Thus, \(f(\mathbf u_i)\neq f(\mathbf u_j)\) whenever \(i\neq j\).
	For \(i<j\), the vector \(\mathbf u_j\) is obtained from \(\mathbf u_i\) by changing exactly \(j-i\) zeros to ones. Hence, $d_{10}(\mathbf u_i,\mathbf u_j)=0\, \text{ and }
	d_{01}(\mathbf u_i,\mathbf u_j)=j-i.$
	Consequently, by the definition of the DRM, $[\mathbf D]_{ij}
	=\big(T,[T-(j-i)]^+\big).$
	Since $j-i \ge 1,$ we have \([T-(j-i)]^+ < T\), and hence $\min\big\{[\mathbf D]_{ij}^{(1)},[\mathbf D]_{ij}^{(2)}\big\}
	=[T-(j-i)]^+
	\ge T-(j-i).$
	
	Now, let $S_{\operatorname{w}}=\sum_{1\le i<j\le M}
	\min\big\{[\mathbf D]_{ij}^{(1)},[\mathbf D]_{ij}^{(2)}\big\}.$
	For each \(d\in\{1,\ldots,M-1\}\), there are exactly \(M-d\) pairs \((i,j)\) satisfying \(i<j\) and \(j-i=d\). Therefore,
	\begin{align*}
		S_{\operatorname{w}}
		&\ge \sum_{d=1}^{M-1}(M-d)(T-d)\\
		&=T\sum_{d=1}^{M-1}(M-d)
		-\sum_{d=1}^{M-1}d(M-d)\\
		&=\frac{TM(M-1)}{2}
		-\frac{M(M-1)(M+1)}{6}\\
		&=\frac{M(M-1)(3T-M-1)}{6}\\
		&=\frac{M(M-1)\big(3(t_1+t_0)-M+2\big)}{6}.
	\end{align*}
	
	Finally, applying Theorem~\ref{lempb}, for even \(M\), we obtain
	\begin{align*}
		r_{\operatorname{w}}(k, t_1, t_0)
		&\ge \left\lceil\frac{4S_{\operatorname{w}}}{M^2}\right\rceil\\
		&\ge
		\left\lceil
		\frac{2(M-1)\big(3(t_1+t_0)-M+2\big)}
		{3M}
		\right\rceil.
	\end{align*}
	For odd \(M\), similarly,
	\begin{align*}
		r_{\operatorname{w}}(k, t_1, t_0)
		&\ge \left\lceil\frac{4S_{\operatorname{w}}}{M^2-1}\right\rceil\\
		&\ge
		\left\lceil
		\frac{2M\big(3(t_1+t_0)-M+2\big)}
		{3(M+1)}
		\right\rceil.
	\end{align*}
\end{IEEEproof} 
The bounds in Corollary~\(\ref{cor:simplotkin}\) can be evaluated for small values of \(M\) to obtain the following explicit lower bounds on the redundancy for the Hamming-weight function.
\begin{example}
	Let \(f(\mathbf u)=\operatorname{w}_H(\mathbf u)\) and \(k\ge 3\). Applying Corollary~\ref{cor:simplotkin} for \(M=2,3,\) and \(4\), we obtain
	\begin{align*}
		r_{\operatorname{w}}(k,t_1,t_0)&\ge t_1+t_0, \qquad \qquad \quad \,\,\, M=2,\\
		r_{\operatorname{w}}(k,t_1,t_0)&\ge
		\left\lceil \frac{3(t_1+t_0)-1}{2}\right\rceil, \quad M=3,\\
		r_{\operatorname{w}}(k,t_1,t_0)&\ge
		\left\lceil \frac{3(t_1+t_0)-2}{2}\right\rceil, \quad M=4.
	\end{align*}
\end{example}
Taking $M=t_1+t_0+1$ in Corollary~\ref{cor:simplotkin} gives the following explicit,
though in general not optimal in $M$, lower bound in terms of $t_1$ and $t_0$.
\begin{cor}\label{simPBhamwtt1t0}
	Let $f(\mathbf u)=\operatorname{w}_H(\mathbf u)$ and $k\ge t_1+t_0$. Then,
	\[
	r_{\operatorname{w}}(k, t_1, t_0)\ge
	\begin{cases}
		\displaystyle
		\left\lceil
		\frac{2(t_1+t_0)\big(2(t_1+t_0)+1\big)}
		{3(t_1+t_0+1)}
		\right\rceil,
		& \text{ if } t_1+t_0\text{ is odd},\\[5mm]
		\displaystyle
		\left\lceil
		\frac{2(t_1+t_0+1)\big(2(t_1+t_0)+1\big)}
		{3(t_1+t_0+2)}
		\right\rceil,
		& \text{ if } t_1+t_0\text{ is even}.
	\end{cases}
	\]
\end{cor}

\begin{IEEEproof}
	Let $M=t_1+t_0+1$. Since $k\ge t_1+t_0$, we have $M\le k+1$, and
	$3(t_1+t_0)-M+2=2(t_1+t_0)+1$. Moreover, $M$ is even if and only if $t_1+t_0$ is odd.
	Thus, substituting \(M=t_1+t_0+1\) into Corollary~\(\ref{cor:simplotkin}\) yields the stated bounds.
\end{IEEEproof}
The maximization over $M$ in Corollary~\ref{cor:simplotkin} can be carried out in closed form, as the following remark shows.
\begin{rem}
	Write $t=t_1+t_0$ and $c=3t+2$. Before rounding up, the bound of Corollary~\ref{cor:simplotkin} equals
	$\tfrac23\big(c+1-M-\tfrac cM\big)$ for even $M$ and
	$\tfrac23\big(c+2-(M+1)-\tfrac{c+1}{M+1}\big)$ for odd $M$. Both are concave in $M$, with maxima
	at $M=\sqrt{3t+2}$ and $M=\sqrt{3t+3}-1$, respectively. Hence, for $k+1\ge\sqrt{3t+3}$, choosing $M$
	among the integers nearest to $\sqrt{3t}$ gives
	$r_{\operatorname{w}}(k,t_1,t_0)\ge 2t-O(\sqrt t)$, which exceeds the bound of
	Corollary~\ref{simPBhamwtt1t0} (about $\frac {4t} 3$) for large $t$.
\end{rem}
We now apply Theorem~\ref{thm:refined_plotkin} to the Hamming weight function. Let $2\le M\le k+1$,
$\mathbf u_i=(1^{i-1}0^{k-i+1})$ for $i\in[M]$ and $t=t_1+t_0$, $T=t+1$. By the proof of Corollary~\ref{cor:simplotkin},
$[\mathbf D]_{ij}=(T,[T-(j-i)]^+)$ for $i<j$, so
\begin{equation*}
	c_{ij}(\delta)=\max\big\{|\delta|,\ \min\{2T-\delta,\ 2[T-(j-i)]^++\delta\}\big\}.
\end{equation*}
Unlike $\sum_{i<j}\min\{[\mathbf D]^{(1)}_{ij},[\mathbf D]^{(2)}_{ij}\}$, which treats each pair separately,
$S$ is a minimum over weight vectors $\mathbf w=(\mathrm w_1,\dots,\mathrm w_M)\in\mathbb Z^M$, each of which is shared by all pairs. For $M=2$ and $M=3$, $S$ can be evaluated in closed form, which yields the following explicit lower bounds on $r_{\mathrm w}(k,t_1,t_0)$.

\begin{cor}\label{cor:hw23}
	Let $t=t_1+t_0\ge 1$. Consider 
	$\mathbf u_i=(1^{i-1}0^{k-i+1})$, $i\in[M]$.
	For $M=2$ ($k\ge 1$) and $M=3$ ($k\ge 2$), the
	quantity $S$ defined in \eqref{eq:S_star} evaluates to
	$t$ and $4t$, respectively. Consequently,
	\begin{equation*}
		r_{\mathrm w}(k,t_1,t_0)\ge t_1+t_0
		\quad (M=2), \qquad
		r_{\mathrm w}(k,t_1,t_0)\ge 2(t_1+t_0)
		\quad (M=3).
	\end{equation*}
\end{cor}
The proof of Corollary~\ref{cor:hw23} is given in Appendix~\ref{app:S_M23}.

Next, we compare the lower bounds on $r_{\mathrm w}(k,t_1,t_0)$ obtained from Theorem~\ref{thm:refined_plotkin}
(closed forms for $M=2,3$ in Appendix~\ref{app:S_M23}, numerical evaluation of $S$ for larger $M$)
with the Plotkin-type bound of Corollary~\ref{cor:simplotkin}.
\begin{rem}
	For $M=3$, Corollary~\ref{cor:simplotkin} gives $\left\lceil\frac {(3t-1)} 2\right\rceil$, while Corollary~\ref{cor:hw23} gives $2t$.
	The maximum over $M$ in Corollary~\ref{cor:simplotkin} is $2t-\Theta(\sqrt t)$, so the refined bound is strictly better
	for large $t$. For $M\ge4$, we do not have a closed form for $S$, but it can be computed by a finite search over integer
	weight vectors, which is practical for moderate $M$.
	Table~\ref{tab:refPB} lists $\max_{2\le M\le k+1}$ of the refined bound.
\end{rem}
\begin{table}[htbp]
	\centering
	\caption{Lower bounds on $r_{\mathrm w}(k,t_1,t_0)$ for $t=t_1+t_0$: Corollary~\ref{cor:simplotkin} (``Cor.''),
		the refined bound of Theorem~\ref{thm:refined_plotkin} (``Ref.'') and the exact value (``Exact''). Both bounds
		are maximized over $2\le M\le k+1$, $S$ is computed by exhaustive search over integer weight vectors, and the exact
		values are obtained by computer search.}
	\label{tab:refPB}
	\renewcommand{\arraystretch}{1.2}
	\begin{tabular}{c|ccc|ccc|ccc}
		\hline
		& \multicolumn{3}{c|}{$k=2$} & \multicolumn{3}{c|}{$k=4$} & \multicolumn{3}{c}{$k=5$}\\
		$t$ & Cor. & Ref. & Exact & Cor. & Ref. & Exact & Cor. & Ref. & Exact\\
		\hline
		1 & 1 & 2 & 2 & 1 & 2 & 2 & 1 & 2 & 2\\
		2 & 3 & 4 & 4 & 3 & 4 & 4 & 3 & 4 & 4\\
		3 & 4 & 6 & 6 & 4 & 6 & 6 & 4 & 6 & 7\\
		4 & 6 & 8 & 8 & 6 & 9 & 9 & 6 & 9 & 9\\
		\hline
	\end{tabular}
\end{table}

\subsection{Hamming Weight Distribution Function}
The Hamming weight distribution function groups the possible Hamming
weights into consecutive intervals of a fixed length. For \(\tau\in\mathbb{N}\), it is defined as $f(\mathbf{u})=\Delta_\tau(\mathbf{u})
=\left\lfloor\frac{\operatorname{w}_H(\mathbf{u})}{\tau}\right\rfloor,
\, \mathbf{u}\in\mathbb{F}_2^k.$
The number of distinct function values is $E=|\operatorname{Im}(f)|
=\left\lceil\frac{k+1}{\tau}\right\rceil.$
We next present an explicit optimal construction of an AFCC for this function. The appended redundancy vector is determined by the residue of the Hamming weight modulo \(\tau\).
	\begin{cons}
		\label{constr:hwdf}
		Let $w=\operatorname{w}_H(\mathbf{u})\bmod \tau
		\in\{0,1,\ldots,\tau-1\}$ for  \(\mathbf{u}\in\mathbb{F}_2^k\) and suppose that \(\tau\geq t+1\).
		For each \(w\in\{0,1,\ldots,\tau-1\}\), define the parity
		vector \(\mathbf{p}_w\in\mathbb{F}_2^t\) as $\mathbf{p}_w
		=0^{\min\{w,t\}}1^{t-\min\{w,t\}},$ where \(t=t_1+t_0,\)
		and the encoding is given by $\operatorname{Enc}(\mathbf{u})
		=\bigl(\mathbf{u},\mathbf{p}_w\bigr).$
	\end{cons} The following lemma establishes that Construction~\ref{constr:hwdf} yields an AFCC for the Hamming weight distribution function with redundancy \(r=t_1+t_0\), which is optimal for $k \ge \tau.$
	\begin{lem}
		\label{lem:hwdf-afcc}
		For the Hamming weight distribution function $\Delta_\tau(\mathbf u)=\left\lfloor\frac{\operatorname{w}_H(\mathbf{u})}{\tau}\right\rfloor,$
		the encoding in Construction~\ref{constr:hwdf}
		defines an AFCC whenever \(\tau\geq t+1.\)
		Consequently, the redundancy of the constructed AFCC is $r=t_1+t_0.$ 
	\end{lem} 
	\begin{IEEEproof}
		Let \(\mathbf u, \mathbf v\in\mathbb{F}_2^k\) be two information vectors such that
		\(\Delta_\tau(\mathbf u)\neq\Delta_\tau(\mathbf v)\). Without loss of generality,
		assume that $a=\operatorname{w}_H(\mathbf{u})<\operatorname{w}_H(\mathbf{v})=b.$
		Let \(w_1 = a \bmod \tau\), \(w_2 = b \bmod \tau\), and $D = b - a.$
		By the identity $d_{01}(\mathbf u, \mathbf v)-d_{10}(\mathbf u, \mathbf v)=\operatorname{w}_H(\mathbf{v})-\operatorname{w}_H(\mathbf{u}),$
		we have $d_{01}(\mathbf u, \mathbf v)\geq D.$
		We consider two cases.
		
		\emph{Case 1: \(D\geq t+1\).}
	In this case, we obtain
		\[
		\begin{aligned}
			d_{01}(\operatorname{Enc}(\mathbf u),\operatorname{Enc}(\mathbf v))
			&=d_{01}(\mathbf u, \mathbf v)
			+d_{01}(\mathbf p_{w_1}, \mathbf p_{w_2})\\
			&\geq d_{01}(\mathbf u, \mathbf v)
			\geq D\\
			&\geq t+1.
		\end{aligned}
		\]
		Hence, the required asymmetric-distance separation holds.
		
		\emph{Case 2: \(D\leq t\).}
		Write $a=q_1\tau+w_1,\,
		b=q_2\tau+w_2,$
		where \(0\leq w_1,w_2<\tau\). Since
		\(\Delta_\tau(\mathbf u)\neq\Delta_\tau(\mathbf v)\), we have \(q_1<q_2\).
		Moreover, \(D\leq t<\tau\) implies that \(q_2=q_1+1\).
		Therefore, $D=\tau+w_2-w_1,$
		or equivalently, $w_1-w_2=\tau-D.$
		In particular, \(w_1>w_2\). Since \(w_1\leq \tau-1\),
		we further obtain $w_2=w_1-\tau+D
		\leq D-1\leq t-1.$
		
		We now show that $d_{01}(\mathbf p_{w_1}, \mathbf p_{w_2})\geq t+1-D.$
		First, suppose that \(w_1\leq t\). Since \(w_2<w_1\),
		the definition of the parity vectors gives $d_{01}(\mathbf p_{w_1}, \mathbf p_{w_2})
		=w_1-w_2
		=\tau-D
		\geq t+1-D,$
		where the last inequality follows from \(\tau\geq t+1\).
		
		Next, suppose that \(w_1>t\). In this case,
		\(\mathbf p_{w_1}=0^t\), whereas
		\(\mathbf p_{w_2}=0^{w_2}1^{t-w_2}\), since \(w_2\leq t-1\). 
		Consequently,
		\[
		\begin{aligned}
			d_{01}(\mathbf p_{w_1}, \mathbf p_{w_2})
			&=t-w_2\\
			&\geq t-(D-1)\\
			&=t+1-D.
		\end{aligned}
		\]
		Thus, in either case, $d_{01}(\mathbf p_{w_1},p_{w_2})\geq t+1-D.$
		
		Combining this inequality with \(d_{01}(\mathbf u, \mathbf v)\geq D\),
		we obtain
		\[
		\begin{aligned}
			d_{01}(\operatorname{Enc}(\mathbf u),\operatorname{Enc}(\mathbf v))
			&=d_{01}(\mathbf u, \mathbf v)
			+d_{01}(\mathbf p_{w_1}, \mathbf p_{w_2})\\
			&\geq D+(t+1-D)\\
			&=t+1.
		\end{aligned}
		\]
		Therefore, for every pair \(\mathbf u, \mathbf v\) satisfying
		\(\Delta_\tau(\mathbf u)\neq\Delta_\tau(\mathbf v)\), we have
		\[
		\max\left\{
		d_{01}(\operatorname{Enc}(\mathbf u),\operatorname{Enc}(\mathbf v)),
		d_{10}(\operatorname{Enc}(\mathbf u),\operatorname{Enc}(\mathbf v))
		\right\}\geq t+1.
		\]
		
		This is precisely the required separation condition for an
		AFCC correcting up to \(t_1\) $1$-errors and
		\(t_0\) $0$-errors. Hence, the construction
		defines an AFCC with redundancy \(r=t=t_1+t_0\).
	\end{IEEEproof}
	\begin{rem}\label{rem:hwdf-opt}
		Construction~\ref{constr:hwdf} is optimal for \(k\ge \tau\ge t_1+t_0+1\), since its redundancy \(t_1+t_0\) meets the lower bound of Corollary~\ref{cor1}.
	\end{rem}
	An example illustrating Construction~\ref{constr:hwdf} for a particular choice of \(k\), \(\tau\), \(t_1\), and \(t_0\) is given below.
	\begin{example}
		Consider the Hamming weight distribution function $f(\mathbf{u})=\left\lfloor\frac{\operatorname{w}_H(\mathbf{u})}{3}\right\rfloor,
		\, \mathbf{u}\in\mathbb{F}_2^4,$
		with \(\tau=3\), and let \(t_1=t_0=1\). Thus, \(t=2\), and
		the condition \(\tau\geq t+1\) is satisfied.
		According to Construction~\ref{constr:hwdf}, the parity
		vectors corresponding to the possible values of \(w\) are $\mathbf{p}_0=11, \,
			\mathbf{p}_1=01, \text{ and }
			\mathbf{p}_2=00,$ respectively. 
	For \(\mathbf{u}=0011\) and \(\mathbf{v}=0111\), we have $f(\mathbf{u})=0,\, f(\mathbf{v})=1,$ and correspondingly
	$\mathbf{p}_2=00,\, \mathbf{p}_0=11.$
	Thus, $\operatorname{Enc}(\mathbf{u})=001100,\,
	\operatorname{Enc}(\mathbf{v})=011111,$
	and $d_{01}(\operatorname{Enc}(\mathbf{u}),\operatorname{Enc}(\mathbf{v}))=3,
	\,
	d_{10}(\operatorname{Enc}(\mathbf{u}),\operatorname{Enc}(\mathbf{v}))=0.$
	Hence, the required separation $\max\{d_{01},d_{10}\}=3=t_1+t_0+1$
	is satisfied with redundancy \(r=2\).
	\end{example}
	Next, we consider the broader class of locally bounded functions and develop corresponding constructions of AFCCs.
\subsection{Locally Bounded Function}
We first introduce the notion of locally binary functions and present a construction of AFCCs for such functions, together with the corresponding function decoding algorithm. We then generalize the construction to locally \((t_1+t_0,\lambda)\)-bounded functions and show that important functions, including the Hamming weight and Hamming weight distribution functions, belong to this class. To formalize locally bounded functions, we introduce the following definitions.
\begin{defn}
	Let $f: \mathbb F_2^k \to \operatorname{Im}(f), \mathbf u \in \mathbb F_2^k.$ The asymmetric function ball of radius $\rho$ around a message $\mathbf u$ under the asymmetric distance is defined as $B_a^f(\mathbf u, \rho) \triangleq \{ f(\mathbf u'): \mathbf u' \in  \mathbb F_2^k \text { and } d_A(\mathbf u, \mathbf u') \le \rho.\}$
\end{defn}
\begin{defn}
	A function $f: \mathbb F_2^k \to \operatorname{Im}(f)$ is called a locally $(\rho, \lambda)$-bounded function in the asymmetric distance, if for all $\mathbf u \in \mathbb F_2^k,$ $|B_a^f(\mathbf u, \rho)| \le \lambda.$
\end{defn} We next consider locally binary functions, for which at most two distinct function values occur within the asymmetric ball of radius \(t_1+t_0\) around any message.
\begin{defn}
	A function $f:\mathbb F_2^k\to\operatorname{Im}(f)$ is called a $(t_1+t_0)$-locally binary if it is locally $(t_1+t_0,2)$-bounded, i.e., $|B_a^f(\mathbf u,t_1+t_0)|\le 2$ for all $\mathbf u\in\mathbb F_2^k$.
\end{defn}
The following lemma establishes an upper bound on the optimal 
redundancy of AFCCs corresponding to \((t_1+t_0)\)-locally binary functions.
\begin{lem}\label{lem:lbinf}
	For any \((t_1+t_0)\)-locally binary function \(f\), 
	\(r_f(k,t_1,t_0)\le t_1+t_0+1\).
\end{lem}
\begin{IEEEproof}
	Let \(t=t_1+t_0\). Without loss of generality, assume that
	\(\operatorname{Im}(f)=\{f_1,f_2,\ldots,f_E\}\) is ordered as
	\(f_1<f_2<\cdots<f_E\). For each \(\mathbf{u}\in\mathbb{F}_2^k\),
	define
	\[
	\omega_t(\mathbf{u})=
	\begin{cases}
		1, & \text{if } f(\mathbf{u})=\max B_a^f(\mathbf{u},t),\\
		0, & \text{otherwise}.
	\end{cases}
	\]
	We construct a systematic encoding function $\operatorname{Enc}(\mathbf{u})
	=\big(\mathbf{u},\omega_t(\mathbf{u})^{t+1}\big),$
	where \(\omega_t(\mathbf{u})^{t+1}\) denotes the
	\((t+1)\)-fold repetition of the bit \(\omega_t(\mathbf{u})\).
	
	We first verify that this encoding defines a
	\((t_1,t_0)\)-AFCC for \(f\). Consider any
	\(\mathbf{u},\mathbf{v}\in\mathbb{F}_2^k\) such that
	\(f(\mathbf{u})\neq f(\mathbf{v})\). If
	\(d_A(\mathbf{u},\mathbf{v})>t\), then $d_A(\operatorname{Enc}(\mathbf{u}),
	\operatorname{Enc}(\mathbf{v}))
	\ge d_A(\mathbf{u},\mathbf{v})
	\ge t+1.$
	Otherwise, if \(d_A(\mathbf{u},\mathbf{v})\le t\), then $f(\mathbf{v})\in B_a^f(\mathbf{u},t)
	\,\text{and}\,
	f(\mathbf{u})\in B_a^f(\mathbf{v},t).$
	Since \(f\) is \(t\)-locally binary, both function balls
	contain exactly the two distinct values \(f(\mathbf{u})\)
	and \(f(\mathbf{v})\). Consequently, the indicators
	\(\omega_t(\mathbf{u})\) and \(\omega_t(\mathbf{v})\)
	are different. Thus, the corresponding parity vectors
	differ in all \(t+1\) positions, yielding $d_A(\operatorname{Enc}(\mathbf{u}),
	\operatorname{Enc}(\mathbf{v}))\ge t+1.$
	Hence, the encoding satisfies the AFCC condition, and
	therefore \(r_f(k,t_1,t_0)\le t+1\).
	
	We next describe the function decoding procedure. Suppose $\mathbf{y}=(\mathbf{u}',\mathbf{p}')$
	is received when \(\operatorname{Enc}(\mathbf{u})\) is
	transmitted, where at most \(t_1\) $1$-errors and at most \(t_0\) $0$-errors occur.
	The decoder first computes the candidate function set
	\[
	\mathcal{B}_f(\mathbf{u}')
	=
	\left\{
	f(\mathbf{v}):
	\begin{array}{l}
		d_{10}(\mathbf{v},\mathbf{u}')\le t_1,\\
		d_{01}(\mathbf{v},\mathbf{u}')\le t_0
	\end{array}
	\right\}.
	\]
	Since \(\mathbf{u}\) is a valid candidate, we have
	\(f(\mathbf{u})\in\mathcal{B}_f(\mathbf{u}')\).
	Moreover, for every candidate \(\mathbf{v}\), the
	triangle inequalities for the directed distances give
	\[
	\begin{aligned}
		d_{10}(\mathbf{u},\mathbf{v})
		&\le d_{10}(\mathbf{u},\mathbf{u}')
		+d_{10}(\mathbf{u}',\mathbf{v})\\
		&\le t_1+t_0,
		\\
		d_{01}(\mathbf{u},\mathbf{v})
		&\le d_{01}(\mathbf{u},\mathbf{u}')
		+d_{01}(\mathbf{u}',\mathbf{v})\\
		&\le t_0+t_1.
	\end{aligned}
	\]
	Therefore, $\mathcal{B}_f(\mathbf{u}')
	\subseteq B_a^f(\mathbf{u},t).$
	It follows from the locally binary property that $|\mathcal{B}_f(\mathbf{u}')|\le 2.$

	If \(|\mathcal{B}_f(\mathbf{u}')|=1\), the decoder
	outputs its unique element, which is necessarily
	\(f(\mathbf{u})\).
	Otherwise, \(|\mathcal{B}_f(\mathbf{u}')|=2\), and $\mathcal{B}_f(\mathbf{u}')=B_a^f(\mathbf{u},t).$
	The decoder then performs a threshold decision based on the
	Hamming weight of the received parity vector \(\mathbf{p}'\)
	to recover \(\omega_t(\mathbf{u})\). Indeed, if
	\(\omega_t(\mathbf{u})=0\), then $\operatorname{w}_H(\mathbf{p}')\le t_0,$
	whereas if \(\omega_t(\mathbf{u})=1\), then $\operatorname{w}_H(\mathbf{p}')
	\ge (t+1)-t_1=t_0+1.$
	Thus, the indicator bit is correctly recovered through
	the threshold decision
	\[
	\widehat{\omega}_t=
	\begin{cases}
		1, & \operatorname{w}_H(\mathbf{p}')>t_0,\\
		0, & \operatorname{w}_H(\mathbf{p}')\le t_0.
	\end{cases}
	\]
	
	Finally, the decoder outputs
	\[
	\widehat{f}(\mathbf{u})=
	\begin{cases}
		\max\mathcal{B}_f(\mathbf{u}'),
		& \widehat{\omega}_t=1,\\
		\min\mathcal{B}_f(\mathbf{u}'),
		& \widehat{\omega}_t=0.
	\end{cases}
	\]
	By the definition of \(\omega_t(\mathbf{u})\), this
	output is precisely \(f(\mathbf{u})\). Hence, the
	constructed encoding enables correct function decoding
	under the prescribed asymmetric error constraints.
\end{IEEEproof} Combining the lower bound obtained from Corollary~\ref{cor1} with the upper bound established in Lemma~\ref{lem:lbinf}, we obtain the following result on the optimal redundancy of AFCCs for \((t_1+t_0)\)-locally binary functions.
\begin{cor}\label{cor:locally-binary}
	For any $(t_1+t_0)$-locally binary function
	$f:\mathbb F_2^k\to\operatorname{Im}(f)$, the optimal
	redundancy satisfies $t_1+t_0
	\le r_f(k,t_1,t_0)
	\le t_1+t_0+1.$
	Thus, the exact optimal redundancy of AFCCs for \((t_1+t_0)\)-locally binary functions can be either \(t_1+t_0\) or \(t_1+t_0+1\).
\end{cor}
The following example illustrates the construction of an AFCC for a \((t_1+t_0)\)-locally binary function and demonstrates how the corresponding decoder recovers the function value in the presence of asymmetric errors.
\begin{example}
	Consider $f:\mathbb F_2^2\to\mathbb F_2$, $f(\mathbf u)=u_1\oplus u_2$ for $\mathbf u=(u_1,u_2),$
	where $\oplus$ denotes addition modulo $2$. Let
	$t_1=t_0=1$, so that $t=t_1+t_0=2$.
	Since $\operatorname{Im}(f)=\{0,1\}$, the function is
	$(t_1+t_0)$-locally binary. Define
	\[
	\omega_t(\mathbf u)=
	\begin{cases}
		1, & f(\mathbf u)=\max B_a^f(\mathbf u,t),\\
		0, & \text{otherwise}.
	\end{cases}
	\]
	$B_a^f(\mathbf u,2)=\{0,1\}$ and $\operatorname{Enc}(\mathbf u)
	=(\mathbf u,\omega_t(\mathbf u)^3) \,\,\forall \mathbf u\in\mathbb F_2^2$.
	The resulting code is
	\[
	\mathcal C=
	\left\{
	\begin{array}{ll}
		00\,000, & \mathbf u=00,\\
		01\,111, & \mathbf u=01,\\
		10\,111, & \mathbf u=10,\\
		11\,000, & \mathbf u=11.
	\end{array}
	\right.
	\]
	
	To illustrate the decoding procedure, suppose that
	$\operatorname{Enc}(11)=11\,000$ is transmitted and the
	received vector is $\mathbf y=(\mathbf u',\mathbf p')=(01,001),$
	resulting from one $1\to0$ error in the information part
	and one $0\to1$ error in the parity part. The candidate
	function-value set is $\mathcal B_f(01)=
	\left\{f(\mathbf v):
	d_{10}(01,\mathbf v)\le 1,\;
	d_{01}(01,\mathbf v)\le 1
	\right\}.$
	The following table lists the relevant directed distances
	and the corresponding function values.
	\[
	\begin{array}{c|c|c|c}
		\mathbf v&
		d_{10}(\mathbf v, 01)&
		d_{01}(\mathbf v, 01)&f(\mathbf v)\\
		\hline
		00&0&1&0\\
		01&0&0&1\\
		10&1&1&1\\
		11&1&0&0
	\end{array}
	\]
	Hence, $\mathcal B_f(01)=\{0,1\}$. Moreover,
	$\operatorname{w}_H(\mathbf p')=1\le t_0$, and the
	threshold decision therefore yields
	$\widehat{\omega}_t=0$. Consequently, the decoder outputs $\widehat f(11)=\min\mathcal B_f(01)=0,$
	which agrees with the transmitted function value
	$f(11)=0$.
\end{example} 

To generalize the construction of AFCCs from \((t_1+t_0)\)-locally binary functions to locally \((t_1+t_0,\lambda)\)-bounded functions, we first establish the following lemma for functions whose images admit a suitable ordering.
\begin{lem}\label{lem:coloring}
	Let $f:\mathbb F_2^k\to\operatorname{Im}(f)$ be a locally
	$(\rho,\lambda)$-bounded function under the asymmetric
	distance $d_A$, where $\lambda$ is a positive integer.
	Suppose that there exists a total order $\prec$ on
	$\operatorname{Im}(f)$ such that, for every
	$\mathbf u\in\mathbb F_2^k$, the asymmetric function ball
	$B_a^f(\mathbf u,\rho)$ is a contiguous block with respect
	to $\prec$. Here, a contiguous block means a set of the
	form $\{y_j,y_{j+1},\ldots,y_{j+s-1}\}$ in the ordered
	image $\operatorname{Im}(f)=\{y_0\prec y_1\prec\cdots
	\prec y_{E-1}\}$.
	Then, there exists a mapping
	$\operatorname{Col}_f:\mathbb F_2^k\to[\lambda]$ such that,
	for any $\mathbf u,\mathbf v\in\mathbb F_2^k$ satisfying
	$d_A(\mathbf u,\mathbf v)\le\rho$ and
	$f(\mathbf u)\ne f(\mathbf v)$, we have $\operatorname{Col}_f(\mathbf u)
	\ne \operatorname{Col}_f(\mathbf v).$
\end{lem}

\begin{IEEEproof}
	Let $\operatorname{Im}(f)
	=\{y_0\prec y_1\prec\cdots\prec y_{E-1}\}$
	be the image of $f$ ordered according to $\prec$.
	Define a coloring
	$\mu:\operatorname{Im}(f)\to[\lambda]$ by $\mu(y_j)=1+(j\bmod\lambda),
	\, 0\le j\le E-1.$
	By construction, the colors $1,2,\ldots,\lambda$ are
	assigned cyclically along the order $\prec$.
	Since $f$ is locally $(\rho,\lambda)$-bounded, every
	asymmetric function ball contains at most $\lambda$
	distinct function values. Moreover, by assumption, each
	such ball is a contiguous block in the ordered image.
	Consequently, $\mu$ is injective on every asymmetric
	function ball: indeed, any two distinct indices in a
	block of at most $\lambda$ consecutive indices have
	distinct residues modulo $\lambda$.
	
	Now, define $\operatorname{Col}_f:\mathbb F_2^k\to[\lambda]$
	by $\operatorname{Col}_f(\mathbf u)
	=\mu(f(\mathbf u)).$
	We show that $\operatorname{Col}_f$ satisfies the
	desired separation condition. Suppose that
	$\mathbf u,\mathbf v\in\mathbb F_2^k$ satisfy
	$d_A(\mathbf u,\mathbf v)\le\rho$ and
	$f(\mathbf u)\ne f(\mathbf v)$.
	By the definition of the asymmetric function ball,
	$f(\mathbf v)\in B_a^f(\mathbf u,\rho)$. Also,
	$f(\mathbf u)\in B_a^f(\mathbf u,\rho)$, since
	$d_A(\mathbf u,\mathbf u)=0$.
	Since $\mu$ is injective on this ball, we obtain $\mu(f(\mathbf u))\ne\mu(f(\mathbf v)).$
	Therefore, $\operatorname{Col}_f(\mathbf u)
	\ne\operatorname{Col}_f(\mathbf v).$
\end{IEEEproof} The following remark clarifies the additional ordering condition required in the lemma and identifies some functions for which this condition is satisfied.
\begin{rem}
	The existence of a total order satisfying the contiguity
	condition is an additional requirement and does not follow
	from local $(\rho,\lambda)$-boundedness alone. This
	condition is satisfied, for example, by the Hamming weight
	function $\operatorname{w}_H$ and the Hamming weight distribution function
	$\Delta_\tau$ under their respective natural orders.
\end{rem} For $\lambda\ge 3$, we next present an explicit construction
of AFCCs for locally $(t_1+t_0,\lambda)$-bounded functions.
The construction assigns distinct binary vectors of equal
Hamming weight to the colors and uses repeated copies of
these vectors as parity vectors.

For $\lambda\ge 2$, define $n_\lambda \triangleq
\min\left\{n\ge 1:
\binom{n}{\left\lfloor \frac n 2\right\rfloor}\ge\lambda
\right\}.$ By the definition of $n_\lambda$, we can choose $\lambda$
distinct binary vectors
$\mathbf p'_1,\mathbf p'_2,\ldots,\mathbf p'_\lambda$
of length $n_\lambda$, each having Hamming weight
$\left\lfloor \frac {n_\lambda}2\right\rfloor$. Consequently, for any
$i\neq j$, $d_{10}(\mathbf p'_i,\mathbf p'_j)
=d_{01}(\mathbf p'_i,\mathbf p'_j)\ge 1.$
\begin{lem}
	\label{lem:lbcons}
	Let $f:\mathbb F_2^k\to\operatorname{Im}(f)$ be a locally
	$(t_1+t_0,\lambda)$-bounded function, where $\lambda\ge3$, satisfying the
	contiguity condition in Lemma~\ref{lem:coloring}.
	Then, the optimal redundancy of AFCCs for $f$ satisfies $r_f(k,t_1,t_0)\le
	n_\lambda\,(t_1+t_0),$
	where $n_\lambda=
	\min\left\{n\ge 1:
	\binom{n}{\left\lfloor\frac n 2\right\rfloor}\ge\lambda
	\right\}.$
\end{lem}
\begin{IEEEproof}
	By Lemma~\ref{lem:coloring}, there exists
	a coloring
	$\operatorname{Col}_f:\mathbb F_2^k\to[\lambda]$
	such that, for any $\mathbf u,\mathbf v\in\mathbb F_2^k$, $f(\mathbf u)\neq f(\mathbf v), \, d_A(\mathbf u,\mathbf v)\le t
	\implies
	\operatorname{Col}_f(\mathbf u)\neq
	\operatorname{Col}_f(\mathbf v).$
	Choose $\lambda$ distinct binary vectors
	$\mathbf p'_1,\mathbf p'_2,\ldots,\mathbf p'_\lambda$
	of length $n_\lambda$, each having Hamming weight
	$\left\lfloor \frac {n_\lambda}2\right\rfloor$, as described above.
	
	For each $\mathbf u\in\mathbb F_2^k$, construct the parity
	vector $\mathbf p_{\mathbf u}=
	\underbrace{
		(\mathbf p'_{\operatorname{Col}_f(\mathbf u)},
		\mathbf p'_{\operatorname{Col}_f(\mathbf u)},\ldots,
		\mathbf p'_{\operatorname{Col}_f(\mathbf u)})
	}_{t\text{ repetitions}}.$
	The corresponding systematic encoding is given by $\operatorname{Enc}(\mathbf u)=(\mathbf u,\mathbf p_{\mathbf u}).$
	
	We verify that this encoding defines a $(t_1,t_0)$-AFCC
	for $f$. Consider any $\mathbf u,\mathbf v\in\mathbb F_2^k$
	such that $f(\mathbf u)\neq f(\mathbf v)$.
	If $d_A(\mathbf u,\mathbf v)\ge t+1$, then $d_A(\operatorname{Enc}(\mathbf u),
	\operatorname{Enc}(\mathbf v))
	\ge d_A(\mathbf u,\mathbf v)\ge t+1.$
	Otherwise, if $d_A(\mathbf u,\mathbf v)\le t$, then $\operatorname{Col}_f(\mathbf u)\neq
	\operatorname{Col}_f(\mathbf v).$
	Consequently, by the construction of the parity vectors, we obtain $d_{10}(\mathbf p_{\mathbf u},\mathbf p_{\mathbf v})
	\ge t,\,
	d_{01}(\mathbf p_{\mathbf u},\mathbf p_{\mathbf v})
	\ge t.$
	Furthermore, since $\mathbf u\neq\mathbf v$, $\max\{d_{10}(\mathbf u,\mathbf v),
	d_{01}(\mathbf u,\mathbf v)\}\ge 1.$
	Therefore,
	\begin{align*}
		d_A(\operatorname{Enc}(\mathbf u),
		\operatorname{Enc}(\mathbf v))
		&=\max\big\{
		d_{10}(\mathbf u,\mathbf v)
		+d_{10}(\mathbf p_{\mathbf u},\mathbf p_{\mathbf v}),
		 d_{01}(\mathbf u,\mathbf v)
		+d_{01}(\mathbf p_{\mathbf u},\mathbf p_{\mathbf v})
		\big\}\\
		&\ge t+1.
	\end{align*}
	
	Thus, in both cases, $d_A(\operatorname{Enc}(\mathbf u),
	\operatorname{Enc}(\mathbf v))
	\ge t_1+t_0+1$
	whenever $f(\mathbf u)\neq f(\mathbf v)$.
	Hence, the proposed encoding defines a $(t_1,t_0)$-AFCC
	for $f$. Since the parity vectors have length
	$n_\lambda\,(t_1+t_0)$, the claimed redundancy bound follows.
\end{IEEEproof} 
The following example illustrates the construction for locally \((t_1+t_0,\lambda)\)-bounded functions with \(\lambda=3\) and \(\lambda=4\).

\begin{example}
	Consider a locally \((t_1+t_0,\lambda)\)-bounded function satisfying the
	contiguity condition in Lemma~\ref{lem:coloring}.
	For \(\lambda=3\), we have $n_3=\min\left\{n\ge 1:
	\binom{n}{\lfloor n/2\rfloor}\ge 3\right\}=3.$
	Choose $\mathbf p'_1=100,\, \mathbf p'_2=010,\, \text {and } \mathbf p'_3=001$, each having Hamming weight \(1\) and length $3$, respectively.
	Since these vectors have equal Hamming weight, any two distinct vectors satisfy $d_{10}(\mathbf p'_i,\mathbf p'_j)
	=d_{01}(\mathbf p'_i,\mathbf p'_j)=1.$
	Repeating each vector \(t\) times, we obtain parity vectors of length \(3t\). Consequently, the resulting AFCC has redundancy $r_f(k,t_1,t_0)\le 3(t_1+t_0).$
	
	Similarly, for \(\lambda=4\), we have $n_4=\min\left\{n\ge 1:
	\binom{n}{\lfloor n/2\rfloor}\ge 4\right\}=4.$
	In this case, choose $\mathbf p'_1=1100, \,\mathbf p'_2=1010,\, \mathbf p'_3=1001, \text { and } \mathbf p'_4=0110$, each having Hamming weight \(2\) and length $4$, respectively.
	Again, any two distinct vectors have equal Hamming weight and hence satisfy $d_{10}(\mathbf p'_i,\mathbf p'_j)
	=d_{01}(\mathbf p'_i,\mathbf p'_j)\ge 1.$
	Repeating each vector \(t\) times gives parity vectors of length \(4t\), yielding $r_f(k,t_1,t_0)\le 4(t_1+t_0).$
	Thus, the construction gives redundancy \(3(t_1+t_0)\) and \(4(t_1+t_0)\) for \(\lambda=3\) and \(\lambda=4\), respectively.
\end{example}
We next describe the function decoding procedure. Suppose
$\mathbf y=(\mathbf u',\mathbf p')$ is received when
$\operatorname{Enc}(\mathbf u)$ is transmitted, where at most
$t_1$ $1$-errors and at most $t_0$ $0$-errors occur.
The decoder forms the candidate set $\mathcal U(\mathbf y)
=
\left\{
\mathbf v\in S_{(t_0,t_1)}(\mathbf u'):
\mathbf y\in S_{(t_1,t_0)}(\operatorname{Enc}(\mathbf v))
\right\}.$ The first condition restricts the search to messages that
are consistent with the received information vector, whereas
the second condition verifies whether the corresponding
complete codeword could have produced $\mathbf y$.
Note that the first condition is implied by the second,
since the encoding is systematic.

The decoder outputs $f(\mathbf v)$ for any
$\mathbf v\in\mathcal U(\mathbf y)$. We show that this
output is well-defined. Consider any
$\mathbf v,\mathbf v'\in\mathcal U(\mathbf y)$.
By the definition of $\mathcal U(\mathbf y)$, the received
vector $\mathbf y$ belongs to both
$S_{(t_1,t_0)}(\operatorname{Enc}(\mathbf v))$ and
$S_{(t_1,t_0)}(\operatorname{Enc}(\mathbf v'))$.
These two spheres are disjoint whenever
$f(\mathbf v)\ne f(\mathbf v')$, since the AFCC condition
ensures that $d_A(\operatorname{Enc}(\mathbf v),
\operatorname{Enc}(\mathbf v'))
\ge t_1+t_0+1.$
Consequently, $f(\mathbf v)=f(\mathbf v')$ for all
$\mathbf v,\mathbf v'\in\mathcal U(\mathbf y)$, and hence
the decoder output is unique.
Moreover, the transmitted message $\mathbf u$ belongs to
$\mathcal U(\mathbf y)$ whenever the channel introduces at
most $t_1$ errors of type $1\to 0$ and at most $t_0$
errors of type $0\to 1$. Therefore, the candidate set is
nonempty under the prescribed error model, and the decoder
correctly outputs $f(\mathbf u)$.

We now illustrate the function-decoding procedure for the Hamming weight function with $\lambda=3$ over a Z-channel.
\begin{example}
	Let $f=\operatorname{w}_H$ on $\mathbb F_2^2$ and $(t_1,t_0)=(1,0)$, so $t=1$ and only $1\to0$ errors occur.
	Since $f$ takes only $k+1=3$ values, it is trivially locally $(t,3)$-bounded, and its asymmetric function balls are contiguous under the natural order of the weights. Hence $\lambda=3$ and $n_3=3$, with $\mathbf p'_1=100$, $\mathbf p'_2=010$, $\mathbf p'_3=001$ as before.
	Coloring the weights $0,1,2$ by $1,2,3$ and repeating each vector $t=1$ time gives
	\[
	\mathrm{Enc}(00)=00\,100,\quad
	\mathrm{Enc}(01)=01\,010,\quad
	\mathrm{Enc}(10)=10\,010,\quad
	\mathrm{Enc}(11)=11\,001.
	\]
	
	Suppose $\mathrm{Enc}(11)$ is transmitted and its first bit flips $1\to0$, so that
	$\mathbf y=(\mathbf u',\mathbf p')=(01,\,001)$ is received.
	Since only $1\to0$ errors occur, the transmitted message can be obtained from $\mathbf u'$ by at most $t_1=1$ change $0\to1$. The decoder therefore searches $S_{(t_0,t_1)}(\mathbf u')=S_{(0,1)}(01)=\{01,\,11\}.$
	It then tests whether $\mathbf y\in S_{(1,0)}(\mathrm{Enc}(\mathbf v))$ for each candidate,
	\begin{itemize}
		\item $\mathbf v=01:$ $\mathrm{Enc}(\mathbf v)=01\,010$ gives $d_{10}(\mathrm{Enc}(\mathbf v),\mathbf y)=1\le t_1$ but $d_{01}(\mathrm{Enc}(\mathbf v),\mathbf y)=1>t_0=0$, so $\mathbf v$ is rejected;
		\item $\mathbf v=11:$ $\mathrm{Enc}(\mathbf v)=11\,001$ gives $d_{10}(\mathrm{Enc}(\mathbf v),\mathbf y)=1\le t_1$ and $d_{01}(\mathrm{Enc}(\mathbf v),\mathbf y)=0\le t_0$, so $\mathbf v$ is accepted.
	\end{itemize}
	Hence $\mathcal U(\mathbf y)=\{11\}$, and the decoder outputs $f(11)=2$.
\end{example}

 The following lemma establishes the local boundedness of the Hamming weight distribution function under the asymmetric distance, thereby enabling the general AFCC construction for locally bounded functions.
\begin{lem}\label{lem:hwd-locally-bounded}
	Let $t_1,t_0\in\mathbb N_0$ with $t=t_1+t_0\ge 1$, and let $\tau\in\mathbb N$.
	The Hamming weight distribution function
	$\Delta_\tau(\mathbf u)=\left\lfloor\frac{\operatorname{w}_H(\mathbf u)}{\tau}\right\rfloor$
	is locally $\left(t,\left\lceil\frac{2t}{\tau}\right\rceil+1\right)$-bounded.
\end{lem}

\begin{IEEEproof}
	For any $\mathbf u\in\mathbb{F}_2^k$, consider the asymmetric distance
	ball $B_a(\mathbf u,t)=\{\mathbf v\in\mathbb{F}_2^k:d_A(\mathbf u, \mathbf v)\leq t\}.$
	Let $\Delta_{\max}=\max_{\mathbf v\in B_a(\mathbf u,t)}
	\Delta_\tau(\mathbf v)$
	and $\Delta_{\min}=\min_{\mathbf v\in B_a(\mathbf u,t)}
	\Delta_\tau(\mathbf v).$
	Since $\Delta_\tau$ is integer-valued, the number
	of distinct function values within $B_a(\mathbf u,t)$ is at most
	$\Delta_{\max}-\Delta_{\min}+1$. We first establish that $\Delta_{\max}-\Delta_{\min}
	\leq\left\lceil\frac{2t}{\tau}\right\rceil.$
	
	Let $\mathbf u_1, \mathbf u_2\in B_a(\mathbf u,t)$ attain the maximum and minimum
	values of $\Delta_\tau$, respectively. Since
	$d_A(\mathbf u, \mathbf u_1)\leq t$ and $d_A(\mathbf u,\mathbf u_2)\leq t$, the triangle
	inequality for the asymmetric distance gives
	\[
	\begin{aligned}
		d_A(\mathbf u_1, \mathbf u_2)
		&\leq d_A(\mathbf u_1, \mathbf u)+d_A(\mathbf u, \mathbf u_2)\\
		&\leq 2t.
	\end{aligned}
	\]
	Recall that, for any $\mathbf x,\mathbf y\in\mathbb{F}_2^k$,
	\[
	\begin{aligned}
		\operatorname{w}_H(\mathbf x)-\operatorname{w}_H(\mathbf y)
		&=d_{10}(\mathbf x, \mathbf y)-d_{01}(\mathbf x, \mathbf y)\\
		&\leq d_{10}(\mathbf x,\mathbf y)\\
		&\leq d_A(\mathbf x,\mathbf y),
	\end{aligned}
	\]
	where $d_A(\mathbf x, \mathbf y)=\max\{d_{10}(\mathbf x, \mathbf y),d_{01}(\mathbf x, \mathbf y)\}$.
	Applying the same inequality with $\mathbf x$ and $\mathbf y$ interchanged,
	we obtain $|\operatorname{w}_H(\mathbf x)-\operatorname{w}_H(\mathbf y)|
	\leq d_A(\mathbf x, \mathbf y).$
	Since $\Delta_\tau(\mathbf u_1)\geq
	\Delta_\tau(\mathbf u_2)$, we have
	$\operatorname{w}_H(\mathbf u_1)\geq\operatorname{w}_H(\mathbf u_2)$.
	Consequently, $0\leq\operatorname{w}_H(\mathbf u_1)-\operatorname{w}_H(\mathbf u_2)
	\leq d_A(\mathbf u_1, \mathbf u_2)\leq 2t.$
	
	Now, using the floor-function inequality $\left\lfloor\frac{a}{\tau}\right\rfloor
	-\left\lfloor\frac{b}{\tau}\right\rfloor
	\leq
	\left\lceil\frac{a-b}{\tau}\right\rceil,
	\, a\geq b,$
	we obtain
	\[
	\begin{aligned}
		\Delta_{\max}-\Delta_{\min}
		&=\Delta_\tau(\mathbf u_1)
		-\Delta_\tau(\mathbf u_2)\\
		&\leq
		\left\lceil
		\frac{\operatorname{w}_H(\mathbf u_1)-\operatorname{w}_H(\mathbf u_2)}
		{\tau}
		\right\rceil\\
		&\leq\left\lceil\frac{2t}{\tau}\right\rceil.
	\end{aligned}
	\]
	Therefore, $\left|\{\Delta_\tau(\mathbf v):
	\mathbf v\in B_a(\mathbf u,t)\}\right|
	\leq\left\lceil\frac{2t}{\tau}\right\rceil+1.$
	Since $\mathbf u\in\mathbb{F}_2^k$ is arbitrary, the result
	follows.
\end{IEEEproof}
The following corollaries provide specializations of Lemma~\ref{lem:hwd-locally-bounded}, yielding simplified local boundedness parameters for the Hamming weight distribution function under different choices of \(\tau\), as well as for the Hamming weight function.
\begin{cor}\label{cor:hwd-m-bounded}
	If, for some integer $m\geq 2$, $\frac{2t}{m}<\tau
	\leq\frac{2t}{m-1},$
	then the Hamming weight distribution function
	$\Delta_\tau$ is locally $(t,m+1)$-bounded for $t_1,t_0\in\mathbb N_0$ with $t=t_1+t_0\ge1$. 
	Furthermore, if $\tau=\frac{2t}{m-1},$
	then $\Delta_\tau$ is locally $(t,m)$-bounded.
\end{cor}

\begin{IEEEproof}
	The given condition implies $m-1\leq\frac{2t}{\tau}<m.$
	Thus, $\left\lceil\frac{2t}{\tau}\right\rceil
	\leq m.$
	The result follows directly from
	Lemma~\ref{lem:hwd-locally-bounded}.
	If $\tau=\frac{2t}{m-1},$ then $\left\lceil\frac{2t}{\tau}\right\rceil=m-1,$
	yielding $\lambda=m$.
\end{IEEEproof}

\begin{cor}\label{cor:hwd-two-bounded}
	If $\tau\ge2t$, then the Hamming weight distribution
	function $\Delta_\tau$ is locally $(t,2)$-bounded for $t_1,t_0\in\mathbb N_0$ with $t=t_1+t_0\ge1$.
\end{cor}

\begin{IEEEproof}
	Since $\tau \ge 2t$, we have $\left\lceil\frac{2t}{\tau}\right\rceil=1.$
	The result follows directly from
	Lemma~\ref{lem:hwd-locally-bounded}.
\end{IEEEproof}

\begin{cor}\label{cor:hw-locally-bounded}
	The Hamming weight function
	is locally $(t,2t+1)$-bounded for $t_1,t_0\in\mathbb N_0$ with $t=t_1+t_0\ge1$.
\end{cor}

\begin{IEEEproof}
	The Hamming weight function is obtained by setting
	$\tau=1$ in the Hamming weight distribution function.
	Hence, the result follows directly from
	Lemma~\ref{lem:hwd-locally-bounded}.
\end{IEEEproof}

The local boundedness results established above enable us
to apply the general AFCC construction to obtain upper
bounds on the optimal redundancy for the Hamming weight
distribution and Hamming weight functions. The following
corollaries establish these bounds.

\begin{cor}\label{cor:hwd-redundancy}
	The optimal redundancy of AFCCs for the Hamming
	weight distribution function
	$\Delta_\tau$ satisfies
	\[
	r_{\Delta_\tau}(k,t_1,t_0)
	\leq
	\begin{cases}
		t+1, & \lambda=2,\\
		n_{\lambda}t, & \lambda\geq3,
	\end{cases}
	\]
	where $\lambda=
	\min\left\{
	\left\lceil\frac{k+1}{\tau}\right\rceil,
	\left\lceil\frac{2t}{\tau}\right\rceil+1
	\right\}$
	and $n_{\lambda}=
	\min\left\{n\geq1:
	\binom{n}{\left \lfloor \frac n 2 \right \rfloor}\geq\lambda
	\right\}.$
\end{cor}

\begin{IEEEproof}
	The result follows from
	Lemma~\ref{lem:hwd-locally-bounded},
	Lemma~\ref{lem:lbinf}, and
	Lemma~\ref{lem:lbcons}, together with the fact
	that the asymmetric function balls of
	$\Delta_\tau$ are contiguous under the natural
	ordering of its image.
\end{IEEEproof}

\begin{cor}\label{cor:hw-redundancy}
	The optimal redundancy of AFCCs for the Hamming
	weight function satisfies
	\[
	r_{\operatorname{w}}(k,t_1,t_0)
	\leq
	\begin{cases}
		t+1, & \lambda=2,\\
		n_{\lambda}t, & \lambda\geq3,
	\end{cases}
	\]
	where $\lambda=\min\{k+1,2t+1\}$ and $n_{\lambda}=
	\min\left\{n\geq1:
	\binom{n}{\left \lfloor \frac n 2\right \rfloor}\geq\lambda
	\right\}.$
\end{cor}

\begin{IEEEproof}
	The result follows from
	Corollary~\ref{cor:hw-locally-bounded},
	Lemma~\ref{lem:lbinf}, and
	Lemma~\ref{lem:lbcons}, since the asymmetric
	function balls of the Hamming weight function
	are contiguous under the natural ordering of its image.
\end{IEEEproof} The following remark compares the redundancy bounds obtained using Lemmas~\ref{lem:lbinf} and \ref{lem:lbcons} with those achieved by the explicit constructions in Construction~\ref{conshw} for the Hamming weight function and Construction~\ref{constr:hwdf} for the Hamming weight distribution function, respectively.
\begin{rem}\label{red:comparison}
For the Hamming weight distribution function,
Construction~\ref{constr:hwdf} achieves the optimal
redundancy $t=t_1+t_0$ whenever
$\tau\geq t+1$ and $k\geq \tau$.
Consequently, the general locally bounded construction
does not improve this result in that parameter regime.
However, it provides an additional upper bound when
$\tau<t+1$, for which
Construction~\ref{constr:hwdf} is not applicable.

For the Hamming weight function, the general locally bounded construction
provides an upper bound of $n_{\lambda}t$, where
$\lambda=\min\{k+1,2t+1\}$. Although Construction~\ref{conshw} yields smaller
redundancy for the illustrated cases $t\le5$, the
general construction provides an alternative upper bound
for arbitrary $t$.
\end{rem}
\section{A Plotkin-type Bound on the Optimal Redundancy of AFCCs for Linear Functions} \label{PB for Linear Functions}
In this section, we derive a Plotkin-type lower bound and an upper bound, independent of the message length $k$,
on the optimal redundancy of AFCCs for linear functions.
Linear functions constitute an important class of
functions in the study of function-correcting codes.
\begin{defn}[\!\!\cite{PR}]
	A function \(f:\mathbb{F}_2^k\rightarrow\mathbb{F}_2^\ell\)
	is said to be linear if $f(\alpha\mathbf{x}+\beta\mathbf{y})
	=\alpha f(\mathbf{x})+\beta f(\mathbf{y})$
	for all \(\mathbf{x},\mathbf{y}\in\mathbb{F}_2^k\)
	and \(\alpha,\beta\in\mathbb{F}_2\).
\end{defn} A linear function can be represented as a matrix
operation \(f(\mathbf{u})=\mathbf{F}\mathbf{u}\),
where \(\mathbf{F}\in\mathbb{F}_2^{\ell\times k}\).
The kernel of \(f\), equivalently the null space of
\(\mathbf{F}\), is denoted by \(\ker(f)\).
Throughout this section, we consider linear functions
with \(\ell\leq k\), for which \(\mathbf{F}\) is of full
rank, i.e., \(\operatorname{rank}(\mathbf{F})=\ell\). We first evaluate the sum of absolute weight differences over all pairs of messages, which is needed to
compute the sum of asymmetric distances between messages exactly.
\begin{lem}\label{lem:absweight}
	For every $k\ge 1$, $\sum_{\mathbf u,\mathbf v\in\mathbb F_2^k}
	\big|\operatorname{w}_H(\mathbf u)-\operatorname{w}_H(\mathbf v)\big|
	= k\binom{2k}{k}.$
\end{lem}
\begin{IEEEproof}
	The map $\mathbf v\mapsto\overline{\mathbf v}$ is a bijection of $\mathbb F_2^k$ and
	$\operatorname{w}_H(\overline{\mathbf v})=k-\operatorname{w}_H(\mathbf v)$. Hence the sum equals
	$\sum_{\mathbf u,\mathbf v}|\operatorname{w}_H(\mathbf u)+\operatorname{w}_H(\mathbf v)-k|$.
	The number of pairs with $\operatorname{w}_H(\mathbf u)+\operatorname{w}_H(\mathbf v)=j$ is
	$\binom{2k}{j}$ (Vandermonde's identity), so the sum equals
	$\sum_{j=0}^{2k}\binom{2k}{j}|j-k|=2\sum_{j>k}(j-k)\binom{2k}{j}$, by symmetry.
	Using $j\binom{2k}{j}=2k\binom{2k-1}{j-1}$ and $\sum_{i\ge k}\binom{2k-1}{i}=2^{2k-2}$,
	we get $\sum_{j>k}j\binom{2k}{j}=2k\cdot 2^{2k-2}$. Also
	$\sum_{j>k}\binom{2k}{j}=\tfrac12\big(2^{2k}-\binom{2k}{k}\big)$. Therefore
	\[
	\sum_{j>k}(j-k)\binom{2k}{j}
	=k2^{2k-1}-\tfrac k2\Big(2^{2k}-\binom{2k}{k}\Big)
	=\tfrac k2\binom{2k}{k},
	\]
	and doubling gives the result.
\end{IEEEproof}

The following Theorem establishes a Plotkin-type lower
bound on the optimal redundancy of AFCCs for linear
functions.
\begin{thm}\label{PB:linear}
	For a linear function \(f:\mathbb{F}_2^k\rightarrow\mathbb{F}_2^\ell\) of rank \(\ell\), the optimal redundancy $r_{lin}(k, \ell, t_1, t_0)$ of AFCCs satisfies
	\begin{equation*}
		\label{eq:plotkin-linear-afcc}
		r_{lin}(k, \ell, t_1, t_0) \geq \max\{B_1,B_2\},
	\end{equation*}
	where $T=t_1+t_0+1$, $s=\sum_{\mathbf z\in\ker(f)}\operatorname{w}_H(\mathbf z)$, $	B_1=2T\left(1-2^{-\ell}\right)-k+\frac{2s}{2^k},
	\,
	B_2=2T\left(1-2^{-\ell}\right)-\frac k2-\frac{k\binom{2k}{k}}{4^k}+\frac{s}{2^k}.$
\end{thm}
\begin{IEEEproof}
	Let $\operatorname{Enc}(\mathbf u)=(\mathbf u, \mathbf p_{\mathbf u}),
	\, \mathbf u\in\mathbb{F}_2^k,$
	be a systematic encoding of an AFCC for \(f\).
	For any \(\mathbf u, \mathbf v\in\mathbb{F}_2^k\) satisfying
	\(f(\mathbf u)\neq f(\mathbf v)\), the AFCC condition gives $d_A(\operatorname{Enc}(\mathbf u),\operatorname{Enc}(\mathbf v))
	\geq T.$
	By the additivity of the directed asymmetric distances, $T\leq\max\{
	d_{10}(\mathbf u, \mathbf v)+d_{10}(\mathbf p_{\mathbf u}, \mathbf p_{\mathbf v}),
	d_{01}(\mathbf u, \mathbf v)+d_{01}(\mathbf p_{\mathbf u}, \mathbf p_{\mathbf v})\}.$
	Writing $a=d_{10}(\mathbf u, \mathbf v),\, b=d_{01}(\mathbf u, \mathbf v),\,
	c=d_{10}(\mathbf p_{\mathbf u}, \mathbf p_{\mathbf v}), \text{ and } d=d_{01}(\mathbf p_{\mathbf u}, \mathbf p_{\mathbf v}),$
	we have
	\[
	\begin{aligned}
		T
		&\leq\max\{a+c,b+d\}\\
		&\leq\max\{a,b\}+\max\{c,d\}\\
		&=d_A(\mathbf u,\mathbf v)+d_A(\mathbf p_{\mathbf u}, \mathbf p_{\mathbf v}).
	\end{aligned}
	\]
	Consequently, $d_A(\mathbf p_{\mathbf u}, \mathbf p_{\mathbf v})\geq
	[T-d_A(\mathbf u, \mathbf v)]^+.$
	Note that this is a necessary consequence of the AFCC
	condition, rather than an equivalent characterization.
	Since \([x]^+\geq x\) for every real \(x\), summing
	over all ordered pairs with distinct function values yields
	\begin{equation}	
		\sum_{\substack{\mathbf u, \mathbf v\in\mathbb{F}_2^k\\
				f(\mathbf u)\neq f(\mathbf v)}}d_A(\mathbf p_{\mathbf u}, \mathbf p_{\mathbf v})
		\geq
		T\left(2^{2k}-2^{2k-\ell}\right)
		-
		\sum_{\substack{\mathbf u, \mathbf v\in\mathbb{F}_2^k\\
				f(\mathbf u)\neq f(\mathbf v)}}d_A(\mathbf u, \mathbf v).
		\label{eq:plotkin-lower-sum}
	\end{equation}
	Here, we have used the fact that \(f\) has \(2^\ell\)
	distinct function values, each having exactly
	\(2^{k-\ell}\) preimages. 
	
	We next evaluate the sum of Hamming distances between
	message pairs having the same function value.
	Since \(f\) is linear, the preimages of its function values
	are the cosets of \(\ker(f)\). Let \(\mathcal{Y}\subseteq\mathbb{F}_2^k\) be a set
	containing exactly one representative from each distinct
	coset of \(\ker(f)\). Since \(f\) has rank \(\ell\),
	there are \(2^\ell\) such cosets, and hence
	\(|\mathcal{Y}|=2^\ell\).
	By the translation invariance of the Hamming distance,
	\begin{align*}
		\sum_{\substack{\mathbf u,\mathbf v\in\mathbb{F}_2^k\\
				f(\mathbf u)=f(\mathbf v)}}
		d_H(\mathbf u,\mathbf v)
		&=\sum_{\mathbf y\in\mathcal{Y}}
		\sum_{\mathbf z,\mathbf z'\in\ker(f)}
		d_H(\mathbf y+\mathbf z,\mathbf y+\mathbf z')\\
		&=2^\ell
		\sum_{\mathbf z,\mathbf z'\in\ker(f)}
		d_H(\mathbf z,\mathbf z')\\
		&=2^\ell
		\sum_{\mathbf z,\mathbf z'\in\ker(f)}
		\operatorname{w}_H(\mathbf z+\mathbf z')\\
		&=2^\ell |\ker(f)|
		\sum_{\mathbf z\in\ker(f)}\operatorname{w}_H(\mathbf z)\\
		&=2^k s,
	\end{align*}
	where the penultimate equality follows because, for every
	fixed \(\mathbf z\in\ker(f)\), the map
	\(\mathbf z'\mapsto\mathbf z+\mathbf z'\) is a
	bijection on \(\ker(f)\). Here, $s=\sum_{\mathbf z\in\ker(f)}\operatorname{w}_H(\mathbf z).$
	Since $\sum_{\mathbf u,\mathbf v\in\mathbb{F}_2^k}
	d_H(\mathbf u,\mathbf v)=k2^{2k-1},$
	we obtain
	\begin{equation}
		\sum_{\substack{\mathbf u,\mathbf v\in\mathbb{F}_2^k\\
				f(\mathbf u)\neq f(\mathbf v)}}
		d_H(\mathbf u,\mathbf v)
		=k2^{2k-1}-2^k s.
		\label{eq:plotkin-message-dH}
	\end{equation}
	
	We now bound the message-side sum $\sum_{\substack{\mathbf u, \mathbf v\in\mathbb{F}_2^k\\
			f(\mathbf u)\neq f(\mathbf v)}}d_A(\mathbf u, \mathbf v)$ in \eqref{eq:plotkin-lower-sum} in two ways.
	
	\smallskip
	\noindent\emph{Bound (A).} Since \(d_A(\mathbf u,\mathbf v)\leq d_H(\mathbf u,\mathbf v)\),
	\eqref{eq:plotkin-message-dH} gives
	\begin{equation}
		\sum_{\substack{\mathbf u,\mathbf v\in\mathbb{F}_2^k\\
				f(\mathbf u)\neq f(\mathbf v)}}
		d_A(\mathbf u,\mathbf v)
		\leq k2^{2k-1}-2^k s.
		\label{eq:plotkin-message-sumA}
	\end{equation}
	
	\smallskip
	\noindent\emph{Bound (B).} For $\mathbf u,\mathbf v\in\mathbb F_2^k$, we have
	$\operatorname{w}_H(\mathbf u)-\operatorname{w}_H(\mathbf v)=d_{10}(\mathbf u,\mathbf v)-d_{01}(\mathbf u,\mathbf v)$
	and $d_H=d_{10}+d_{01}$, so
	\begin{equation}
		d_A(\mathbf u,\mathbf v)=\max\{d_{10},d_{01}\}
		=\tfrac12\Big(d_H(\mathbf u,\mathbf v)+\big|\operatorname{w}_H(\mathbf u)-\operatorname{w}_H(\mathbf v)\big|\Big).
		\label{eq:da-exact}
	\end{equation}
	Summing \eqref{eq:da-exact} over all ordered pairs and using Lemma~\ref{lem:absweight},
	\[
	\sum_{\mathbf u,\mathbf v\in\mathbb{F}_2^k}d_A(\mathbf u,\mathbf v)
	=\tfrac12\Big(k2^{2k-1}+k\tbinom{2k}{k}\Big).
	\]
	For pairs with $f(\mathbf u)=f(\mathbf v)$, Lemma~\ref{lem:dadh} gives $d_A\ge \frac {d_H} 2$, hence
	$\sum_{f(\mathbf u)=f(\mathbf v)}d_A(\mathbf u,\mathbf v)\ge 2^{k-1}s$.
	Subtracting,
	\begin{equation}
		\sum_{\substack{\mathbf u,\mathbf v\in\mathbb{F}_2^k\\
				f(\mathbf u)\neq f(\mathbf v)}}
		d_A(\mathbf u,\mathbf v)
		\leq k2^{2k-2}+\tfrac12 k\tbinom{2k}{k}-2^{k-1}s.
		\label{eq:plotkin-message-sumB}
	\end{equation}
	
	On the other hand, since \(d_A(\mathbf x, \mathbf y)\leq d_H(\mathbf x, \mathbf y)\),
	\begin{equation}
		\sum_{\substack{\mathbf u, \mathbf v\in\mathbb{F}_2^k\\
				f(\mathbf u)\neq f(\mathbf v)}}d_A(\mathbf p_{\mathbf u}, \mathbf p_{\mathbf v})
		\leq
		\sum_{\mathbf u, \mathbf v\in\mathbb{F}_2^k}d_H(\mathbf p_{\mathbf u}, \mathbf p_{\mathbf v})
		\leq r2^{2k-1}.
		\label{eq:plotkin-upper-sum}
	\end{equation}
	The last inequality follows by considering each of the
	\(r\) coordinates separately, since a binary coordinate
	contributes at most \(2^{2k-1}\) to the sum of ordered
	pairwise Hamming distances.
	
	Combining \eqref{eq:plotkin-lower-sum} and \eqref{eq:plotkin-upper-sum} with
	\eqref{eq:plotkin-message-sumA}, we get
	\[
	r2^{2k-1}\geq T(2^{2k}-2^{2k-\ell})-k2^{2k-1}+2^k s,
	\]
	and dividing by \(2^{2k-1}\) gives \(r\ge B_1\). Combining them with
	\eqref{eq:plotkin-message-sumB} instead, we get
	\[
	r2^{2k-1}\geq T(2^{2k}-2^{2k-\ell})-k2^{2k-2}-\tfrac12 k\tbinom{2k}{k}+2^{k-1}s,
	\]
	and dividing by \(2^{2k-1}\) gives \(r\ge B_2\). Hence \(r\ge\max\{B_1,B_2\}\).
\end{IEEEproof}
Since the linear function $f$ has $E=2^\ell$ distinct function values, Corollary~\ref{cor:genub-f} immediately gives an upper bound on $r_{\mathrm{lin}}(k,\ell,t_1,t_0)$ that does not depend on the message length $k$, which complements the lower bound of Theorem~\ref{PB:linear}:
\begin{equation}\label{eq:lin-ub}
	r_{\mathrm{lin}}(k,\ell,t_1,t_0)\;\le\; n_{\mathrm{cw}}(2^{\ell},2t) \le 2^{\ell}\,t, \qquad t=t_1+t_0 .
\end{equation}
The following example illustrates the evaluation of the Plotkin-type lower bound of Theorem~\ref{PB:linear} and the upper bound in \eqref{eq:lin-ub} for a linear function.

\begin{example}
	Consider the identity function $f:\mathbb F_2^3\to\mathbb F_2^3$, $f(\mathbf u)=\mathbf u$.
	Then $\operatorname{rank}(f)=3$, $\ker(f)=\{\mathbf 0\}$ and $s=0$. For $t_1=t_0=2$ we have $t=t_1+t_0=4,$ $T=t+1=5$, and
	\begin{align*}
		B_1&=2(5)(1-2^{-3})-3=\tfrac{23}{4},\\
		B_2&=2(5)(1-2^{-3})-\tfrac32-\tfrac{3\binom{6}{3}}{64}=\tfrac{101}{16}.
	\end{align*}
	By Theorem~\ref{PB:linear}, $r_{\mathrm{lin}}(3,3,2,2)\ge\lceil \frac {101}{16}\rceil=7$. On the other hand,
	the bound in \eqref{eq:lin-ub} with $\ell=3$, i.e., $E=2^3=8$, gives
	$r_{\mathrm{lin}}(3,3,2,2)\le 14 \le 32$.
	Here $n_{\mathrm{cw}}(8,8)=14,$ by the classical Plotkin bound, and a constant-weight code of
	length $14$ and weight $7$ with eight codewords at pairwise distance $8$ exists. Hence $7\le r_{\mathrm{lin}}(3,3,2,2)\le 14$.
\end{example}

\section{Conclusion} \label{conclusion}
We introduced asymmetric function-correcting codes (AFCCs) for binary asymmetric channels and showed that, under systematic encoding, the optimal redundancy is exactly the minimum length of a $\mathbf D$-code satisfying a generally nonsymmetric DRM. The directed either-or structure of the AFCC condition is what distinguishes this setting from the symmetric one, and it carries over to both the general bounds and the function-specific constructions. Using this characterization, we obtained Plotkin-type and Gilbert--Varshamov-type bounds and explicit constructions for the Hamming weight function and the Hamming weight distribution function with interval length $\tau$. In particular, a refined Plotkin-type bound, which exploits the coupling of the two directed distances through the Hamming weights of the parity vectors, improves on the basic bound for the Hamming weight function and yields the lower bound $2(t_1+t_0)$. The construction for the Hamming weight distribution function is optimal, with redundancy $t_1+t_0$, whenever $k\ge\tau\ge t_1+t_0+1$. We also gave a general construction and function-decoding algorithm for locally bounded functions, and a Plotkin-type bound and an upper bound for linear functions. Several interesting directions for future research remain, including deriving tighter bounds on the optimal redundancy of AFCCs for specific classes of functions and developing optimal constructions for broader classes of functions, as well as extending the AFCC framework to non-binary asymmetric channels.
\appendices
\section{Proof of Corollary~\ref{cor:hw23}}\label{app:S_M23}
\begin{IEEEproof}
Let $\mathbf D=\mathbf D_{\mathrm w}(t_1,t_0,\mathbf u_1,\dots,\mathbf u_M)$ with $\mathbf u_i=(1^{i-1}0^{k-i+1})$, $i\in[M]$,
$t=t_1+t_0\ge1$ and $T=t+1$. The weights of $\mathbf u_1,\dots,\mathbf u_M$ are $0,1,\dots,M-1$, so they are distinct, and
$\mathbf D$ is a submatrix of the DRM of $\mathrm w_H$. By Corollary~\ref{cor1},
\begin{equation*}
	r_{\mathrm w}(k,t_1,t_0)\ \ge\ N(\mathbf D),
\end{equation*}
so it suffices to compute $S$ and apply Theorem~\ref{thm:refined_plotkin}. For $i<j$ we have $d_{10}(\mathbf u_i,\mathbf u_j)=0$ and
$d_{01}(\mathbf u_i,\mathbf u_j)=j-i$, hence $[\mathbf D]_{ij}=(t+1,[t+1-(j-i)]^+)$. We consider the two cases $M=2$ and $M=3$ in turn.

\medskip\noindent\textbf{Case $M=2$.}
Here $[\mathbf D]_{12}=(t+1,t)$, so for $\delta\in\mathbb Z$,
\begin{equation*}
	c_{12}(\delta)=\max\big\{|\delta|,\ \min\{2t+2-\delta,\ 2t+\delta\}\big\},
	\qquad S=\min_{\delta\in\mathbb Z}c_{12}(\delta).
\end{equation*}

\emph{Lower bound on $S$:} If $|\delta|\ge t$, then $c_{12}(\delta)\ge|\delta|\ge t$. If $|\delta|<t$, then
$2t+\delta>t$ and $2t+2-\delta>t+2$, so $c_{12}(\delta)\ge\min\{2t+2-\delta,2t+\delta\}>t$.
Hence $c_{12}(\delta)\ge t$ for all $\delta$, i.e., $S\ge t$.

\emph{Upper bound on $S$:} For $\delta=-t$ (e.g., $\mathbf w=(0,t)$), $|\delta|=t$ and $\min\{3t+2,\,t\}=t$, so
$c_{12}(-t)=t$. Hence $S\le t$, and therefore $S=t$.

Since $M=2$ is even, Theorem~\ref{thm:refined_plotkin} gives $N(\mathbf D)\ge\left\lceil \frac{4S}{4}\right\rceil=t$, and thus
$r_{\mathrm w}(k,t_1,t_0)\ge t_1+t_0$.

\medskip\noindent\textbf{Case $M=3$.}
Here $[\mathbf D]_{12}=[\mathbf D]_{23}=(t+1,t)$ and $[\mathbf D]_{13}=(t+1,t-1)$. For
$\mathbf w=(\mathrm w_1,\mathrm w_2,\mathrm w_3)\in\mathbb Z^3$, let $a=\mathrm w_1-\mathrm w_2$, $b=\mathrm w_2-\mathrm w_3$ and $g=a+b=\mathrm w_1-\mathrm w_3$, so that $\delta_{12}=a$, $\delta_{23}=b$ and $\delta_{13}=g$.

\emph{Upper bound on $S:$} For $\mathbf w=(0,t,2t)$, we have $(a,b,g)=(-t,-t,-2t)$, and
$c_{12}(-t)=\max\{t,\min\{3t+2,t\}\}=t$, $c_{23}(-t)=t$, $c_{13}(-2t)=\max\{2t,\min\{4t+2,-2\}\}=2t$.
Hence $S\le 4t$.

\emph{Lower bound on \(S:\)} Fix an arbitrary weight vector \(\mathbf w\). Define $\Sigma\triangleq c_{12}(a)+c_{23}(b)+c_{13}(g).$
Using the identity $\max\{x,\min\{y,z\}\}
=\min\{\max\{x,y\},\max\{x,z\}\},$
we can select, for each pair \(ij\), an alternative \(\theta_{ij}\in\{10,01\}\) such that $c_{ij}(\delta_{ij})
=\max\{|\delta_{ij}|,\ell_{ij}^{\theta_{ij}}\}.$
For the three pairs, the two alternatives are given by
\[
\begin{array}{c|cc}
	ij & \ell_{ij}^{10} & \ell_{ij}^{01}\\ \hline
	12 & 2t+2-a & 2t+a\\
	23 & 2t+2-b & 2t+b\\
	13 & 2t+2-g & 2t-2+g.
\end{array}
\]
Accordingly, define
\[
\alpha_{ij}\triangleq
\begin{cases}
	2t+2,&\theta_{ij}=10,\\
	0,&\theta_{ij}=01,
\end{cases}
\qquad ij\in\{12,23,13\},
\]
and
\[
\beta_{ij}\triangleq
\begin{cases}
	2t,&\theta_{ij}=01,\quad ij\in\{12,23\},\\
	2t-2,&\theta_{ij}=01,\quad ij=13,\\
	0,&\theta_{ij}=10.
\end{cases}
\]

Thus, the selected alternative gives
\[
\ell_{ij}^{\theta_{ij}}=
\begin{cases}
	\alpha_{ij}-\delta_{ij},&\theta_{ij}=10,\\
	\beta_{ij}+\delta_{ij},&\theta_{ij}=01,
\end{cases}
\]
where \(\delta_{12}=a\), \(\delta_{23}=b\), and \(\delta_{13}=g\).
The selected alternative provides one of the two linear lower bounds, while the other follows from \(c_{ij}(\delta_{ij})\ge|\delta_{ij}|\). Consequently, we obtain
\[
\begin{aligned}
	c_{12}(a)&\ge\alpha_{12}-a,
	&c_{12}(a)&\ge\beta_{12}+a,\\
	c_{23}(b)&\ge\alpha_{23}-b,
	&c_{23}(b)&\ge\beta_{23}+b,\\
	c_{13}(g)&\ge\beta_{13}+g,
	&c_{13}(g)&\ge\alpha_{13}-g,
\end{aligned}
\]
where the constants \(\alpha_{ij}\) and \(\beta_{ij}\) are defined above. Adding the first, third, and fifth inequalities, and using \(g=a+b\), gives
\[
\Sigma\ge\alpha_{12}+\alpha_{23}+\beta_{13}.
\]
Similarly, adding the other three inequalities gives
\[
\Sigma\ge\beta_{12}+\beta_{23}+\alpha_{13}.
\]

For each of the eight possible combinations of \((\theta_{12},\theta_{23},\theta_{13})\), the maximum of the two lower bounds is at least \(4t\), as summarized below:
\[
\begin{array}{c|c|c}
	(\theta_{12},\theta_{23})&
	\theta_{13}=01&\theta_{13}=10\\\hline
	(10,10)&6t+2&4t+4\\
	(01,01)&4t&6t+2\\
	(01,10)&4t&4t+2\\
	(10,01)&4t&4t+2
\end{array}
\]
Here, each entry is the maximum of the two sums on the right-hand sides of the preceding inequalities, corresponding to the specified combination of \((\theta_{12},\theta_{23},\theta_{13})\). Therefore, \(\Sigma\ge4t\) for every \(\mathbf w\), yielding \(S\ge4t\). Combining this with the upper bound \(S\le4t\), we conclude that \(S=4t\). Since $M=3$ is odd, Theorem~\ref{thm:refined_plotkin} gives $N(\mathbf D)\ge\left\lceil 4\cdot \frac {4t}8\right\rceil=2t$, and thus
$r_{\mathrm w}(k,t_1,t_0)\ge 2(t_1+t_0)$.
\end{IEEEproof}

\end{document}